\documentclass[11pt]{article}
\pdfoutput=1
\usepackage[utf8]{inputenc}
\usepackage[
 a4paper,
 total={170mm,257mm},
 left=20mm,
 top=20mm]{geometry}
\usepackage{hyperref}
\usepackage{amsfonts}
\usepackage{amsmath}
\usepackage{amssymb}
\usepackage{xcolor}
\usepackage{physics}
\usepackage{setspace}
\usepackage{amsthm}
\usepackage{array}
\usepackage{booktabs}
\usepackage{caption}
\usepackage{subcaption}

\hypersetup{colorlinks,breaklinks,
            linkcolor = purple,
            citecolor = teal,
            urlcolor = purple,
            pdftitle = {A q-deformation of the z-measure and the q-Painlevé VI equation},
            pdfauthor = {Taro Kimura},
            }

\usepackage[capitalise,nameinlink]{cleveref}

\crefformat{equation}{#2(#1)#3}
\Crefformat{equation}{#2(#1)#3}
\crefrangeformat{equation}{#3(#1)#4--#5(#2)#6}
\Crefrangeformat{equation}{#3(#1)#4--#5(#2)#6}
\crefmultiformat{equation}{#2(#1)#3}{ and~#2(#1)#3}{, #2(#1)#3}{, and~#2(#1)#3}
\Crefmultiformat{equation}{#2(#1)#3}{ and~#2(#1)#3}{, #2(#1)#3}{, and~#2(#1)#3}
\crefname{section}{Section}{Sections}
\crefname{subsection}{Section}{Sections}
\crefname{subsubsection}{Section}{Sections}
\crefname{appendix}{Appendix}{Appendices}
\crefname{subappendix}{Appendix}{Appendices}
\crefname{subsubappendix}{Appendix}{Appendices}
\crefname{figure}{Fig.}{Figs.}
\crefname{theorem}{Theorem}{Theorems}
\crefname{corollary}{Corollary}{Corollaries}
\crefname{definition}{Definition}{Definitions}
\crefname{lemma}{Lemma}{Lemmas}
\crefname{proposition}{Proposition}{Propositions}
\crefname{example}{Example}{Examples}
\crefname{remark}{Remark}{Remarks}

\theoremstyle{definition}
\newtheorem{theorem}{Theorem}[section]

\newtheorem{definition}[theorem]{Definition}
\newtheorem{lemma}[theorem]{Lemma}
\newtheorem{proposition}[theorem]{Proposition}
\newtheorem{maintheorem}{Theorem}

\crefname{maintheorem}{Theorem}{Theorems}
\theoremstyle{remark}

\newtheorem{remark}[theorem]{Remark}

\newcommand{\ee}{\mathrm{e}}
\newcommand{\ii}{\mathrm{i}}

\newcommand{\rmT}{\mathsf{T}}

\newcommand{\tschur}{\mathbf{t}}
\newcommand{\tpain}{\mathsf{t}}
\newcommand{\tmac}{\mathtt{t}}

\numberwithin{equation}{section}

\title{A $q$-deformation of the $z$-measure and the $q$-Painlevé VI equation}
\author{Taro Kimura\thanks{Université Bourgogne Europe, CNRS, IMB UMR 5584, 21000 Dijon, France \\ \hspace*{1.8em}Institut Universitaire de France (IUF), France}}
\date{}

\begin{document}

\maketitle

\begin{abstract}
    We study a $q$-deformation of the $z$-measure on partitions, defined as a specialization of the Schur measure with two complex parameters.
    We show that its correlation functions are given by determinants of a kernel, which is written in terms of the basic hypergeometric series.
    We then show that its gap probabilities are described by the $q$-Painlevé VI equation.
    The derivation is based on two Riemann--Hilbert problems, one for biorthogonal polynomials on the unit circle and the other for basic hypergeometric functions.
    We show that the two associated linear $q$-difference systems, both of rank two, are related by the Harnad duality.
    This duality provides a Bäcklund transformation of the $q$-Painlevé VI equation, and an integral formula relating the solutions to the two Riemann--Hilbert problems.
    We also consider the associated shifted Toeplitz determinants, and show that the shifts of their parameters realize all the translations in the extended affine Weyl group of type $D_5^{(1)}$.
\end{abstract}

%\newpage
\setcounter{tocdepth}{1}
\tableofcontents
%\vspace{1.5em}
%\hrule

\section{Introduction and summary}\label{sec:introduction}

\subsection{Background}

The Tracy--Widom distribution describes the fluctuation of the largest eigenvalue of random Hermitian matrices.
It is given by the gap probability of the Airy kernel, and is written in terms of a solution to the Painlevé II equation~\cite{Tracy:1992rf}.
Random partitions provide discrete analogues of this relation.
For the Poissonized Plancherel measure, which we call the Plancherel measure for short, the largest part of the partition converges in distribution to the Tracy--Widom distribution after centering and rescaling~\cite{Baik:1999JAMS}.
Before taking the limit, its distribution function is described by the discrete Painlevé II equation~\cite{Borodin:2003Duke,Baik2003,Adler:2003CMP}.
In this paper, we denote the discrete Painlevé equations by the type of the associated surface in Sakai's classification~\cite{Sakai2001}, where the difference and the $q$-difference equations are distinguished by the prefixes d-P and $q$-P.
For example, the discrete Painlevé II equation is d-P$(D_6^{(1)})$.

The Plancherel measure is a specialization of the Schur measure, which is determinantal~\cite{Okounkov:2001SM}.
Other specializations provide generalizations of this result in two directions.
The first one is the $z$-measure, which originates from the harmonic analysis on the infinite symmetric group~\cite{Kerov:1993,Borodin:2000CMP}.
Its distribution function is described by the discrete Painlevé V equation, d-P$(D_4^{(1)})$~\cite{Borodin:2003Duke}.
The second one is the $q$-Plancherel measure, i.e., a $q$-deformation of the Plancherel measure.
We use this name for the version which is invariant under the transposition of the partition~\cite{Eynard:2008mt}.
For another version, called the squared type~\cite{Fulman1997,Fulman2002,Kimura:2025eev}, the distribution function is described by a special case of the $q$-Painlevé V equation~\cite{Kimura:2025eev}.

In this paper, we study a measure which has both the $z$-measure and the $q$-Plancherel measure as its limits, and ask which equation describes its distribution functions.
We call this measure \emph{the $q$-deformed $z$-measure}.
We show that the equation is the $q$-Painlevé VI equation, $q$-P$(A_3^{(1)})$, of Jimbo and Sakai~\cite{Jimbo1996}.
It reduces to the $q$-Painlevé IV equation, $q$-P$(A_5^{(1)};a)$, for the $q$-Plancherel measure.
Two equations are associated with the surface of type $A_5^{(1)}$, whose symmetry is of type $(A_2 + A_1)^{(1)}$.
Following~\cite{Kajiwara:2017}, we denote by $q$-P$(A_5^{(1)};a)$ the $q$-Painlevé IV equation, which is a translation in the $A_1^{(1)}$ part, and by $q$-P$(A_5^{(1)};b)$ the $q$-Painlevé III equation, which is a translation in the $A_2^{(1)}$ part.
The equation for the squared type mentioned above is equivalent to a special case of $q$-P$(A_5^{(1)};b)$ (\cref{sec:k_direction}).
The measures and the equations are related as follows,
\begin{align}
    \begin{array}{ccc}
        \text{$q$-deformed $z$-measure} \ (q\text{-P}(A_3^{(1)})) & \xrightarrow{\ q \to 1 \ } & \text{$z$-measure} \ (\text{d-P}(D_4^{(1)})) \\[.3em]
        \Big\downarrow & & \Big\downarrow \\[.8em]
        \text{$q$-Plancherel measure} \ (q\text{-P}(A_5^{(1)};a)) & \xrightarrow{\ q \to 1 \ } & \text{Plancherel measure} \ (\text{d-P}(D_6^{(1)}))
    \end{array} \label{eq:intro_limits}
\end{align}
The scaling of the parameters in these limits is given in \cref{sec:preliminaries}.

The same distribution function is described by two different Riemann--Hilbert problems.
This raises the question of how the associated linear $q$-difference systems are related.
We show that they are related by the Harnad duality (\cref{thm:main_consistency}).

\subsection{Main results}

Let $q, \eta \in \mathbb{C}$ with $0 < |q| < 1$ and $0 < |\eta| < 1$, and let $\xi, \tilde{\xi} \in \mathbb{C}$ with $|\xi \eta|, |\tilde{\xi} \eta| < 1$.
The $q$-deformed $z$-measure is the measure on the set of partitions given by
\begin{align}
    \mu_{qz}(\lambda) = \frac{1}{Z} \, \eta^{2|\lambda|} \prod_{\square \in \lambda} \frac{(1 - \xi q^{c(\square)})(1 - \tilde{\xi} q^{-c(\square)})}{(1 - q^{h(\square)})(1 - q^{-h(\square)})} \, , \label{eq:intro_qz}
\end{align}
where $Z$ is the normalization factor, and $c(\square)$ and $h(\square)$ are the content and the hook length of the box $\square$.
This is the specialization of the Schur measure with the parameters~\eqref{eq:specialization_qz_meas}.
The definition extends to the region $|q \eta^2|, |q \xi \eta^2|, |q \tilde{\xi} \eta^2|, |q \xi \tilde{\xi} \eta^2| < 1$ (\cref{sec:z_measure}).
The relations below also extend to this region, as long as the quantities in them are well-defined.
Setting $\xi = q^z$ and $\tilde{\xi} = q^{-z'}$, we obtain the $z$-measure with the parameters $(z,z',\eta)$ in the limit $q \to 1$ with $0 < q < 1$.
At $\xi = \tilde{\xi} = 0$, we obtain the $q$-Plancherel measure.
For $0 < q < 1$, the conditions for $\mu_{qz}(\lambda) > 0$ are given in \cref{prop:qz_measure}.
In general, $\mu_{qz}$ is a complex measure with $\sum_\lambda \mu_{qz}(\lambda) = 1$.
Also in this case, $\mathbb{P}_{qz}[\,\cdot\,]$ denotes the sum of $\mu_{qz}(\lambda)$ over the corresponding partitions.

\begin{maintheorem}[\cref{thm:Schur_kernel,thm:q2F1_kernel}]\label{thm:main_kernel}
    The correlation functions of the $q$-deformed $z$-measure are given by the determinants of the correlation kernel~\eqref{eq:q2F1_kernel}, which is written explicitly in terms of the basic hypergeometric series ${}_2\phi_1$.
\end{maintheorem}

Following~\cite{Cuenca:2021}, we call this kernel the basic hypergeometric kernel, since it is a limit of the kernel studied there (\cref{rem:CGO}).
We are interested in the distribution functions of the length $\ell(\lambda)$ and the largest part $\lambda_1$ for $n \in \mathbb{Z}_{\ge 0}$,
\begin{align}
    F_{qz}(n) = \mathbb{P}_{qz}[\ell(\lambda) \le n] \, , \qquad
    \check{F}_{qz}(n) = \mathbb{P}_{qz}[\lambda_1 \le n] \, .
\end{align}
The correlation functions in \cref{thm:main_kernel} are those of the point configuration $\{ \lambda_i - i + \frac{1}{2} \mid i \ge 1 \}$, whose largest element is $\lambda_1 - \frac{1}{2}$.
Hence, $\check{F}_{qz}(n)$ is the gap probability, i.e., the probability that there is no point in $[n + \frac{1}{2}, \infty)$, and is given by the Fredholm determinant of the kernel~\eqref{eq:q2F1_kernel} (\cref{sec:gap}).
In this sense, it is a discrete analogue of the Tracy--Widom distribution, which is the gap probability of the Airy kernel for a semi-infinite interval.
The length is the largest part of the transposed partition $\lambda^{\rmT}$, i.e., $\ell(\lambda) = \lambda_1^{\rmT}$.
Hence, the two functions are exchanged by the transposition of the partition, and $F_{qz}(n)$ is also a gap probability.

\begin{maintheorem}[\cref{thm:qPVI_N,prop:qPVI_initial}]\label{thm:main_qPVI}
    Let $\xi, \tilde{\xi} \neq 0$, $\xi \not\in q^{\mathbb{Z}_{\le 0}}$, and $\tilde{\xi} \not\in q^{\mathbb{Z}_{\ge 0}}$.
    Assume that $\check{F}_{qz}(n) \neq 0$ for all $n \ge 0$.
    Assume also that the variables $\check{f}_n$ and $\check{g}_n$ introduced below, and the denominators below are nonzero for all $n \ge 0$.
    The distribution function $\check{F}_{qz}(n)$ is given for $n \ge 1$ by
    \begin{align}
        \frac{\check{F}_{qz}(n+1) \, \check{F}_{qz}(n-1)}{\check{F}_{qz}(n)^2} = \frac{(1 - \xi \check{f}_n)(\tilde{\xi} - \check{f}_n)(1 - \eta^{-1} \check{g}_n)(1 - q^{-1} \xi \eta \check{g}_{n+1})}{(1 - \xi q^n)(\tilde{\xi} - q^n)} \, , \label{eq:intro_gap}
    \end{align}
    where the variables $(\check{f}_n, \check{g}_n)$ obey $q$-P$(A_3^{(1)})$ with the independent variable $\tpain = q^n$ for $n \ge 0$,
    \begin{align}
        \check{f}_n \check{f}_{n+1} = \frac{\tilde{\xi}}{\xi} \frac{(\check{g}_{n+1} - \eta q^{n+1})(\check{g}_{n+1} - \tilde{\xi}^{-1} \eta^{-1} q^{n+1})}{(\check{g}_{n+1} - \eta)(\check{g}_{n+1} - q \xi^{-1} \eta^{-1})} \, , \qquad
        \check{g}_n \check{g}_{n+1} = \frac{q}{\xi} \frac{(\check{f}_n - q^n)^2}{(\check{f}_n - \xi^{-1})(\check{f}_n - \tilde{\xi})} \, . \label{eq:intro_qPVI}
    \end{align}
    The initial condition is given by $\check{g}_0 = \eta$ and
    \begin{align}
        \check{f}_0 = \frac{(2 \tilde{\xi} - \xi \tilde{\xi} - 1) \, r - (\tilde{\xi} - \xi)}{(\tilde{\xi} - \xi) \, r - (1 + \xi \tilde{\xi} - 2 \xi)} \, , \qquad
        r = \frac{{}_2\phi_1 (\xi^{-1},\tilde{\xi};q;q,q \xi \eta^2)}{{}_2\phi_1 (\xi^{-1},\tilde{\xi};q;q,\xi \eta^2)} \, . \label{eq:intro_initial}
    \end{align}
    Together with the initial values
    \begin{align}
        \check{F}_{qz}(0) = Z^{-1} \, , \qquad
        \check{F}_{qz}(1) = Z^{-1} \, {}_2\phi_1 (\xi^{-1},\tilde{\xi};q;q,q \xi \eta^2) \, ,
    \end{align}
    these relations determine $\check{F}_{qz}(n)$ for all $n \ge 0$.
\end{maintheorem}

If $\mu_{qz}$ is a probability measure, the assumption $\check{F}_{qz}(n) \neq 0$ holds automatically, since $\check{F}_{qz}(n) \ge \mu_{qz}(\varnothing) = Z^{-1} > 0$.
More generally, the relations~\eqref{eq:intro_gap} and~\eqref{eq:intro_qPVI} also describe the gap probability for the kernel of Cuenca, Gorin, and Olshanski~\cite{Cuenca:2021} without taking the limit in \cref{rem:CGO} (\cref{thm:qPVI_CGO}).
In this case, $q^n$ is replaced with its constant multiple depending on the position of the lattice.

Under the assumptions of \cref{thm:qPVI}, the other distribution function $F_{qz}(n)$ is also described by $q$-P$(A_3^{(1)})$, in terms of another pair of variables $(f_n, g_n)$.
On the other hand, the transposition exchanges the parameters $\xi$ and $\tilde{\xi}$ of the $q$-deformed $z$-measure, which yields
\begin{align}
    F_{qz}(n;\xi,\tilde{\xi},\eta) = \check{F}_{qz}(n;\tilde{\xi},\xi,\eta) \, , \label{eq:intro_transposition}
\end{align}
where the parameters of the measure are written explicitly.
Thus, \cref{thm:main_qPVI} also provides a description of $F_{qz}(n)$.

The distribution functions are also described by $q$-P$(A_3^{(1)})$ with respect to $\eta^2$.
This parameter controls the size $|\lambda|$ through the factor $\eta^{2|\lambda|}$ in~\eqref{eq:intro_qz}.

\begin{maintheorem}[\cref{thm:eta_direction,thm:qPVI_eta}]\label{thm:main_eta}
    For a function $x = x(\eta^2)$, we write $\overline{x} = x(q \eta^2)$ and $\underline{x} = x(q^{-1} \eta^2)$, where the other parameters are fixed.
    The functions at the shifted parameters are understood by analytic continuation in $\eta^2$ if necessary.
    Under the assumptions of \cref{thm:qPVI_eta}, the ratio $\overline{\check{F}}_{qz}(n) \, \underline{\check{F}}_{qz}(n) / \check{F}_{qz}(n)^2$ for $n \ge 1$ is given by the rational function~\eqref{eq:gap_eta} of a solution to $q$-P$(A_3^{(1)})$~\eqref{eq:qPVI_eta} with the independent variable $\tpain = \eta^2$.
    Under the assumptions of \cref{thm:eta_direction}, the ratio for $F_{qz}(n)$ is given by~\eqref{eq:gap_eta_n} in terms of another solution to $q$-P$(A_3^{(1)})$ with $\tpain = \eta^2$.
\end{maintheorem}

In the limit $q \to 1$, the equation with respect to $n$ reduces to d-P$(D_4^{(1)})$, while that with respect to $\eta^2$ reduces to the Painlevé VI differential equation (\cref{sec:qPVI,sec:eta_direction}).

We then compare the two descriptions of $F_{qz}(n)$, one by $(f_n, g_n)$ and the other by \cref{thm:main_qPVI} with~\eqref{eq:intro_transposition}.
We denote by $(f_n^\vee, g_n^\vee)$ the variables for the latter, which obey~\eqref{eq:qPVI_vee}.

\begin{maintheorem}[\cref{prop:consistency,prop:Harnad,thm:Harnad_solution}]\label{thm:main_consistency}
    Let $\xi, \tilde{\xi} \neq 0$, $\xi \not\in q^{\mathbb{Z}_{\ge 0}}$, and $\tilde{\xi} \not\in q^{\mathbb{Z}_{\le 0}}$.
    Assume that $(f_n, g_n)$ and $(f_n^\vee, g_n^\vee)$ are well-defined, and that the denominators in~\eqref{eq:consistency_map} do not vanish.
    The linear $q$-difference systems associated with the two descriptions of $F_{qz}(n)$ are related by the Harnad duality, which exchanges the multiplication by the spectral parameter and the $q$-shift operator.
    In terms of the variables of $q$-P$(A_3^{(1)})$, this duality is given by the rational map~\eqref{eq:consistency_map} from $(f_n, g_n)$ to $(f_n^\vee, g_n^\vee)$.
    Moreover, if $n \ge 1$ and $F_{qz}(n+1) \, F_{qz}(n-1) \neq F_{qz}(n)^2$, the solutions to the two Riemann--Hilbert problems are related by the integral formula~\eqref{eq:Mellin}.
\end{maintheorem}

The map~\eqref{eq:consistency_map} is a Bäcklund transformation of $q$-P$(A_3^{(1)})$, i.e., a birational map which converts the equation to that with different parameters.
It corresponds to an element of the affine Weyl group of type $D_5^{(1)}$ (\cref{sec:consistency}).

\Cref{tab:intro_descriptions} summarizes these descriptions of the distribution functions.
Each of them is based on the Riemann--Hilbert problem for the object in the first column, as explained in the next subsection.

\begin{table}[t]
    \centering
    \small
    \renewcommand{\arraystretch}{1.25}
    \setlength{\tabcolsep}{5pt}
    \begin{tabular}{lllll}
        \toprule
        Riemann--Hilbert problem & Function & Shift of $n$ & Shift of $\eta^2$ & Shift of $k$ \\
        \midrule
        Biorthogonal polynomials & $F_{qz}(n)$ & $(f_n, g_n)$, \cref{thm:qPVI} & \cref{thm:eta_direction} & \cref{thm:k_direction_qz} \\
        Basic hypergeometric functions & $\check{F}_{qz}(n)$ & $(\check{f}_n, \check{g}_n)$, \cref{thm:qPVI_N} & \cref{thm:qPVI_eta} & --- \\
        Same as above with~\eqref{eq:intro_transposition} & $F_{qz}(n)$ & $(f_n^\vee, g_n^\vee)$, \eqref{eq:qPVI_vee} & \cref{thm:qPVI_eta} with~\eqref{eq:intro_transposition} & --- \\
        \bottomrule
    \end{tabular}
    \caption{Descriptions of the distribution functions by $q$-P$(A_3^{(1)})$.
    The shift of $k$ is for the shifted Toeplitz determinant $Z_n^{(k)}$ in~\eqref{eq:Zk_def}.}
    \label{tab:intro_descriptions}
\end{table}

We also discuss a generalization of $F_{qz}(n)$.
The function $F_{qz}(n)$ is given by the Toeplitz determinant of size $n$.
We denote by $Z_n^{(k)}$ the shifted Toeplitz determinant, i.e., the determinant where the index of the matrix elements is shifted by $k \in \mathbb{Z}$, as defined in~\eqref{eq:Zk_def}.
It is a minor of a larger Toeplitz matrix~\cite{Bump:2002}.
We have $F_{qz}(n) = Z_n^{(0)}/Z$.
For $0 < q < 1$, $\eta^2 < 0$, and $\xi, \tilde{\xi} \le 0$, $Z_n^{(k)}$ is, up to a constant factor, the total weight of the paths of $n$ non-intersecting random walkers, whose displacement is given by $k$ (\cref{sec:k_direction_qz}).
The family of the determinants $Z_n^{(k)}$ is closed under the shifts of all the parameters in the following sense.

\begin{maintheorem}[\cref{thm:qPVI,thm:eta_direction,thm:k_direction_qz,prop:translations,prop:b2b3}]\label{thm:main_translations}
    For $\xi, \tilde{\xi} \neq 0$, the $q$-shifts of $(\xi, \tilde{\xi}, \eta^2)$ and the integer shifts of $(n,k)$ for $Z_n^{(k)}$ generate the weight lattice of type $D_5$.
    Hence, they realize all the translations in the extended affine Weyl group of type $D_5^{(1)}$.
    The translations in the five directions of the orthonormal basis, which include the shifts of $n$, $\eta^2$, and $k$, yield $q$-P$(A_3^{(1)})$ under the assumptions of these theorems and propositions.
\end{maintheorem}

The shift of $k$ is necessary for this statement:
If we fix $k = 0$, the shifts generate only a sublattice of rank four.
In the limit to the $q$-Plancherel measure, the shift of $n$ gives $q$-P$(A_5^{(1)};a)$, while the shifts of $\eta^2$ and $k$ give $q$-P$(A_5^{(1)};b)$ (\cref{sec:k_direction}).

\subsection{Method}

We consider linear $q$-difference equations in the spectral parameter with rational coefficient matrices, which we call linear $q$-difference systems.
Birkhoff~\cite{Birkhoff:1913} formulated the Riemann--Hilbert problem (RHP) for such systems, which is to reconstruct the system from the connection matrix, i.e., the matrix relating the solutions at zero and infinity.
Joshi and Roffelsen studied the RHPs of this type for $q$-P$(A_5^{(1)};a)$~\cite{Joshi:2019} and for $q$-P$(A_3^{(1)})$~\cite{Joshi:2022}.
Joshi and Latimer~\cite{Joshi:2021wno} studied the RHP for the orthogonal polynomials with respect to the Jackson integral.

The derivation in this paper is based on two RHPs.
The solution to each of them provides a linear $q$-difference system.
We call an RHP with this property an RHP for $q$-difference systems, and abbreviate it as $q$-RHP (\cref{sec:qRHP}).
Joshi and Latimer~\cite{Joshi:2021wno} use the same term for the RHP mentioned above.
Together with the shift of $n$, the linear $q$-difference system obtained from each of the two RHPs forms the Lax pair for $q$-P$(A_3^{(1)})$.

The first $q$-RHP is the one for the biorthogonal polynomials on the unit circle, and describes $F_{qz}(n)$.
In this case, $n$ is the degree of the polynomials.
Discrete Painlevé equations with respect to the degree are known for various orthogonal polynomials; see, e.g.,~\cite{VanAssche2017}.
The second $q$-RHP is the discrete one for the basic hypergeometric functions, and describes $\check{F}_{qz}(n)$.
Its residue condition is given by the functions in the numerator of the kernel~\eqref{eq:q2F1_kernel}, and its solution provides the resolvent of this kernel.
This $q$-RHP is based on the approach of Borodin~\cite{Borodin:2003Duke} to the discrete gap probabilities.
In this case, $n$ specifies the edge of the lattice on which the poles are located.
In the following sections, we write $N$ for this edge, in order to distinguish it from the degree of the polynomials.

Due to the transposition~\eqref{eq:intro_transposition}, each of the two $q$-RHPs describes both distribution functions.
We nevertheless discuss both of them for the following reasons.
First, the two linear $q$-difference systems for the same function $F_{qz}(n)$ are different.
The shift of $n$ changes the exponents, i.e., the eigenvalues of the leading coefficients at zero and infinity, in the first system.
It moves the zeros of the determinant of the coefficient matrix in the second system.
The shift of $\eta^2$ plays the opposite role.
For linear differential systems, a similar exchange is known as the Harnad duality~\cite{Harnad:1994}.
This duality exchanges the spectral parameter and the eigenvalue of the coefficient matrix, and is also called the $x$-$y$ duality; see~\cite{Luu:2019,Hock:2024}.
In \cref{sec:consistency}, we show that the two linear $q$-difference systems are exactly related by the duality of this type for finite $q$, where the derivative is replaced with the $q$-shift.
Second, the determinant $Z_n^{(k)}$ is directly related to the first $q$-RHP, where the weight function is multiplied by $z^k$.
Third, the duality between the two systems is not obvious from the transposition, and it provides an explicit relation between the solutions.

The computations referred to as direct computations in \cref{sec:qRHP,sec:biOP_qP,sec:q2F1_qP} are verified by the SymPy scripts provided as ancillary files.

\subsection{Relation to the known results}\label{sec:known_results}

\Cref{tab:gap_Painleve} shows the known results on the discrete Painlevé equations for the gap probabilities, together with their relation to this paper.
We set $m, m' \in \mathbb{Z}_{>0}$ in the following.
For $\tilde{\xi} \neq 0$, we also use the parameters $\xi' = \tilde{\xi}^{-1}$ and $\eta' = (q \tilde{\xi})^{\frac{1}{2}} \eta$ (\cref{sec:z_measure}).

\begin{table}[t]
    \centering
    \small
    \renewcommand{\arraystretch}{1.2}
    \setlength{\tabcolsep}{4.5pt}
    \begin{tabular}{@{}llll@{}}
        \toprule
        Measure or ensemble & Equation & Reference & Relation to $\mu_{qz}$ \\
        \midrule
        Plancherel & d-P$(D_6^{(1)})$ & \cite{Borodin:2003Duke,Baik2003,Adler:2003CMP} & Limit \\
        $z$-measure & d-P$(D_4^{(1)})$ & \cite{Borodin:2003Duke} & Limit $q \to 1$ \\
        $q$-Plancherel & $q$-P$(A_5^{(1)};a)$ & \cref{prop:n_qPIV} & $\xi = \tilde{\xi} = 0$ \\
        Squared-type $q$-Plancherel & $q$-P$(A_5^{(1)};b)$ & \cite{Kimura:2025eev} & $\xi = \xi' = 0$ \\
        $q$-deformed $z$-measure & $q$-P$(A_3^{(1)})$ & \cref{thm:qPVI,thm:qPVI_N} & General $(\xi,\tilde{\xi})$ \\
        \midrule
        Little $q$-Jacobi & $q$-P$(A_3^{(1)})$ & \cite{Borodin:2003CMP} & $\xi = q^m$, $0 \neq \xi' < q^{m-1}$ \\
        Little $q$-Laguerre & Degeneration of $q$-P$(A_3^{(1)})$ & \cite{Borodin:2003CMP} & $\xi = q^m$, $\xi' = 0$ \\
        $q$-Krawtchouk & $q$-P$(A_3^{(1)})$ & \cite{Borodin:2003CMP} & $\xi = q^m$, $\tilde{\xi} = q^{m'}$, $\eta^2 < 0$ \\
        $q$-Charlier & Degeneration of $q$-P$(A_3^{(1)})$ & \cite{Borodin:2003CMP} & Not a specialization \\
        $q$-Hahn & $q$-P$(A_2^{(1)})$ & \cite{Knizel2016} & Limit to little $q$-Jacobi \\
        $q$-Racah & $q$-P$(A_1^{(1)})$ & \cite{Dzhamay:2020} & Degeneration to $q$-Hahn \\
        \bottomrule
    \end{tabular}
    \caption{Discrete Painlevé equations for the gap probabilities.
    The upper half shows the measures on partitions, and the lower half shows the $q$-orthogonal polynomial ensembles.
    The equations in the upper half appear with special values of the parameters.
    The equation $q$-P$(A_2^{(1)})$ is called the asymmetric $q$-Painlevé V equation in~\cite{Knizel2016}, and $q$-P$(A_1^{(1)})$ is denoted by $q$-P$(E_7^{(1)}/A_1^{(1)})$ in~\cite{Dzhamay:2020}, where $E_7^{(1)}$ is the type of the symmetry.
    We use $\xi' = \tilde{\xi}^{-1}$.}
    \label{tab:gap_Painleve}
\end{table}

\paragraph{Discrete orthogonal polynomial ensembles}
Let $0 < q < 1$ in this paragraph.
For $0 < \eta' < 1$, $\xi = q^m$, and $\xi' < q^{m-1}$ with $\xi' \neq 0$, the $q$-deformed $z$-measure reduces to the little $q$-Jacobi ensemble of $m$ particles.
In this case, Borodin and Boyarchenko~\cite{Borodin:2003CMP} showed that the recurrence relation for $\check{F}_{qz}(n)$ can be reduced to a special case of $q$-P$(A_3^{(1)})$, based on the discrete RHP for the orthogonal polynomials.
The explicit relation between the variables is given in \cref{rem:qPVI_N_known}.
They also studied other ensembles in \cref{tab:gap_Painleve}.
Among them, the $q$-Krawtchouk ensemble is excluded in \cref{thm:main_qPVI} by the assumption $\tilde{\xi} \not\in q^{\mathbb{Z}_{\ge 0}}$.
Arinkin and Borodin~\cite{Arinkin:2009} showed that the gap probabilities for a wide class of the discrete ensembles are given by the $\tau$-functions for linear difference systems.
Knizel~\cite{Knizel2016} and Dzhamay and Knizel~\cite{Dzhamay:2020} applied the $q$-analogue of this approach to the $q$-Hahn and the $q$-Racah ensembles.
The formula~\eqref{eq:intro_gap} has the same structure as that in~\cite[Theorem 1.3]{Knizel2016}.
In contrast to these ensembles, $\mu_{qz}$ with general $(\xi,\tilde{\xi})$ is not an ensemble with a finite number of particles.
In addition, we discuss the distribution of the length $\ell(\lambda)$ and the shift of $\eta^2$.

\paragraph{Orthogonal polynomials on the unit circle}
For $0 < q < 1$, $0 < \eta' < 1$, and $\xi' = \xi^*$, where $\xi^*$ is the complex conjugate of $\xi$, the biorthogonal polynomials on the unit circle reduce to the orthogonal polynomials studied by Biane~\cite{Biane:2014} after the rescaling of the variable.
Biane derived a discrete Painlevé equation with respect to the degree, which is associated with the surface of type $A_3^{(1)}$.
We extend this equation to the case $\xi' \neq \xi^*$, transform it to $q$-P$(A_3^{(1)})$ of the form in~\cite{Jimbo1996}, and relate it to $F_{qz}(n)$.
See \cref{rem:Biane} for the comparison.

\paragraph{Deformed little $q$-Jacobi polynomials}
Ormerod, Witte, and Forrester~\cite{Ormerod:2011} obtained $q$-P$(A_3^{(1)})$ from a deformation of the little $q$-Jacobi polynomials, where the independent variable is a parameter of the weight function.
The equation with respect to $\eta^2$ for $F_{qz}(n)$ agrees with their equation (\cref{rem:eta_OWF}).
We obtain it for the determinant $Z_n^{(k)}$ with any $k \in \mathbb{Z}$.

\paragraph{Random plane partitions}
Let $\Lambda = (\Lambda_{i,j})_{1 \le i \le m, 1 \le j \le m'}$ be a plane partition.
Betea and Occelli~\cite{Betea:2025} studied random plane partitions with the weight
\begin{align}
    q_1^{V_-} \eta'^{2T} q_2^{V_+} \, ,
\end{align}
where $V_-$, $T$, and $V_+$ are the sums of the entries $\Lambda_{i,j}$ with $i > j$, $i = j$, and $i < j$, respectively.
For $q_1 = q_2 = q$ with $0 < q < 1$ and $0 < \eta' < 1$, the main diagonal slice, $\lambda = (\Lambda_{i,i})_{i \ge 1}$, is described by $\mu_{qz}$ with $\xi = q^m$ and $\tilde{\xi} = q^{-m'}$.
The other slices are also described by $\mu_{qz}$.
The parameters $(\xi,\tilde{\xi},\eta^2)$ are replaced with $(q^{-r} \xi, \tilde{\xi}, q^r \eta^2)$ for the slice $(\Lambda_{i+r,i})_{i \ge 1}$ with $0 \le r \le m - 1$, and with $(\xi, q^r \tilde{\xi}, \eta^2)$ for the slice $(\Lambda_{i,i+r})_{i \ge 1}$ with $0 \le r \le m' - 1$.
Moreover, by the Robinson--Schensted--Knuth correspondence, $\lambda_1$ obeys the same distribution as the last passage time $L$ for the independent random variables $(\omega_{i,j})_{1 \le i \le m, 1 \le j \le m'}$ with the geometric distributions, $\mathbb{P}[\omega_{i,j} \ge l] = (\eta'^2 q^{i+j-2})^l$ for $l \in \mathbb{Z}_{\ge 0}$~\cite{Johansson:2000CMP}.
Here, $L$ is the maximum of $\sum_{(i,j) \in \pi} \omega_{i,j}$ over the lattice paths $\pi$ from $(1,1)$ to $(m,m')$, where each step increases either $i$ or $j$ by one.
See also~\cite{Byun:2026} for the fluctuations of $L$.

Betea and Occelli suggested deriving Painlevé-type equations for the gap probability in the hard edge limit of this model, where $q_1, q_2, \eta' \to 1$ and $m, m' \to \infty$.
Before taking the limit, \cref{thm:main_qPVI} provides $q$-P$(A_3^{(1)})$ for the distribution functions of the largest part of each slice and of $L$ in the case $q_1 = q_2$.

\paragraph{Harnad duality}
For linear differential systems, the Harnad duality, together with other transformations, yields the symmetries of the Painlevé equations found by Okamoto~\cite{Okamoto:1987PVI,Okamoto:1987PV,Okamoto:1986}; see Boalch~\cite{Boalch:2012}, and also~\cite{Yamakawa:2011} for the relation to the middle convolution.
Harnad and Its~\cite{Harnad:2002} studied the dual RHPs associated with integrable kernels, and showed in a special scalar case that the two kernels are related by the Fourier--Laplace transform.
For the $q$-difference case, the symmetry of $q$-P$(A_3^{(1)})$ was studied in terms of the $q$-middle convolution~\cite{Sasaki:2022}.
Adachi and Nobukawa~\cite{Adachi:2026} introduced the $q$-middle Laplace transform as a $q$-analogue of the Harnad duality, which exchanges the multiplication by the variable and the $q$-derivative.
They showed that it maps the linear system of~\cite{Jimbo1996} for $q$-P$(A_3^{(1)})$ to that of rank three.
In contrast, the duality in this paper exchanges the multiplication by the spectral parameter and the $q$-shift operator, and maps the system of rank two to that of the same type.
In addition, it relates the solutions to the two $q$-RHPs by a $q$-analogue of the Fourier--Laplace transform.

\paragraph{\texorpdfstring{$\tau$}{tau}-functions of the $q$-Painlevé VI equation}
Tsuda and Masuda~\cite{Tsuda:2006} formulated $q$-P$(A_3^{(1)})$ in terms of the $\tau$-functions with the action of the affine Weyl group of type $D_5^{(1)}$, and derived their bilinear relations.
Moriyama and Nosaka~\cite{Moriyama:2023} obtained the bilinear relations with respect to the shifts of the parameters for the partition functions of the $\mathcal{N}=4$ Chern--Simons matrix model.
Desiraju and Roffelsen~\cite{Desiraju:2026} constructed a $\tau$-function of $q$-P$(A_3^{(1)})$ from the associated RHP as a Fredholm determinant.
In this paper, we consider special solutions, for which the determinants are explicit.
They are the Toeplitz determinant $Z_n^{(k)}$ of finite size and the Fredholm determinant of the basic hypergeometric kernel~\eqref{eq:q2F1_kernel}, which are interpreted in terms of the measure on partitions and the non-intersecting paths.

\subsection*{Acknowledgments}

The author is supported by the EIPHI Graduate School (No.~ANR-17-EURE-0002) and by the Bourgogne-Franche-Comté region.
%
%\subsection*{Use of AI tools}
%
The author used Claude Opus 5.6 (Anthropic) and ChatGPT 6.2 Sol (OpenAI) in the preparation of this paper.
Claude was used for exploring and checking the derivations, for symbolic and numerical computations, for searching the literature, and for drafting and editing the text.
ChatGPT was used for proofreading and for suggesting improvements to the proofs.
The SymPy scripts provided as ancillary files were also written using Claude.
The author has verified the results and the references, and takes full responsibility for the content of the paper and the ancillary files.

\section{$q$-deformed $z$-measure}\label{sec:preliminaries}

In this section, we define the Schur measure and its specializations: the Poissonized Plancherel measure, the $q$-Plancherel measure, the $z$-measure, and the $q$-deformed $z$-measure.
We then discuss their correlation kernels and distribution functions.

\subsection{Partitions and correlation functions}

\paragraph{Partition}
A partition is a non-increasing sequence of non-negative integers, $\lambda = (\lambda_1 \ge \lambda_2 \ge \cdots \ge 0)$, with finitely many nonzero elements; see~\cite{Macdonald:1997} for details.
We denote the set of partitions by $\mathsf{P}$, and the empty partition by $\varnothing$.
We define the length and the size of $\lambda$ by $\ell(\lambda) = \#\{ i \mid \lambda_i > 0 \}$ and $|\lambda| = \sum_{i \ge 1} \lambda_i$.
We identify $\lambda$ with its Young diagram, $\{ (i,j) \in \mathbb{Z}_{>0}^2 \mid 1 \le j \le \lambda_i \}$, whose elements are called boxes and denoted by $\square = (i,j) \in \lambda$.
We denote by $\lambda^{\rmT}$ the transposition of $\lambda$, which is given by $\lambda_j^{\rmT} = \#\{ i \mid \lambda_i \ge j \}$.
In particular, we have $\ell(\lambda) = \lambda_1^{\rmT}$.
We define the content and the hook length of $(i,j) \in \lambda$, and the function $b(\lambda)$ by
\begin{align}
    c(i,j) = j - i \, , \qquad
    h(i,j) = \lambda_i + \lambda_j^{\rmT} - i - j + 1 \, , \qquad
    b(\lambda) = \sum_{i=1}^{\ell(\lambda)} (i-1) \lambda_i \, .
\end{align}

\paragraph{Correlation function}
Let $\mu$ be a normalized complex measure on the set of partitions, i.e., a function $\mu : \mathsf{P} \to \mathbb{C}$ with $\sum_{\lambda \in \mathsf{P}} |\mu(\lambda)| < \infty$ and $\sum_{\lambda \in \mathsf{P}} \mu(\lambda) = 1$.
It is a probability measure if $\mu(\lambda) \ge 0$ for all $\lambda \in \mathsf{P}$.
We denote by $\mathbb{P}[\,\cdot\,]$ the sum of $\mu(\lambda)$ over the partitions obeying the given condition, which is the probability if $\mu$ is a probability measure.
We assign to each partition a subset of the half-integers $\mathbb{Z}' := \mathbb{Z} + \frac{1}{2}$, $\Xi(\lambda) = \{ \lambda_i - i + \frac{1}{2} \mid i \in \mathbb{Z}_{>0} \}$.
The measure $\mu$ is called determinantal if there exists a function $K : \mathbb{Z}'^2 \to \mathbb{C}$ such that
\begin{align}
    \mathbb{P}[\{ r_1,\ldots,r_k \} \subset \Xi(\lambda)] = \det_{1 \le i, j \le k} K(r_i,r_j)
\end{align}
for any $k \ge 1$ and any mutually distinct $r_1, \ldots, r_k \in \mathbb{Z}'$.
The left-hand side is called the correlation function, and $K$ is called a correlation kernel of $\mu$.
The correlation kernel is not unique:
For any $f : \mathbb{Z}' \to \mathbb{C}^\times$, the kernel $f(r) K(r,s) f(s)^{-1}$ provides the same correlation functions.

\subsection{Schur measure}

Let $\tschur = (t_n)_{n \in \mathbb{Z}_{>0}}$ be a sequence of parameters.
We define the complete symmetric functions $h_k(\tschur)$ and the Schur function by
\begin{align}
    H(z) = \sum_{k \ge 0} h_k(\tschur) z^k = \exp \left( \sum_{n \ge 1} t_n z^n \right) \, , \qquad
    s_\lambda(\tschur) = \det_{1 \le i, j \le \ell(\lambda)} h_{\lambda_i - i + j}(\tschur) \, , \label{eq:h_generating_fn}
\end{align}
where $h_k(\tschur) = 0$ for $k < 0$, and $s_\varnothing(\tschur) = 1$.
For $t_n = \frac{1}{n} \sum_{i \ge 1} x_i^n$, they are symmetric functions of $(x_i)_{i \in \mathbb{Z}_{>0}}$.

Let $\tschur = (t_n)_{n \in \mathbb{Z}_{>0}}$ and $\tilde{\tschur} = (\tilde{t}_n)_{n \in \mathbb{Z}_{>0}}$ be sequences of parameters with $\sum_{n \ge 1} n |t_n|^2 < \infty$ and $\sum_{n \ge 1} n |\tilde{t}_n|^2 < \infty$.
We define the Schur measure on the set of partitions by
\begin{align}
    \mu_\text{S}(\lambda) = \frac{1}{Z(\tschur,\tilde{\tschur})} s_\lambda(\tschur) s_\lambda(\tilde{\tschur}) \, , \qquad
    Z(\tschur,\tilde{\tschur}) = \sum_{\lambda \in \mathsf{P}} s_\lambda(\tschur) s_\lambda(\tilde{\tschur}) = \exp \left( \sum_{n \ge 1} n t_n \tilde{t}_n \right) \, ,
\end{align}
where the second equality for the normalization factor is the Cauchy identity.

\begin{theorem}[\cite{Okounkov:2001SM}]\label{thm:Schur_kernel}
    Define the auxiliary function,
    \begin{align}
        \mathbb{J}(z;\tschur,\tilde{\tschur}) = \exp \left( \sum_{n \ge 1} ( t_n z^n - \tilde{t}_n z^{-n} ) \right) \, , \qquad \mathbb{J}(z;\tilde{\tschur},\tschur) = \mathbb{J}(z^{-1};\tschur,\tilde{\tschur})^{-1} \, .
        \label{eq:J_aux_fn}
    \end{align}
    Assume that the series in the exponent of $\mathbb{J}(z;\tschur,\tilde{\tschur})$ converges absolutely in a non-empty open annulus centered at the origin.
    Then, the Schur measure is determinantal with a correlation kernel given by
    \begin{align}
        K(r,s) = \frac{1}{(2 \pi \ii)^2} \oint_{|z| > |w|} \frac{\mathbb{J}(z;\tschur,\tilde{\tschur}) \mathbb{J}(w^{-1};\tilde{\tschur},\tschur)}{z - w} \frac{\dd{z} \dd{w}}{z^{r+\frac{1}{2}} w^{-s+\frac{1}{2}}}
        \, , \label{eq:Schur_kernel}
    \end{align}
    where the integration contours are counterclockwise circles centered at the origin in this annulus with $|z| > |w|$.
\end{theorem}

\begin{proposition}\label{prop:Schur_series}
    Let $\mathbb{Z}'_{>0} = \{ \frac{1}{2}, \frac{3}{2}, \ldots \}$.
    The correlation kernel~\eqref{eq:Schur_kernel} has the series expansion,
    \begin{align}
        K(r,s) = \sum_{k \in \mathbb{Z}'_{>0}} \mathcal{J}_{r+k} \tilde{\mathcal{J}}_{s+k} \, ,
    \end{align}
    where $\mathcal{J}_n$ and $\tilde{\mathcal{J}}_n$ are defined for $n \in \mathbb{Z}$ by
    \begin{align}
        \mathcal{J}_n = \frac{1}{2 \pi \ii} \oint \mathbb{J}(z;\tschur,\tilde{\tschur}) \frac{\dd{z}}{z^{n+1}} \, , \qquad 
        \tilde{\mathcal{J}}_n = \frac{1}{2 \pi \ii} \oint \mathbb{J}(z;\tilde{\tschur},\tschur) \frac{\dd{z}}{z^{n+1}} \, .
    \end{align}
    The integration contours are counterclockwise circles centered at the origin, where $z$ is in the annulus above for $\mathcal{J}_n$, and $z^{-1}$ is in the annulus for $\tilde{\mathcal{J}}_n$.
\end{proposition}
This expansion follows from $\frac{1}{z-w} = \sum_{k \in \mathbb{Z}'_{>0}} z^{-k-\frac{1}{2}} w^{k-\frac{1}{2}}$ for $|z| > |w|$.

\subsection{Plancherel and $q$-Plancherel measures}\label{sec:qPlancherel}

\paragraph{Notation}
Let $q \in \mathbb{C}$ with $0 < |q| < 1$.
We fix a branch of $\log q$, and set $q^\nu = \ee^{\nu \log q}$ for $\nu \in \mathbb{C}$.
For $0 < q < 1$, we take $\log q \in \mathbb{R}$.
The limit $q \to 1$ is always taken with $0 < q < 1$.
We define the $q$-shifted factorial and the basic hypergeometric series by
\begin{gather}
    (z;q)_n = \prod_{m=0}^{n-1} (1 - z q^m) = \frac{(z;q)_\infty}{(z q^n;q)_\infty} \, , \qquad (z;q)_\infty = \prod_{m=0}^{\infty} (1 - z q^m) \, , \\
    {}_2\phi_1(a,b;c;q,x) = \sum_{n = 0}^\infty \frac{(a,b;q)_n}{(q,c;q)_n} \, x^n \, ,
\end{gather}
where $(x_1,\ldots,x_k;q)_n = (x_1;q)_n \cdots (x_k;q)_n$.
We use Heine's transformation formulas~\cite[(1.4.1) and (1.4.3)]{Gasper2004},
\begin{subequations}\label{eq:Heine}
\begin{align}
    {}_2\phi_1(a,b;c;q,x) & = \frac{(b,ax;q)_\infty}{(c,x;q)_\infty} \, {}_2\phi_1(c/b,x;ax;q,b) \label{eq:Heine_1} \\
    & = \frac{(abx/c;q)_\infty}{(x;q)_\infty} \, {}_2\phi_1(c/a,c/b;c;q,abx/c) \, , \label{eq:Heine_3}
\end{align}
\end{subequations}
where the arguments of the series are assumed to be inside the unit circle.
We denote the plethystic exponential of a function $f$ with $f(0,\ldots,0) = 0$ by $\operatorname{PE}[f(x_1,\ldots,x_k)] = \exp \left( \sum_{n \ge 1} \frac{1}{n} f(x_1^n,\ldots,x_k^n) \right)$.

\paragraph{Plancherel measure}
Let $\eta > 0$.
Setting $t_n = \tilde{t}_n = \eta \delta_{n,1}$, the Schur measure becomes the Poissonized Plancherel measure~\cite{Baik:1999JAMS,Brodin:2000},
\begin{align}
    \mu_\text{P}(\lambda) = \ee^{-\eta^2} \eta^{2|\lambda|} \prod_{\square \in \lambda} \frac{1}{h(\square)^2} \, .
\end{align}
The conditional probability of $\lambda$ for given $|\lambda| = n$ is the Plancherel measure of the symmetric group of degree $n$.

\paragraph{$q$-Plancherel measure}
Let $q, \eta \in \mathbb{C}$ with $0 < |q| < 1$ and $|\eta| < 1$.
Setting
\begin{align}
    t_n = \frac{\eta^n}{n (1 - q^n)} \, , \qquad
    \tilde{t}_n = \frac{\eta^n}{n (1 - q^{-n})} \, , \label{eq:qP_specialization}
\end{align}
the Schur measure becomes the $q$-Plancherel measure,
\begin{align}
    \mu_{q\text{P}}(\lambda) = \prod_{n \ge 1} \frac{1}{(1 - \eta^2 q^n)^n} \, \eta^{2|\lambda|} \prod_{\square \in \lambda} \frac{1}{(1 - q^{h(\square)})(1 - q^{-h(\square)})} \, , \label{eq:qP_measure}
\end{align}
which is a normalized complex measure.
For $0 < q < 1$, it is a probability measure if and only if $\eta^2 \le 0$, since $(1 - q^h)(1 - q^{-h}) < 0$ for $h \ge 1$.
This measure was studied by Eynard~\cite{Eynard:2008mt}.
Replacing $\eta^2$ with $-(1-q)^2 \eta^2$ for fixed $\eta > 0$, we have $\lim_{q\to 1} \mu_{q\text{P}}(\lambda) = \mu_\text{P}(\lambda)$ for each $\lambda \in \mathsf{P}$.

\paragraph{Squared type}
The squared-type $q$-Plancherel measure~\cite{Fulman1997,Fulman2002,Kimura:2025eev} is the specialization with $t_n = \tilde{t}_n = \frac{\eta'^n}{n (1 - q^n)}$ instead of~\eqref{eq:qP_specialization}, where $\eta'$ is a parameter with $|\eta'| < 1$, which corresponds to that in~\eqref{eq:prime_param}.
Its weight is proportional to $\eta'^{2|\lambda|} q^{2b(\lambda)} \prod_{\square \in \lambda} (1 - q^{h(\square)})^{-2}$.
It is different from $\mu_{q\text{P}}$, since it is not invariant under the transposition.
The name $q$-Plancherel measure is also used for another measure, which is associated with the Hecke algebra of the symmetric group~\cite{Kerov1993,Strahov2008,Feray:2012}.

\subsection{$z$-measure and its $q$-deformation}\label{sec:z_measure}

\paragraph{$z$-measure}
Let $0 < \eta < 1$ and $z, z' \in \mathbb{C}$.
Setting
\begin{align}
    t_n = \frac{z \eta^n}{n} \, , \qquad \tilde{t}_n = \frac{z' \eta^n}{n} \, , \label{eq:specialization_z_meas}
\end{align}
the Schur measure becomes the $z$-measure,
\begin{align}
    \mu_{z}(\lambda) = \mu_z(\lambda;z,z',\eta) = (1-\eta^2)^{zz'} \eta^{2|\lambda|} \prod_{\square \in \lambda} \frac{(c(\square) + z)(c(\square)+z')}{h(\square)^2} \, .
\end{align}
Here, $z$ and $z'$ are the parameters of the measure, and should be distinguished from the variable $z$ of the functions $H(z)$ and $\mathbb{J}(z;\tschur,\tilde{\tschur})$.
For fixed size $|\lambda| = n$, the conditional distribution of $\lambda$ is the measure on the partitions of $n$ introduced by Kerov, Olshanski, and Vershik~\cite{Kerov:1993}.
Therefore, $\mu_z$ is the mixture of the measures of~\cite{Kerov:1993} for $n \in \mathbb{Z}_{\ge 0}$, where the size $|\lambda|$ obeys the negative binomial distribution~\cite{Borodin:2000CMP}.
We have $\mu_z(\lambda) > 0$ for all $\lambda \in \mathsf{P}$ if and only if $z' = z^*$ with $z \in \mathbb{C} \setminus \mathbb{Z}$ (principal series), or $z, z' \in (m,m+1)$ for some $m \in \mathbb{Z}$ (complementary series).
In the limit $M \to \infty$ with $z = z' = M$ and $\eta$ replaced with $\eta/M$, $\mu_z$ reduces to the Plancherel measure.

\paragraph{$q$-deformed $z$-measure}
We use the following specialization of the Schur function~\cite[Section~I.3, Ex.3]{Macdonald:1997}:
\begin{align}
    s_\lambda\left(\left\{ t_n = \frac{\eta^n}{n} \frac{1 - \xi^n}{1-q^n}\right\}\right) = \eta^{|\lambda|} q^{b(\lambda)} \prod_{\square \in \lambda} \frac{1 - \xi q^{c(\square)}}{1-q^{h(\square)}} \, . \label{eq:Schur_fn_specialization}
\end{align}
This is an identity of rational functions of $q$ and $\xi$, up to the factor $\eta^{|\lambda|}$, and hence also holds with $q$ replaced by $q^{-1}$.

\begin{definition}
    We define the $q$-deformed $z$-measure $\mu_{qz}$ as the following specialization of the Schur measure,
    \begin{align}
        t_n = \frac{\eta^n}{n} \frac{1 - \xi^n}{1 - q^n} \, , \qquad 
        \tilde{t}_n = \frac{\eta^n}{n} \frac{1 - \tilde{\xi}^n}{1 - q^{-n}} \, . \label{eq:specialization_qz_meas}
    \end{align}
    We assume $q, \eta, \xi, \tilde{\xi} \in \mathbb{C}$ with $0 < |q| < 1$, $0 < |\eta| < 1$, and $|\xi \eta|, |\tilde{\xi} \eta| < 1$.
\end{definition}

Under this assumption, the sums $\sum_{n \ge 1} n |t_n|^2$ and $\sum_{n \ge 1} n |\tilde{t}_n|^2$ converge, and hence $\mu_{qz}$ is a normalized complex measure.
We fix a branch of $\log \eta$, and set $\eta^\nu = \ee^{\nu \log \eta}$ for $\nu \in \mathbb{C}$, where we take $\log \eta \in \mathbb{R}$ for $\eta > 0$.
The measure $\mu_{qz}$ depends on $\eta$ only through $\eta^2$, and does not depend on the choice of the branches.

The rescaling $t_n \to \varsigma^n t_n$, $\tilde{t}_n \to \varsigma^{-n} \tilde{t}_n$ with $\varsigma \in \mathbb{C}^\times$ does not change the Schur measure.
Hence, $\mu_{qz}$ is also defined for
\begin{align}
    |q \eta^2| , \, |q \xi \eta^2| , \, |q \tilde{\xi} \eta^2| , \, |q \xi \tilde{\xi} \eta^2| < 1 \, . \label{eq:extended_region}
\end{align}
Indeed, we have $\tilde{t}_n = - \frac{(q \eta)^n}{n} \frac{1 - \tilde{\xi}^n}{1 - q^n}$, and we can choose $\varsigma$ such that $|\varsigma \eta|, |\varsigma \xi \eta|, |\varsigma^{-1} q \eta|, |\varsigma^{-1} q \tilde{\xi} \eta| < 1$.
The relations below extend to the region~\eqref{eq:extended_region} by analytic continuation in $\eta^2$, as long as the quantities in them are well-defined.
The basic hypergeometric series are also understood in this sense.

\begin{proposition}\label{prop:qz_measure}
    The $q$-deformed $z$-measure is explicitly given by
    \begin{align}
        \mu_{qz}(\lambda) = \operatorname{PE} \left[ \frac{\eta^2 (1 - \xi)(1 - \tilde{\xi})}{(1-q)(1-q^{-1})} \right]^{-1} \eta^{2|\lambda|} \prod_{\square \in \lambda} \frac{(1 - \xi q^{c(\square)})(1 - \tilde{\xi} q^{-c(\square)})}{(1 - q^{h(\square)})(1 - q^{-h(\square)})} \, , \label{eq:qz_measure}
    \end{align}
    where the plethystic exponential is taken with respect to $(\eta,\xi,\tilde{\xi},q)$.
    Let $0 < q < 1$.
    Then, we have $\mu_{qz}(\lambda) > 0$ for all $\lambda \in \mathsf{P}$ if and only if one of the following conditions holds:
    \begin{enumerate}
        \item[(i)] $\tilde{\xi}^{-1} = \xi^*$ with $\xi \not\in q^{\mathbb{Z}}$, and $\tilde{\xi} \eta^2 > 0$.
        \item[(ii)] $\xi, \tilde{\xi}^{-1} \in (q^{m+1}, q^m)$ for some $m \in \mathbb{Z}$, and $\eta^2 > 0$.
        \item[(iii)] $\xi, \tilde{\xi} \in (-\infty, 0]$, and $\eta^2 < 0$.
    \end{enumerate}
    Moreover, setting $\xi = q^{z}$ and $\tilde{\xi} = q^{-z'}$, we have $\lim_{q \to 1} \mu_{qz}(\lambda) = \mu_z(\lambda;z,z',\eta)$.
\end{proposition}

\begin{proof}
    The product over $\square \in \lambda$ follows from the specialization formula of the Schur function~\eqref{eq:Schur_fn_specialization} and that with $q \to q^{-1}$, where the factors $q^{b(\lambda)}$ and $q^{-b(\lambda)}$ cancel.
    The normalization factor is given by the Cauchy identity,
    \begin{align}
        Z = \exp \left( \sum_{n \ge 1} \frac{\eta^{2n}}{n} \frac{(1 - \xi^n)(1 - \tilde{\xi}^n)}{(1-q^n)(1-q^{-n})} \right) = \operatorname{PE} \left[ \frac{\eta^2 (1 - \xi)(1 - \tilde{\xi})}{(1-q)(1-q^{-1})} \right] \, ,
    \end{align}
    which converges to $(1 - \eta^2)^{-zz'}$ in the limit $q \to 1$ with $\xi = q^z$ and $\tilde{\xi} = q^{-z'}$.

    Let $0 < q < 1$.
    Since $(1 - q^h)(1 - q^{-h}) < 0$ for $h \ge 1$, and a single row and a single column contain boxes with any content $c \ge 0$ and $c \le 0$, respectively, $\mu_{qz}(\lambda) > 0$ for all $\lambda$ if and only if $Z > 0$ and $A_c := - \eta^2 (1 - \xi q^c)(1 - \tilde{\xi} q^{-c}) > 0$ for all $c \in \mathbb{Z}$.
    Assume $A_c > 0$ for all $c \in \mathbb{Z}$.
    Since $1$, $q^c$, and $q^{-c}$ are linearly independent as functions of $c$, $\eta^2 (1 + \xi \tilde{\xi})$, $\eta^2 \xi$, and $\eta^2 \tilde{\xi}$ are real.

    If $\xi \tilde{\xi} = 0$, the limits $c \to \pm \infty$ imply $\eta^2 < 0$ and $\xi, \tilde{\xi} \le 0$, which is included in (iii).
    If $\xi, \tilde{\xi} \neq 0$, we have $A_c = \tilde{\xi} \eta^2 q^{-c} (1 - \xi q^c)(1 - \tilde{\xi}^{-1} q^c)$.
    The limit $c \to \infty$ implies $\tilde{\xi} \eta^2 > 0$, and hence $(1 - \xi q^c)(1 - \tilde{\xi}^{-1} q^c) > 0$ for all $c$.
    Then, $\xi$ and $\tilde{\xi}^{-1}$ are either complex conjugate to each other, which leads to (i), or both real.
    In the real case, $1 - \xi q^c$ and $1 - \tilde{\xi}^{-1} q^c$ have the same sign for all $c$, which leads to (ii) and (iii).

    Conversely, $A_c > 0$ holds for all $c$ under each of these conditions.
    Moreover, $\eta^{2n} (1 - \xi^n)(1 - \tilde{\xi}^n)$ is real for any $n \ge 1$, and hence $Z > 0$.
\end{proof}

The conditions (i) and (ii) correspond to the principal and the complementary series of the $z$-measure.
The condition (iii) is specific to the $q$-deformed case.
At $\xi = \tilde{\xi} = 0$, $\mu_{qz}$ is the $q$-Plancherel measure~\eqref{eq:qP_measure}.
For general $\xi$ and $\tilde{\xi}$, the auxiliary function~\eqref{eq:J_aux_fn} is given by
\begin{align}
    \mathbb{J}(z;\xi,\tilde{\xi}) = \frac{(\xi \eta z, q \tilde{\xi} \eta/z;q)_\infty}{(\eta z, q \eta/z;q)_\infty} \, . \label{eq:J_qz}
\end{align}
The transposition exchanges $\xi$ and $\tilde{\xi}$, i.e., $\mu_{qz}(\lambda^{\rmT};\xi,\tilde{\xi},\eta) = \mu_{qz}(\lambda;\tilde{\xi},\xi,\eta)$, since $c(j,i) = - c(i,j)$ and the set of the hook lengths is invariant.

\paragraph{Another expression}
For $\tilde{\xi} \neq 0$, set
\begin{align}
    \xi' = \tilde{\xi}^{-1} \, , \qquad \eta' = (q \tilde{\xi})^{\frac{1}{2}} \eta \, . \label{eq:prime_param}
\end{align}
From $1 - \tilde{\xi} q^{-c} = - \tilde{\xi} q^{-c} (1 - \xi' q^c)$, $\sum_{\square \in \lambda} c(\square) = b(\lambda^{\rmT}) - b(\lambda)$, and $\sum_{\square \in \lambda} h(\square) = b(\lambda) + b(\lambda^{\rmT}) + |\lambda|$, we have
\begin{align}
    \mu_{qz}(\lambda) = \operatorname{PE} \left[ \frac{\eta'^2 (1 - \xi)(1 - \xi')}{(1-q)^2} \right]^{-1} \eta'^{2|\lambda|} q^{2b(\lambda)} \prod_{\square \in \lambda} \frac{(1 - \xi q^{c(\square)})(1 - \xi' q^{c(\square)})}{(1 - q^{h(\square)})^2} \, . \label{eq:qz_measure_squared}
\end{align}
At $\xi = \xi' = 0$, i.e., in the limit $\xi \to 0$ and $\tilde{\xi} \to \infty$ with $\eta'$ fixed, we obtain the squared-type $q$-Plancherel measure.
The conditions (i) and (ii) in \cref{prop:qz_measure} are given by $\eta'^2 > 0$ together with $\xi' = \xi^*$ or $\xi, \xi' \in (q^{m+1}, q^m)$.

\paragraph{Little $q$-Jacobi ensemble}
Let $0 < q < 1$ and $0 < \eta' < 1$.
For $\xi = q^m$ and $\xi' < q^{m-1}$ with $m \in \mathbb{Z}_{>0}$, the measure $\mu_{qz}$ is supported on partitions with $\ell(\lambda) \le m$, since the factor $1 - \xi q^{c(\square)}$ vanishes for $\square = (m+1,1)$.
Setting $l_i = \lambda_i + m - i$ for $1 \le i \le m$, we have
\begin{align}
    \mu_{qz}(\lambda) \propto \prod_{1 \le i < j \le m} (q^{l_i} - q^{l_j})^2 \prod_{i=1}^m \eta'^{2 l_i} \frac{(\xi' q^{1-m};q)_{l_i}}{(q;q)_{l_i}} \, . \label{eq:little_q_Jacobi}
\end{align}
This is the orthogonal polynomial ensemble associated with the little $q$-Jacobi polynomials, whose weight function is $(aq)^l (bq;q)_l / (q;q)_l$ with $(a,b) = (q^{-1} \eta'^2, \xi' q^{-m})$.
We regard $l_1 > \cdots > l_m \ge 0$ as the positions of $m$ particles.
The largest one is $l_1 = \lambda_1 + m - 1$, whose distribution was studied by Borodin and Boyarchenko~\cite{Borodin:2003CMP}; see \cref{rem:qPVI_N_known}.

\paragraph{Related measures}
The factor $\frac{1-\xi^n}{1-q^n}$ in~\eqref{eq:specialization_qz_meas} combines those for the $q$-Schur function~\cite{Kajiwara2001} and the $\tmac$-Schur function with $\tmac = \xi$.
The latter is used in~\cite{Greaves:2026} to define a $\tmac$-analogue of the $z$-measure.
The measure $\mu_{qz}$ is different from the Macdonald measure~\cite{Borodin:2014PTRF}.

\subsection{Correlation kernels}\label{sec:kernels}

All the measures introduced above are specializations of the Schur measure, and hence they are determinantal by \cref{thm:Schur_kernel}.
The correlation kernels of the Plancherel measure, the $z$-measure, and the squared-type $q$-Plancherel measure are the discrete Bessel kernel~\cite{Brodin:2000,Johansson2001}, the discrete ${}_2F_1$ kernel~\cite{Borodin:2000CMP,Borodin:2001MSRI,Okounkov:2000MSRI}, and the $q$-Bessel kernel~\cite{Kimura:2025eev}, respectively.
We derive the correlation kernel of the $q$-deformed $z$-measure.
We denote the Fourier coefficients of $\mathbb{J}(z;\xi,\tilde{\xi})$ in~\eqref{eq:J_qz} by
\begin{align}
    \mathcal{J}_n(\xi,\tilde{\xi}) = \oint \mathbb{J}(z;\xi,\tilde{\xi}) \frac{\dd{z}}{2 \pi \ii z^{n+1}} \, , \qquad n \in \mathbb{Z} \, ,
\end{align}
where the contour is a counterclockwise circle centered at the origin in the annulus $|q \eta| < |z| < |\eta|^{-1}$.
From the $q$-binomial theorem,
\begin{align}
    \sum_{l \ge 0} \frac{(a;q)_l}{(q;q)_l} \, x^l = \frac{(ax;q)_\infty}{(x;q)_\infty} \, , \qquad |x| < 1 \, , \label{eq:q_binomial}
\end{align}
the coefficient of $z^n$ in $\mathbb{J}(z;\xi,\tilde{\xi})$ is written in the following form with $\nu = n$,
\begin{align}
    \mathcal{J}_\nu(\xi,\tilde{\xi}) = \eta^\nu \frac{(\xi;q)_\nu}{(q;q)_\nu} \, {}_2\phi_1 \left( 
    \begin{matrix}
        \xi q^\nu , \tilde{\xi} \\ q^{\nu+1}
    \end{matrix} ; q, q \eta^2
    \right) \, , \qquad (x;q)_\nu = \frac{(x;q)_\infty}{(x q^\nu;q)_\infty} \, , \label{eq:cJ_2phi1}
\end{align}
where the right-hand side for $\nu = n < 0$ is understood as the limit $\nu \to n$.
We define $\mathcal{J}_\nu(\xi,\tilde{\xi})$ for $\nu \not\in \mathbb{Z}$ by the right-hand side.
For $0 < q < 1$, $\eta > 0$, and $|\xi q^\nu| < 1$, it is also given by the integral of $\mathbb{J}(z;\xi,\tilde{\xi}) / (2 \pi \ii z^{\nu+1})$ over the Hankel contour, where the branch cut of $z^{-\nu}$ is taken along $(-\infty,0]$.
This contour starts from $-\infty$ below the branch cut, goes around the origin counterclockwise in the annulus above, and returns to $-\infty$ above the branch cut.
The agreement is shown by summing up the residues at $z = \eta^{-1} q^{-m}$ for $m \in \mathbb{Z}_{\ge 0}$, and applying~\eqref{eq:Heine_1}.
Hence, the linear relations among $\mathcal{J}_n$ obtained from the change of the variable $z \to qz$ and the partial fraction expansion also hold for $\mathcal{J}_\nu$ in this case.
They extend to any $\nu$ and to complex $q$ and $\eta$ by analytic continuation.
We define
\begin{align}
    \mathcal{P}_\nu = \eta^\nu \frac{(\xi;q)_\nu}{(q;q)_\nu} \, {}_2\phi_1 \left( 
    \begin{matrix}
        \xi q^\nu , q \tilde{\xi} \\ q^{\nu+1}
    \end{matrix} ; q, \eta^2
    \right) \, , \qquad
    \mathcal{Q}_\nu = \eta^\nu \frac{(q \xi;q)_\nu}{(q;q)_\nu} \, {}_2\phi_1 \left( 
    \begin{matrix}
        \xi q^{\nu+1} , \tilde{\xi} \\ q^{\nu+1}
    \end{matrix} ; q, q \eta^2
    \right) \, . \label{eq:PQ_def}
\end{align}
For $\nu = n \in \mathbb{Z}$, they are the coefficients of $z^n$ in $\mathbb{J}(z;\xi,\tilde{\xi}) / (1 - \eta/z)$ and $\mathbb{J}(z;\xi,\tilde{\xi}) / (1 - \xi \eta z)$, respectively, expanded in the annulus $|\eta| < |z| < |\eta|^{-1}$.

\begin{theorem}\label{thm:q2F1_kernel}
    The correlation kernel of the $q$-deformed $z$-measure is given by
    \begin{align}
        K_{qz}(r,s) = \mathsf{c}_{qz} \, (q \tilde{\xi})^{s+\frac{1}{2}} \frac{(\tilde{\xi}^{-1};q)_{s+\frac{1}{2}}}{(\xi;q)_{s+\frac{1}{2}}} \, \frac{\mathcal{P}_{r+\frac{1}{2}} \mathcal{Q}_{s-\frac{1}{2}} - \mathcal{Q}_{r-\frac{1}{2}} \mathcal{P}_{s+\frac{1}{2}}}{q^r - q^s} \, , \qquad
        \mathsf{c}_{qz} = \frac{q^{-\frac{1}{2}} \eta (1 - \xi)}{1 - \xi \eta^2} \frac{(\eta^2;q)_\infty}{(q \xi \tilde{\xi} \eta^2;q)_\infty} \, , \label{eq:q2F1_kernel}
    \end{align}
    for $r, s \in \mathbb{Z}'$, where the diagonal part is given by the limit $r \to s$.
    For $\xi$ or $\tilde{\xi} \in q^{\mathbb{Z}}$, and for $\tilde{\xi} = 0$, the right-hand side is understood as the limit.
    We call it the basic hypergeometric kernel.
\end{theorem}

\begin{proof}
    Set $\mathbb{J}(z) = \mathbb{J}(z;\xi,\tilde{\xi})$ and
    \begin{align}
        \varphi(z) = \frac{\mathbb{J}(qz)}{\mathbb{J}(z)} = \frac{(1 - \eta z)(1 - \tilde{\xi} \eta/z)}{(1 - \xi \eta z)(1 - \eta/z)} \, . \label{eq:phi_ratio}
    \end{align}
    Applying the change of variables $(z,w) \to (qz,qw)$ to the integral formula of the kernel, we obtain
    \begin{align}
        (q^{r-s} - 1) K_{qz}(r,s) = \oint_{|z|>|w|} \frac{\mathbb{J}(z)}{\mathbb{J}(qw)} \frac{\varphi(z) - \varphi(w)}{z - w} \frac{\dd{z} \dd{w}}{(2 \pi \ii)^2 z^{r+\frac{1}{2}} w^{-s+\frac{1}{2}}} \, .
    \end{align}
    From the partial fraction expansion of $\varphi(z)$, $(\varphi(z) - \varphi(w))/(z-w)$ is a sum of two terms proportional to $((z - \eta)(w - \eta))^{-1}$ and $((1 - \xi \eta z)(1 - \xi \eta w))^{-1}$, so that the double integral is factorized.
    The integrals over $z$ are given by~\eqref{eq:PQ_def}, and those over $w$ are also written in terms of ${}_2\phi_1$ in the same way from the $q$-binomial theorem.
    Applying~\eqref{eq:Heine_3} to the latter, we obtain~\eqref{eq:q2F1_kernel} for $r \neq s$.

    For the diagonal part, we fix $s \in \mathbb{Z}'$, and extend the series in \cref{prop:Schur_series} to general $r$ by $\mathcal{J}_\nu$ with $\nu \not\in \mathbb{Z}$.
    By the argument below~\eqref{eq:cJ_2phi1}, this series agrees with the right-hand side of~\eqref{eq:q2F1_kernel} for general $r$ with $q^r \neq q^s$.
    Since the series is continuous at $r = s$, $K_{qz}(s,s)$ is given by the limit $r \to s$ of~\eqref{eq:q2F1_kernel}.
    The cases $\xi$ or $\tilde{\xi} \in q^{\mathbb{Z}}$ and $\tilde{\xi} = 0$ also follow by continuity, since the series is continuous in $(\xi,\tilde{\xi})$.
\end{proof}

\paragraph{Limits of the kernel}
For $\xi = \tilde{\xi} = 0$, which corresponds to the $q$-Plancherel measure, we have $\mathcal{P}_\nu = \ii^{-\nu} J_\nu^{(1)}(2 \ii \eta;q)$ and $\mathcal{Q}_\nu = \ii^{-\nu} q^{-\frac{\nu}{2}} J_\nu^{(1)}(2 \ii q^{\frac{1}{2}} \eta;q)$ with Jackson's first $q$-Bessel function,
\begin{align}
    J_\nu^{(1)}(x;q) = \frac{(q^{\nu+1};q)_\infty}{(q;q)_\infty} \left(\frac{x}{2}\right)^\nu {}_2\phi_1(0,0;q^{\nu+1};q,-x^2/4) \, .
\end{align}
In the limit to the squared type, \eqref{eq:q2F1_kernel} reduces to the $q$-Bessel kernel~\cite{Kimura:2025eev} up to conjugation.
For $q \to 1$ with $\xi = q^z$ and $\tilde{\xi} = q^{-z'}$, \eqref{eq:q2F1_kernel} reduces to the discrete ${}_2F_1$ kernel~\cite[Theorem 3.3]{Borodin:2000CMP} up to conjugation, after $\Xi(\lambda)$ is replaced with its complement on the negative part of $\mathbb{Z}'$.

\begin{remark}\label{rem:CGO}
    The kernel~\eqref{eq:q2F1_kernel} is a limit of the basic hypergeometric kernel of Cuenca, Gorin, and Olshanski~\cite{Cuenca:2021}, which is the correlation kernel for the $q$-deformation of the $zw$-measures~\cite{Gorin:2016}.
    Let $0 < q < 1$.
    In the notation of~\cite{Cuenca:2021}, their kernel $K^{\alpha,\beta,\gamma,\delta}(x,y)$ is defined for $x, y \in \zeta_- q^{\mathbb{Z}} \sqcup \zeta_+ q^{\mathbb{Z}}$ with $\zeta_- < 0 < \zeta_+$.
    We set
    \begin{align}
        \xi = \frac{q \delta}{\beta} \, , \qquad \tilde{\xi} = \frac{\alpha}{q \delta} \, , \qquad \eta^2 = \frac{\beta}{q \gamma} \, , \label{eq:CGO_param}
    \end{align}
    and take the limit $\delta \to \zeta_+^{-1}$ with $\alpha/\delta$, $\beta/\delta$, and $\gamma/\delta$ fixed.
    Then, $K^{\alpha,\beta,\gamma,\delta}(\zeta_+ q^{-r-\frac{1}{2}}, \zeta_+ q^{-s-\frac{1}{2}})$ converges to $K_{qz}(r,s)$ up to conjugation for $r, s \in \mathbb{Z}'$.
    If $x$ or $y$ is in $\zeta_- q^{\mathbb{Z}}$, $K^{\alpha,\beta,\gamma,\delta}(x,y)$ converges to zero.

    We give an outline of the derivation.
    At $x = \delta^{-1} q^{-\nu}$, the two functions in the numerator of $K^{\alpha,\beta,\gamma,\delta}$ are proportional to the following ones, where the ratio of the two proportionality factors does not depend on $\nu$,
    \begin{subequations}\label{eq:CGO_PQ}
    \begin{align}
        \widehat{\mathcal{P}}_\nu & = q^\nu \eta^\nu \frac{(\xi;q)_\nu}{(q;q)_\nu} \, {}_2\phi_1 \left(
        \begin{matrix}
            \xi q^\nu , q \tilde{\xi} \\ q^{\nu+1}
        \end{matrix} ; q, q \eta^2
        \right) = \frac{(1 - \eta^2) \mathcal{P}_\nu - \eta (1 - \xi) \mathcal{Q}_{\nu-1}}{1 - \xi \eta^2} \, , \\
        \widehat{\mathcal{Q}}_{\nu-1} & = \eta^{\nu-1} \frac{(q \xi;q)_{\nu-1}}{(q;q)_{\nu-1}} \, {}_2\phi_1 \left(
        \begin{matrix}
            \xi q^\nu , \tilde{\xi} \\ q^\nu
        \end{matrix} ; q, \eta^2
        \right) = \frac{\eta (1 - \tilde{\xi}) \mathcal{P}_\nu + (1 - \xi \tilde{\xi} \eta^2) \mathcal{Q}_{\nu-1}}{1 - \xi \eta^2} \, .
    \end{align}
    \end{subequations}
    The second equalities follow from the partial fraction expansion of the generating functions of $\widehat{\mathcal{P}}_n$ and $\widehat{\mathcal{Q}}_{n-1}$ for $\nu = n \in \mathbb{Z}$, and extend to any $\nu$ as explained below~\eqref{eq:cJ_2phi1}.
    Since the coefficients do not depend on $\nu$, the numerator of $K^{\alpha,\beta,\gamma,\delta}$ is proportional to that of~\eqref{eq:q2F1_kernel}, where the determinant of the coefficients is $(1 - \tilde{\xi} \eta^2)/(1 - \xi \eta^2)$.
    The constant prefactor of $K^{\alpha,\beta,\gamma,\delta}$ contains $\theta_q(\delta \zeta_+)$ with $\theta_q(z) = (z,q/z;q)_\infty$, which vanishes in the limit.
    For $x, y \in \zeta_+ q^{\mathbb{Z}}$, this zero is canceled by the factor $(\theta_q(\delta x) \theta_q(\delta y))^{-\frac{1}{2}}$ of $K^{\alpha,\beta,\gamma,\delta}$, while it is not completely canceled otherwise.
    The remaining factors agree with those in~\eqref{eq:q2F1_kernel} up to conjugation from $\theta_q(qz) = - z^{-1} \theta_q(z)$.
\end{remark}

\subsection{Gap probability}\label{sec:gap}

\paragraph{Distribution functions}
We define the distribution functions of $\ell(\lambda)$ and $\lambda_1$ for $N \in \mathbb{Z}_{\ge 0}$ by
\begin{align}
    F(N) = \mathbb{P}[\ell(\lambda) \le N] \, , \qquad
    \check{F}(N) = \mathbb{P}[\lambda_1 \le N] \, . \label{eq:F_def}
\end{align}
We specify the measure by the subscript: $F_\text{S}(N)$ for the Schur measure, $F_{q\text{P}}(N)$ for the $q$-Plancherel measure, and $F_{qz}(N)$ for the $q$-deformed $z$-measure.
We use the same notation for $\check{F}$, and write the parameters explicitly when necessary.
Since the largest element of $\Xi(\lambda)$ is $\lambda_1 - \frac{1}{2}$, $\check{F}(N)$ is the gap probability for the interval $I = [N+\frac{1}{2},\infty)$, i.e., the probability that $\Xi(\lambda)$ has no element in $I$.
For the Schur measure, it is given by the Fredholm determinant of the correlation kernel~\eqref{eq:Schur_kernel},
\begin{align}
    \check{F}_\text{S}(N) = \det(1 - K)_{\ell^2(I)} = \sum_{k=0}^\infty \frac{(-1)^k}{k!} \sum_{r_1,\ldots,r_k \in I} \det_{1 \le i, j \le k} K(r_i,r_j) \, , \qquad I = \left[N+\frac{1}{2},\infty\right) \, .
\end{align}
On the other hand, $F(N)$ is the gap probability for the complement $\mathbb{Z}' \setminus \Xi(\lambda)$ and the interval $(-\infty,-N-\frac{1}{2}]$, since $\ell(\lambda) = \lambda_1^{\rmT}$ and $\Xi(\lambda^{\rmT}) = - (\mathbb{Z}' \setminus \Xi(\lambda))$.

\paragraph{Toeplitz determinant}

\begin{proposition}[\cite{Gessel1990,Borodin2000}]\label{prop:Toeplitz_Schur}
    Assume $\sum_{m \ge 1} |t_m| < \infty$ and $\sum_{m \ge 1} |\tilde{t}_m| < \infty$.
    Define $I_n$ and $\check{I}_n$ for $n \in \mathbb{Z}$ by the Fourier expansions for $|z| = 1$,
    \begin{align}
        \sum_{n \in \mathbb{Z}} I_n z^n & = \exp \left( \sum_{m \ge 1} ( t_m z^m + \tilde{t}_m z^{-m} ) \right) \, , \quad
        \sum_{n \in \mathbb{Z}} \check{I}_n z^n = \exp \left( \sum_{m \ge 1} (-1)^{m-1} ( t_m z^m + \tilde{t}_m z^{-m} ) \right) \, .
    \end{align}
    Then, the distribution functions for the Schur measure are given by the Toeplitz determinants,
    \begin{align}
        F_\text{S}(N;\tschur,\tilde{\tschur}) = \frac{1}{Z(\tschur,\tilde{\tschur})} \det_{0 \le i, j \le N - 1} I_{-i + j} \, , \qquad
        \check{F}_\text{S}(N;\tschur,\tilde{\tschur}) = \frac{1}{Z(\tschur,\tilde{\tschur})} \det_{0 \le i, j \le N - 1} \check{I}_{-i + j} \, .
    \end{align}
\end{proposition}

For the $q$-Plancherel measure with the specialization~\eqref{eq:qP_specialization}, these generating functions are given by
\begin{align}
    \sum_{n \in \mathbb{Z}} I_n z^n = \frac{(q \eta/z;q)_\infty}{(\eta z;q)_\infty} \, , \qquad
    \sum_{n \in \mathbb{Z}} \check{I}_n z^n = \frac{(- \eta z;q)_\infty}{(- q \eta/z;q)_\infty} \, ,
\end{align}
which are exchanged by $z \to - q z^{-1}$.
This agrees with $F_{q\text{P}}(N) = \check{F}_{q\text{P}}(N)$, which follows from the invariance under the transposition.
For the Plancherel measure, both $I_n$ and $\check{I}_n$ are given by the modified Bessel function $I_n(2\eta)$, and $Z = \ee^{\eta^2}$~\cite{Gessel1990,Baik:1999JAMS}.

\paragraph{Shifted Toeplitz determinant}

We define the shifted Toeplitz determinants by
\begin{align}
    Z_n^{(k)} = \det_{0 \le i, j \le n-1} I_{-i+j-k} \, , \qquad
    \check{Z}_n^{(k)} = \det_{0 \le i, j \le n-1} \check{I}_{-i+j-k} \, , \label{eq:Zk_def}
\end{align}
with $I_n$ and $\check{I}_n$ in \cref{prop:Toeplitz_Schur}.
Applying the Desnanot--Jacobi identity to $Z_{n+1}^{(0)}$ and $\check{Z}_{n+1}^{(0)}$, we have for $n \ge 1$
\begin{align}
    \frac{F_\text{S}(n+1) \, F_\text{S}(n-1)}{F_\text{S}(n)^2} = 1 - \frac{Z_n^{(1)} Z_n^{(-1)}}{(Z_n^{(0)})^2} \, , \qquad
    \frac{\check{F}_\text{S}(n+1) \, \check{F}_\text{S}(n-1)}{\check{F}_\text{S}(n)^2} = 1 - \frac{\check{Z}_n^{(1)} \check{Z}_n^{(-1)}}{(\check{Z}_n^{(0)})^2} \, . \label{eq:F_ratio}
\end{align}
Thus, the ratios $Z_n^{(\pm 1)}/Z_n^{(0)}$ and $\check{Z}_n^{(\pm 1)}/\check{Z}_n^{(0)}$ determine the distribution functions, together with the initial values
\begin{align}
    F_\text{S}(0) = \check{F}_\text{S}(0) = \frac{1}{Z(\tschur,\tilde{\tschur})} \, , \qquad
    F_\text{S}(1) = \frac{I_0}{Z(\tschur,\tilde{\tschur})} \, , \qquad
    \check{F}_\text{S}(1) = \frac{\check{I}_0}{Z(\tschur,\tilde{\tschur})} \, .
\end{align}

\section{Riemann--Hilbert problem for $q$-difference systems}\label{sec:qRHP}

In this section, we discuss two Riemann--Hilbert problems (RHPs) associated with the $q$-deformed $z$-measure.
The first one is the RHP for the biorthogonal polynomials on the unit circle $\mathbb{T}$, which describes the distribution function $F_{qz}(n)$.
The second one is the discrete RHP for the basic hypergeometric functions in the kernel~\eqref{eq:q2F1_kernel}, which describes $\check{F}_{qz}(N)$.
Both of them are $q$-RHPs, i.e., the solution provides a linear $q$-difference system, whose coefficient matrix is a rational function of the spectral parameter.
Together with the shift of the degree $n$ or the edge of the lattice $N$, the linear $q$-difference system forms the Lax pair, from which we derive the $q$-Painlevé equations in \cref{sec:biOP_qP,sec:q2F1_qP}.
We assume $\xi, \tilde{\xi} \neq 0$ in this section.

\subsection{$q$-RHP for the biorthogonal polynomials on the unit circle}\label{sec:q-linear}

The first $q$-RHP is associated with the Toeplitz determinant for $F_{qz}(n)$ in \cref{prop:Toeplitz_Schur}.
We apply the general theory summarized in \cref{sec:RHP_biorthogonal} to the $q$-deformed $z$-measure.

\paragraph{Weight function}
Under the specialization~\eqref{eq:specialization_qz_meas}, the generating function of $I_n$ in \cref{prop:Toeplitz_Schur}, $\mathbb{I}(z) = \sum_{n \in \mathbb{Z}} I_n z^n$, is given by
\begin{align}
    \mathbb{I}(z) = \frac{(\xi \eta z, q \eta / z;q)_\infty}{(\eta z, q \tilde{\xi} \eta / z;q)_\infty} \, ,
\end{align}
which obeys
\begin{align}
    \frac{\mathbb{I}(qz)}{\mathbb{I}(z)} = \frac{(1 - \eta z)(1 - \eta/z)}{(1 - \xi \eta z)(1 - \tilde{\xi} \eta/z)} \quad \longrightarrow \quad
    \begin{cases}
        \xi^{-1} (1 + O(z^{-1})) & (z \to \infty) \\ 
        \tilde{\xi}^{-1} (1 + O(z)) & (z \to 0) 
    \end{cases} \, . \label{eq:I_ratio}
\end{align}

From the $q$-binomial theorem~\eqref{eq:q_binomial}, the coefficients for $n \ge 0$ are given by
\begin{align}
    I_{n} = \eta^{n} \frac{(\xi;q)_n}{(q;q)_n} \, {_2\phi_1} \left( \begin{matrix}
        \xi q^n,\tilde{\xi}^{-1} \\ q^{n+1}
    \end{matrix} ; q, q \tilde{\xi} \eta^2 \right) \, , \qquad
    I_{-n} = (q \tilde{\xi} \eta)^n \frac{(\tilde{\xi}^{-1};q)_n}{(q;q)_n} \, {_2\phi_1} \left( \begin{matrix}
        \xi,\tilde{\xi}^{-1} q^n \\ q^{n+1}
    \end{matrix} ; q, q \tilde{\xi} \eta^2 \right) \, .
\end{align}

\paragraph{Biorthogonal polynomials}
With the Toeplitz determinant $Z_n^{(k)}$ in~\eqref{eq:Zk_def}, we set
\begin{align}
    x_n^\pm = (-1)^n \frac{Z_n^{(\pm 1)}}{Z_n^{(0)}} \, , \qquad
    \kappa_n^{-2} = \frac{Z_{n+1}^{(0)}}{Z_n^{(0)}} \, .
\end{align}
Since $\mathbb{I}(z) \neq \mathbb{I}(z^{-1})$ in general, we consider the monic biorthogonal polynomials on the unit circle, $\pi_n^\pm(z) = z^n + \cdots$, defined by
\begin{align}
    \oint_{\mathbb{T}} \pi_n^\pm(z) z^{-j} \, \mathbb{I}(z^{\pm 1}) \frac{\dd{z}}{2 \pi \ii z} = \kappa_n^{-2} \delta_{n,j} \, , \qquad j = 0, \ldots, n \, ,
\end{align}
which obey $\pi_n^\pm(0) = x_n^\pm$.
These polynomials exist as long as $Z_n^{(0)} \neq 0$, which we assume in the following.
If $\mu_{qz}(\lambda) > 0$ for all $\lambda \in \mathsf{P}$ (\cref{prop:qz_measure}), this assumption holds for any $n$, since $Z_n^{(0)} = Z \, F_{qz}(n) \ge Z \, \mu_{qz}(\varnothing) = 1$.
From~\eqref{eq:F_ratio}, we have $\rho_n := \kappa_{n-1}^2 / \kappa_n^2 = 1 - x_n^+ x_n^-$.
We denote by $\tilde{(\cdot)}$ the corresponding quantities for the weight function $\tilde{\mathbb{I}}(z) = \mathbb{I}(z^{-1})$, except for the parameter $\tilde{\xi}$.
Then, we have $\tilde{x}_n^\pm = x_n^\mp$ and $\tilde{\kappa}_n = \kappa_n$.

\paragraph{$q$-RHP and Lax pair}
For $n \ge 1$, let $Y_n(z)$ be the solution to the RHP in \cref{prop:biOP_RHP} for the weight function $\mathbb{I}(z)$, which is written in terms of $\pi_n^+$, $\pi_{n-1}^-$, and their Cauchy transforms.
This RHP is the first $q$-RHP.
The poles and the zeros of $\mathbb{I}(z)$ are not located on $\mathbb{T}$, since $|\eta|$, $|\xi \eta|$, and $|\tilde{\xi} \eta|$ are smaller than one.
They appear only in the analytic continuation of $Y_n$ across $\mathbb{T}$.
For $n = 0$, we define $Y_0(z) = \begin{pmatrix} 1 & \mathsf{C}[\mathbb{I}](z) \\ 0 & 1 \end{pmatrix}$ with the Cauchy transform $\mathsf{C}$ in~\eqref{eq:Cauchy_transform}.

From \cref{prop:biOP_Lax}, the matrix $\Psi_n(z)$ defined from $Y_n(z)$ there obeys
\begin{align}
    \Psi_{n+1}(z) = U_n(z) \Psi_n(z) \, , \qquad
    \Psi_n(qz) = T_n(z) \Psi_n(z) \, ,
\end{align}
where $U_n(z)$ is given in~\eqref{eq:biOP_U}, and $T_n(z)$ is a rational function with the poles at those of $\mathbb{I}(qz)/\mathbb{I}(z)$ in~\eqref{eq:I_ratio}.
The second relation is the linear $q$-difference system associated with the $q$-deformed $z$-measure.
These relations also hold for $n = 0$, since the proof of \cref{prop:biOP_Lax} is based only on the conditions of the RHP and the value $Y_n(0)$.
From the behavior of $\Psi_n(z)$ at $z \to \infty$ and $z \to 0$, we have
\begin{align}
    T_n(z) = \frac{T_{n;1} z + T_{n;0} + T_{n;-1} z^{-1}}{{(1 - \xi \eta z)(1 - \tilde{\xi} \eta z^{-1})}} \, , \qquad
    T_{n;1} = - \eta
    \begin{pmatrix}
        q^n & 0 \\
        0 & \xi
    \end{pmatrix} \, , \quad
    T_{n;0} =
    \begin{pmatrix}
        a_n & b_n \\
        c_n & d_n
    \end{pmatrix} \, ,
    \label{eq:T-matrix}
\end{align}
and
\begin{align}
    T_{n;-1} =
    - \eta \left[ (1 - \tilde{\xi} q^n)
    \begin{pmatrix}
        x_n^+ x_n^- & - x_n^+ \\
        - \rho_n x_n^- & - x_n^+ x_n^-
    \end{pmatrix}
    +
    \begin{pmatrix}
        \tilde{\xi} q^n & 0 \\
        0 & 1
    \end{pmatrix} \right] \, .
\end{align}
The determinant is given by
\begin{align}
    \det T_n(z) = q^n \frac{(1 - \eta z)(1 - \eta/z)}{(1 - \xi \eta z)(1 - \tilde{\xi} \eta/z)} \, .
    \label{eq:T-det}
\end{align}

\paragraph{Inversion relation for $T$-matrix}
From \cref{lem:biOP_inversion}, we have the inversion relation, which relates $T_n$ to the corresponding matrix $\tilde{T}_n$ for the weight function $\tilde{\mathbb{I}}(z)$,
\begin{align}
    T_n(z)^{-1} = q^{-n} K_n \tilde{T}_n((qz)^{-1}) K_n^{-1} \, , \qquad
    K_n =
    \begin{pmatrix}
        x_n^+ & -1 \\ -\rho_n & -x_n^-
    \end{pmatrix}
    \, , \qquad
    K_n^{-1} = \tilde{K}_n \, . \label{eq:T-inversion}
\end{align}
Since $\tilde{\mathbb{I}}(qz) / \tilde{\mathbb{I}}(z)$ has the denominator $(1 - q \eta z)(1 - q^{-1} \eta z^{-1})$, we have
\begin{align}
    \tilde{T}_n(z) = \frac{\tilde{T}_{n;1} z + \tilde{T}_{n;0} + \tilde{T}_{n;-1} z^{-1}}{(1 - q \eta z)(1 - q^{-1} \eta z^{-1})} \, , \qquad
    \tilde{T}_{n;1} = - q \eta
    \begin{pmatrix}
        \tilde{\xi} q^n & 0 \\
        0 & 1
    \end{pmatrix} \, , \quad
    \tilde{T}_{n;0} =
    \begin{pmatrix}
        \tilde{a}_n & \tilde{b}_n \\
        \tilde{c}_n & \tilde{d}_n
    \end{pmatrix} \, .
\end{align}
Comparing the coefficients of $z^0$ in the numerators of both sides, and multiplying the relation by $K_n$ from the right, we obtain
\begin{subequations}\label{eq:inversion_components}
\begin{align}
    x_n^+ \tilde{a}_n - \tilde{c}_n & = x_n^+ d_n + \rho_n b_n \, , \qquad &
    x_n^+ \tilde{b}_n - \tilde{d}_n & = x_n^- b_n - d_n \, , \\
    \rho_n \tilde{a}_n + x_n^- \tilde{c}_n & = \rho_n a_n + x_n^+ c_n \, , \qquad &
    \rho_n \tilde{b}_n + x_n^- \tilde{d}_n & = x_n^- a_n - c_n \, .
\end{align}
\end{subequations}

Another relation is obtained from the determinant~\eqref{eq:T-det}.
Comparing the coefficients of $z$ in the determinant of the numerator of~\eqref{eq:T-matrix}, we have $\xi q^{-n} a_n + d_n = 1 + \xi + \xi \eta^2 (1 + \tilde{\xi})$.
In the same way, we have $q^{-n} \tilde{a}_n + \tilde{\xi} \tilde{d}_n = 1 + \tilde{\xi} + \tilde{\xi} \eta^2 (1 + \xi)$ for $\tilde{T}_n$.

\paragraph{Compatibility condition}
We consider the compatibility condition of the Lax pair, $T_{n+1}(z) U_n(z) = U_n(qz) T_n(z)$.
From the coefficients of $z$ in the numerators, we have
\begin{subequations}
\begin{gather}
    b_n = q^{-1} \eta (q^{n+1} - \xi) x_{n+1}^+ \, , \qquad
    c_n = \eta (q^{n-1} - \xi) x_{n-1}^- (1-x_n^+ x_n^-) \, , \\
    a_{n+1} - q a_n + \eta (1-q) q^n x_{n+1}^+ x_n^- = 0 \, . \label{eq:a_rec}
\end{gather}
\end{subequations}
The corresponding relations for $\tilde{T}_n$ are given by
\begin{gather}
    \tilde{b}_n = - \eta (1 - \tilde{\xi} q^{n+1}) x_{n+1}^- \, , \qquad
    \tilde{c}_n = - q \eta (1 - \tilde{\xi} q^{n-1}) x_{n-1}^+ (1-x_n^+ x_n^-) \, , \\
    \tilde{a}_{n+1} - q \tilde{a}_n + \tilde{\xi} \eta (1-q) q^{n+1} x_{n+1}^- x_n^+ = 0 \, .
\end{gather}

\subsection{$q$-RHP for the basic hypergeometric functions}\label{sec:q2F1}

The second $q$-RHP is based on the approach of Borodin~\cite{Borodin:2003Duke}, which uses the discrete RHP for the functions in the correlation kernel.
In this approach, the linear $q$-difference system is obtained by dressing the difference equation of the special function in the kernel.
We apply it to the basic hypergeometric kernel (\cref{thm:q2F1_kernel}).
We assume $\xi, \tilde{\xi}^{-1} \not\in q^{\mathbb{Z}_{\le 0}}$, so that $(\xi;q)_k$ and $(\tilde{\xi}^{-1};q)_k$ do not vanish for $k \in \mathbb{Z}_{>0}$.

\paragraph{$q$-difference equation}
We use the spectral parameter $\zeta = q^x$, so that the lattice shift $x \to x + 1$ is the $q$-shift $\zeta \to q \zeta$, and set $\zeta^{\frac{1}{2}} = q^{\frac{x}{2}}$.
Set
\begin{align}
    \mathsf{f}(\zeta) = 
    \begin{pmatrix}
        \mathcal{P}_{x+\frac{1}{2}} \\ \mathcal{Q}_{x-\frac{1}{2}}
    \end{pmatrix} \, , \qquad
    \mathsf{g}(\zeta) = \mathsf{c}_{qz} \, (q \tilde{\xi})^{x+\frac{1}{2}} \frac{(\tilde{\xi}^{-1};q)_{x+\frac{1}{2}}}{(\xi;q)_{x+\frac{1}{2}}} \, \mathsf{f}(\zeta)^\perp \, , \qquad
    \begin{pmatrix}
        u_1 \\ u_2
    \end{pmatrix}^\perp :=
    \begin{pmatrix}
        u_2 \\ - u_1
    \end{pmatrix} \, ,
\end{align}
with $\mathcal{P}_\nu$ and $\mathcal{Q}_\nu$ in~\eqref{eq:PQ_def}, and the constant $\mathsf{c}_{qz}$ in~\eqref{eq:q2F1_kernel}.
Then, the kernel is of the integrable form,
\begin{align}
    K_{qz}(x,y) = \frac{\mathsf{f}(q^x)^{\rmT} \mathsf{g}(q^y)}{q^x - q^y} \, , \qquad \mathsf{f}(\zeta)^{\rmT} \mathsf{g}(\zeta) = 0 \, .
\end{align}

\begin{proposition}\label{prop:q2F1_diff_eq}
    We have the linear $q$-difference system of rank two,
    \begin{align}
        \mathsf{f}(q\zeta) = \mathcal{A}(\zeta) \mathsf{f}(\zeta) \, , \qquad
        \mathcal{A}(\zeta)^{\rmT} \mathsf{g}(q \zeta) = q \, \mathsf{g}(\zeta) \, ,
    \end{align}
    where, with $\Delta = 1 - \xi \eta^2$,
    \begin{align}
        \mathcal{A}(\zeta) & = \frac{1}{\eta \Delta (\tilde{\xi} - q^{\frac{1}{2}} \zeta)}
        %\nonumber \\ & \quad \times
        \begin{pmatrix}
            1 - \eta^2 (1 - \tilde{\xi} + \xi \tilde{\xi}) - \Delta q^{\frac{1}{2}} \zeta & - \eta (1 - \xi)(1 - \xi \tilde{\xi} \eta^2) \\
            - \eta (1 - \tilde{\xi})(1 - \eta^2) & \eta^2 \left( 1 - \xi + \xi \tilde{\xi} (1 - \eta^2) \right) - \xi \eta^2 \Delta q^{\frac{1}{2}} \zeta
        \end{pmatrix} \, .
    \end{align}
    In particular, we have
    \begin{align}
        \det \mathcal{A}(\zeta) = \frac{1 - \xi q^{\frac{1}{2}} \zeta}{\tilde{\xi} - q^{\frac{1}{2}} \zeta} \, , \qquad
        \mathcal{A}(\infty) = 
        \begin{pmatrix}
            \eta^{-1} & 0 \\ 0 & \xi \eta
        \end{pmatrix} \, ,
    \end{align}
    and the eigenvalues of $\mathcal{A}(0)$ are given by $\eta$ and $\tilde{\xi}^{-1} \eta^{-1}$.
\end{proposition}
\begin{proof}
    The elements of $\mathsf{f}$ at $\zeta = q^r$ with $r \in \mathbb{Z}'$ are linear combinations of the Fourier coefficients of $\mathbb{J}(z) / ((1 - \xi \eta z)(z - \eta))$.
    The relation $\mathbb{J}(qz) = \varphi(z) \mathbb{J}(z)$ with $\varphi(z)$ in~\eqref{eq:phi_ratio} yields a linear relation among three adjacent coefficients, from which we obtain the equation for $\mathsf{f}$ by direct computation.
    Since the elements of $\mathcal{A}(\zeta)$ are rational in $\zeta$, it extends to general $\zeta = q^x$ by the argument below~\eqref{eq:cJ_2phi1}.
    The equation for $\mathsf{g}$ follows from $\mathcal{A}^{\rmT} (\mathcal{A} \mathsf{f})^\perp = (\det \mathcal{A}) \, \mathsf{f}^\perp$.
\end{proof}

\paragraph{$q$-RHP}
For $N \in \mathbb{Z}_{\ge 0}$, let $K_{qz}^{(N)}$ be the restriction of the kernel $K_{qz}$ to $\{ N + \frac{1}{2}, N + \frac{3}{2}, \ldots \}$, so that
\begin{align}
    \check{F}_{qz}(N) = \mathbb{P}_{qz}[\lambda_1 \le N] = \det(1 - K_{qz}^{(N)}) \, .
\end{align}
We use the same definition also for $N = -1$, where we have $\check{F}_{qz}(-1) = 0$ since $\lambda_1 \ge 0$.
From \cref{prop:Schur_series}, $K_{qz}^{(N)}$ is the product of two Hilbert--Schmidt operators, and hence is of trace class.
Therefore, $1 - K_{qz}^{(N)}$ is invertible if and only if $\check{F}_{qz}(N) \neq 0$.
We assume this condition, and define
\begin{align}
    m_N(\zeta) = 1 + \sum_{y \ge N + \frac{1}{2}} \frac{\mathsf{F}_N(q^y) \mathsf{g}(q^y)^{\rmT}}{\zeta - q^y} \, , \qquad
    \mathsf{F}_N = (1 - K_{qz}^{(N)})^{-1} \mathsf{f} \, .
\end{align}
The matrix $m_N(\zeta)$ is the solution to the following $q$-RHP:
\begin{enumerate}
    \item $m_N(\zeta)$ is analytic except for the simple poles at $\zeta = q^{N+\frac{1}{2}}, q^{N+\frac{3}{2}}, \ldots$, which accumulate at $\zeta = 0$.

    \item The residues are given by
    \begin{align}
        \operatorname*{Res}_{\zeta = q^y} m_N(\zeta) = \lim_{\zeta \to q^y} m_N(\zeta) \, \mathsf{f}(q^y) \mathsf{g}(q^y)^{\rmT} \, , \qquad y = N + \frac{1}{2}, N + \frac{3}{2}, \ldots \, .
    \end{align}

    \item The asymptotic behavior is given by $m_N(\zeta) \to 1$ as $\zeta \to \infty$.

    \item $m_N(\zeta)$ is bounded on the circles $|\zeta| = |q|^M$, $M \in \mathbb{Z}_{>0}$, as $M \to \infty$.
\end{enumerate}
As $y \to \infty$, we have $\mathsf{f}(q^y) = O(\eta^y)$ and $\mathsf{g}(q^y) = O((q \tilde{\xi} \eta)^y)$ from~\eqref{eq:PQ_def}.
Moreover, $\eta^{-\nu} \mathcal{P}_\nu$ and $\eta^{-\nu} \mathcal{Q}_\nu$ are analytic functions of $q^\nu$ near $q^\nu = 0$.
Hence, there is a constant $C' > 0$ such that $|K_{qz}(x,y)| \le C' |\eta|^x |q \tilde{\xi} \eta|^y$ for $x, y \ge N + \frac{1}{2}$, including the diagonal part.
Since $\mathsf{F}_N$ is square summable, $\mathsf{F}_N = \mathsf{f} + K_{qz}^{(N)} \mathsf{F}_N$ implies $\mathsf{F}_N(q^y) = O(\eta^y)$.
Therefore, the residues obey
\begin{align}
    \mathsf{F}_N(q^y) \mathsf{g}(q^y)^{\rmT} = O((q \tilde{\xi} \eta^2)^y) \, , \qquad |\tilde{\xi} \eta^2| < 1 \, . \label{eq:residue_bound}
\end{align}
On the circles above, we have $|\zeta - q^y| \ge C \max(|\zeta|, |q^y|)$ with a constant $C > 0$ independent of $M$ and $y$, since $y$ is a half-integer.
By dominated convergence, $m_N(\zeta)$ converges uniformly on these circles as $M \to \infty$ to
\begin{align}
    m_N(0) := 1 - \sum_{y \ge N + \frac{1}{2}} q^{-y} \, \mathsf{F}_N(q^y) \mathsf{g}(q^y)^{\rmT} \, , \label{eq:mN_zero}
\end{align}
which implies the last condition.

We show $\det m_N(\zeta) = 1$.
Since $\mathsf{f}(q^y) \mathsf{g}(q^y)^{\rmT}$ is nilpotent due to $\mathsf{f}(\zeta)^{\rmT} \mathsf{g}(\zeta) = 0$, the residue condition implies that $\det m_N(\zeta)$ has no pole at $\zeta = q^y$.
Since it is bounded on the circles above, it is entire, and is equal to its value $1$ at $\zeta = \infty$.
The uniqueness of the solution follows from the same argument for $m_N'(\zeta) m_N(\zeta)^{-1}$, where $m_N'(\zeta)$ is another solution.

The dressed function $\mathsf{F}_N(\zeta) = m_N(\zeta) \mathsf{f}(\zeta)$ is regular at the poles of $m_N(\zeta)$.
Its values at $\zeta = q^y$ for $y = N + \frac{1}{2}, N + \frac{3}{2}, \ldots$ agree with $\mathsf{F}_N = (1 - K_{qz}^{(N)})^{-1} \mathsf{f}$ on the lattice.

\paragraph{Lax pair}
The $q$-difference equation for $\mathsf{f}(\zeta)$ yields that for the dressed function.

\begin{proposition}\label{prop:q2F1_Lax}
    We have $\mathsf{F}_N(q \zeta) = \mathcal{A}_N(\zeta) \mathsf{F}_N(\zeta)$ with $\mathcal{A}_N(\zeta) = m_N(q \zeta) \mathcal{A}(\zeta) m_N(\zeta)^{-1}$, where
    \begin{align}
        \mathcal{L}_N(\zeta) = (\zeta - q^{N-\frac{1}{2}}) (\tilde{\xi} - q^{\frac{1}{2}} \zeta) \mathcal{A}_N(\zeta)
    \end{align}
    is a matrix polynomial of degree two in $\zeta$ obeying
    \begin{align}
        \det \mathcal{L}_N(\zeta) = (\zeta - q^{N-\frac{1}{2}})^2 (1 - \xi q^{\frac{1}{2}} \zeta) (\tilde{\xi} - q^{\frac{1}{2}} \zeta) \, .
    \end{align}
    Moreover, $\mathcal{A}_N(\infty) = \mathcal{A}(\infty)$, and the eigenvalues of $\mathcal{A}_N(0)$ are given by $\eta$ and $\tilde{\xi}^{-1} \eta^{-1}$ for any $N$.
\end{proposition}
\begin{proof}
    Let $\mathsf{f}^\circ$ be another solution to $\mathsf{f}^\circ(q\zeta) = \mathcal{A}(\zeta) \mathsf{f}^\circ(\zeta)$ linearly independent of $\mathsf{f}$, and set $\mathcal{W}_N(\zeta) = m_N(\zeta) (\mathsf{f}(\zeta), \mathsf{f}^\circ(\zeta))$, so that $\mathcal{A}_N(\zeta) = \mathcal{W}_N(q \zeta) \mathcal{W}_N(\zeta)^{-1}$.
    The first column of $\mathcal{W}_N$ is $\mathsf{F}_N$, while the second column has simple poles at $\zeta = q^y$ for $y \ge N + \frac{1}{2}$ with the residue $\mathsf{F}_N(q^y) \mathsf{g}(q^y)^{\rmT} \mathsf{f}^\circ(q^y)$.
    From \cref{prop:q2F1_diff_eq}, we have $\mathsf{g}(q\zeta)^{\rmT} \mathsf{f}^\circ(q\zeta) = q \, \mathsf{g}(\zeta)^{\rmT} \mathsf{f}^\circ(\zeta)$.
    Hence, this residue is given by $w q^y \mathsf{F}_N(q^y)$ with $w$ independent of $y$ and $N$.
    Then, the poles of $\mathcal{W}_N(q\zeta)$ and $\mathcal{W}_N(\zeta)$ cancel in $\mathcal{A}_N(\zeta)$, and there remain only the pole at $\zeta = q^{N-\frac{1}{2}}$ and that of $\mathcal{A}(\zeta)$ at $\zeta = \tilde{\xi} q^{-\frac{1}{2}}$.
    In particular, $\mathcal{A}_N(\zeta)$ is analytic for sufficiently small $\zeta \neq 0$.
    From~\eqref{eq:mN_zero} and $\det m_N(\zeta) = 1$, it converges to $m_N(0) \mathcal{A}(0) m_N(0)^{-1}$ uniformly on the circles $|\zeta| = |q|^M$ as $M \to \infty$.
    By the maximum principle, it is bounded near $\zeta = 0$, and hence is regular there with $\mathcal{A}_N(0) = m_N(0) \mathcal{A}(0) m_N(0)^{-1}$.
    The other properties follow from $\det m_N(\zeta) = 1$ and $m_N(\infty) = 1$.
\end{proof}

The shift of $N$ is given by
\begin{align}
    \mathsf{F}_{N+1}(\zeta) = \mathcal{B}_N(\zeta) \mathsf{F}_N(\zeta) \, , \qquad
    \mathcal{B}_N(\zeta) = m_{N+1}(\zeta) m_N(\zeta)^{-1} \, .
\end{align}
The matrices $m_N(\zeta)$ and $m_{N+1}(\zeta)$ obey the same residue conditions at $\zeta = q^y$ for $y \ge N + \frac{3}{2}$.
Therefore, $\mathcal{B}_N(\zeta)$ has a single pole at $\zeta = q^{N+\frac{1}{2}}$.
The matrices $\mathcal{A}_N(\zeta)$ and $\mathcal{B}_N(\zeta)$ form the Lax pair with the compatibility condition,
\begin{align}
    \mathcal{A}_{N+1}(\zeta) \mathcal{B}_N(\zeta) = \mathcal{B}_N(q\zeta) \mathcal{A}_N(\zeta) \, .
\end{align}

The system in \cref{prop:q2F1_Lax} is exactly the linear $q$-difference system for $q$-P$(A_3^{(1)})$ of Jimbo--Sakai~\cite{Jimbo1996} with $\tpain = q^N$:
The shift of $N$ moves two zeros of the determinant $\zeta = q^{N-\frac{1}{2}}$, while the other two zeros, $\zeta = \xi^{-1} q^{-\frac{1}{2}}$ and $\tilde{\xi} q^{-\frac{1}{2}}$, and the exponents at $\zeta = 0$ and $\infty$, i.e., the eigenvalues of $\mathcal{A}_N(0)$ and $\mathcal{A}_N(\infty)$, are fixed.

\section{$q$-Painlevé equations for the biorthogonal polynomials on the unit circle}\label{sec:biOP_qP}

In this section, we derive the $q$-Painlevé equations with respect to $n$, $\eta^2$, and $k$ from the Lax pair in \cref{sec:q-linear}.
We obtain $q$-P$(A_3^{(1)})$ in all of these cases.
In \cref{sec:k_direction_qz}, we show that these shifts and those of $(\xi,\tilde{\xi})$ generate all the translations in the extended affine Weyl group of type $D_5^{(1)}$.
In \cref{sec:k_direction}, we consider the limit to the $q$-Plancherel measure.

\subsection{Recurrence relation}\label{sec:biOP_recurrence}

We derive closed recurrence relations for $x_n^\pm$ from the Lax pair.
From~\eqref{eq:F_ratio}, they determine the distribution function $F_{qz}(n) = Z_n^{(0)}/Z$ through $F_{qz}(n+1) \, F_{qz}(n-1) / F_{qz}(n)^2 = 1 - x_n^+ x_n^-$, together with the initial values given there.

\begin{lemma}\label{lem:omega}
    For $n \ge 0$, there exists $\omega_n$ such that
    \begin{align}
    \begin{aligned}
        a_n & = q^n (1 + \tilde{\xi} \eta^2) + (1 - \tilde{\xi} q^n) \omega_n \, , \qquad &
        d_n & = 1 + \xi \eta^2 - \xi q^{-n} (1 - \tilde{\xi} q^n) \omega_n \, , \\
        \tilde{a}_n & = q^n (1 + \tilde{\xi} \eta^2) + \tilde{\xi} (\xi - q^n) \omega_n \, , \qquad &
        \tilde{d}_n & = 1 + \xi \eta^2 - q^{-n} (\xi - q^n) \omega_n \, .
    \end{aligned} \label{eq:ad_omega}
    \end{align}
\end{lemma}
\begin{proof}
    For $n = 0$, the matrix $Y_0(z)$ is upper triangular with the diagonal elements equal to 1, which implies~\eqref{eq:ad_omega} with $\omega_0 = \eta^2$.

    Let $n \ge 1$ and $x_n^\pm \neq 0$.
    Set
    \begin{align}
        \theta_n = \frac{\rho_n b_n + \tilde{c}_n}{x_n^+} \, , \qquad
        \tilde{\theta}_n = \frac{\rho_n \tilde{b}_n + c_n}{x_n^-} \, , \qquad
        \phi_n = x_n^+ \tilde{b}_n - x_n^- b_n \, .
    \end{align}
    The relations~\eqref{eq:inversion_components} imply $\tilde{\theta}_n = \theta_n$, and express $a_n$, $\tilde{a}_n$, and $\tilde{d}_n$ in terms of $(d_n, \theta_n, \phi_n)$.
    Solving them for $\xi \tilde{\xi} \neq 1$ together with the two relations obtained from the determinant below~\eqref{eq:inversion_components}, we obtain~\eqref{eq:ad_omega} with $\omega_n = \phi_n/(1 - \xi \tilde{\xi})$, and
    \begin{align}
        \theta_n = q^n (1 + \tilde{\xi} \eta^2) - (1 + \xi \eta^2) + q^{-n} (\xi - \tilde{\xi} q^{2n}) \omega_n \, . \label{eq:theta_omega}
    \end{align}
    The cases $\xi \tilde{\xi} = 1$ and $x_n^\pm = 0$ follow by continuity with respect to the parameters.
\end{proof}

\begin{theorem}\label{thm:qz_recurrence}
    The following recurrence relations hold for $n \ge 1$,
    \begin{subequations}\label{eq:qz_recurrence}
    \begin{align}
        (q^{n+1} - \xi) x_{n+1}^+ - q^2 (1 - \tilde{\xi} q^{n-1}) x_{n-1}^+ & = \frac{q}{\eta} \frac{x_n^+ \theta_n}{1 - x_n^+ x_n^-} \, , \label{eq:qz_recurrence_p} \\
        (q^{n-1} - \xi) x_{n-1}^- - (1 - \tilde{\xi} q^{n+1}) x_{n+1}^- & = \frac{1}{\eta} \frac{x_n^- \theta_n}{1 - x_n^+ x_n^-} \, , \label{eq:qz_recurrence_m}
    \end{align}
    \end{subequations}
    where $\theta_n$ is given by~\eqref{eq:theta_omega}, and $\omega_n$ obeys for $n \ge 0$
    \begin{subequations}\label{eq:omega_rec}
    \begin{align}
        (1 - \tilde{\xi} q^{n+1}) \omega_{n+1} & = q (1 - \tilde{\xi} q^n) \omega_n - \eta (1-q) q^n x_{n+1}^+ x_n^- \, , \\
        (q^{n+1} - \xi) \omega_{n+1} & = q (q^n - \xi) \omega_n + \eta (1-q) q^{n+1} x_n^+ x_{n+1}^- \, ,
    \end{align}
    \end{subequations}
    with the initial condition
    \begin{align}
        x_0^\pm = 1 \, , \qquad x_1^\pm = - \frac{I_{\mp 1}}{I_0} \, , \qquad \omega_0 = \eta^2 \, .
    \end{align}
    For $\xi \tilde{\xi} \neq 1$, we have
    \begin{align}
        \omega_n = - \eta \, \frac{(q^{n-1} - \xi) x_n^+ x_{n-1}^- + q (1 - \tilde{\xi} q^{n-1}) x_{n-1}^+ x_n^-}{1 - \xi \tilde{\xi}} \, , \qquad n \ge 1 \, , \label{eq:omega_explicit}
    \end{align}
    and hence \eqref{eq:qz_recurrence} determines $x_{n+1}^\pm$ from $(x_{n-1}^\pm, x_n^\pm)$ as long as $\xi \neq q^{n+1}$ and $\tilde{\xi} \neq q^{-n-1}$.
\end{theorem}
\begin{proof}
    The relations~\eqref{eq:qz_recurrence} are $x_n^+ \theta_n = \rho_n b_n + \tilde{c}_n$ and $x_n^- \tilde{\theta}_n = \rho_n \tilde{b}_n + c_n$ with $\tilde{\theta}_n = \theta_n$.
    Substituting~\eqref{eq:ad_omega} into~\eqref{eq:a_rec} and the corresponding relation for $\tilde{a}_n$, we obtain~\eqref{eq:omega_rec}.
    For $n = 0$, we have $\omega_0 = \eta^2$ from the proof of \cref{lem:omega}.
    Eliminating $\theta_n$ from~\eqref{eq:qz_recurrence}, we can write $\phi_n = (1 - \xi \tilde{\xi}) \omega_n$ in terms of $x_{n-1}^\pm$ and $x_n^\pm$, which shows~\eqref{eq:omega_explicit}.
\end{proof}

\subsection{Identification with $q$-P$(A_3^{(1)})$}\label{sec:qPVI}

We identify the recurrence relations in \cref{thm:qz_recurrence} with $q$-P$(A_3^{(1)})$ of Jimbo--Sakai~\cite{Jimbo1996},
\begin{align}
    \frac{f \overline{f}}{\alpha_3 \alpha_4} = \frac{(\overline{g} - \tpain \beta_1)(\overline{g} - \tpain \beta_2)}{(\overline{g} - \beta_3)(\overline{g} - \beta_4)} \, , \qquad
    \frac{g \overline{g}}{\beta_3 \beta_4} = \frac{(f - \tpain \alpha_1)(f - \tpain \alpha_2)}{(f - \alpha_3)(f - \alpha_4)} \, , \label{eq:qPVI_JS}
\end{align}
where $\overline{f} = f(q\tpain)$, $\overline{g} = g(q\tpain)$, and the parameters obey $\beta_1 \beta_2 / (\beta_3 \beta_4) = q \, \alpha_1 \alpha_2 / (\alpha_3 \alpha_4)$.

The numerator of the $T$-matrix~\eqref{eq:T-matrix}, $\mathcal{N}_n(z) = T_{n;1} z^2 + T_{n;0} z + T_{n;-1}$, is a matrix polynomial of degree two with a diagonal leading coefficient, whose determinant has four zeros, $z = \eta$, $\tilde{\xi} \eta$, $\eta^{-1}$, and $\xi^{-1} \eta^{-1}$.
The equation $\Psi_n(qz) = T_n(z) \Psi_n(z)$ is the linear $q$-difference system for $q$-P$(A_3^{(1)})$~\cite{Jimbo1996}.
We define the exponents at $z = \infty$ and $z = 0$ as the eigenvalues of $- \eta^{-1} T_{n;1}$ and $- \eta^{-1} T_{n;-1}$, which are given by $\{q^n, \xi\}$ and $\{\tilde{\xi} q^n, 1\}$, respectively.
Assume that $\xi \neq q^{n+1}$ and $x_{n+1}^+ \neq 0$.
Let $u_n$ be the zero of the off-diagonal element $(\mathcal{N}_n(z))_{12}$,
\begin{align}
    u_n = - \frac{q (1 - \tilde{\xi} q^n) x_n^+}{(q^{n+1} - \xi) x_{n+1}^+} \, ,
\end{align}
and define
\begin{align}
    g_n = - \eta \, \frac{(u_n - \eta)(u_n - \tilde{\xi} \eta)}{(\mathcal{N}_n(u_n))_{11}} \, , \qquad
    f_n = \eta u_n \, \frac{g_n - q^{-n}}{g_n - \tilde{\xi} \eta^2} \, , \label{eq:fg_def}
\end{align}
where
\begin{align}
    (\mathcal{N}_n(u_n))_{11} = - \eta q^n u_n^2 + \left[ q^n (1 + \tilde{\xi} \eta^2) + (1 - \tilde{\xi} q^n) \omega_n \right] u_n - \eta \left[ \tilde{\xi} q^n + (1 - \tilde{\xi} q^n) x_n^+ x_n^- \right] \, .
\end{align}

\begin{theorem}\label{thm:qPVI}
    Let $\xi \neq 0$.
    Assume that $(f_m, g_m)$ is well-defined for each $m$ appearing in the relations below, i.e., $\xi \neq q^{m+1}$, $x_{m+1}^+ \neq 0$, and the denominators in~\eqref{eq:fg_def} do not vanish.
    Assume also that the denominators in these relations do not vanish.
    The variables $(f_n, g_n)$ obey
    \begin{align}
        f_n f_{n+1} = \frac{1}{\xi} \frac{(g_n - q^{-n})(g_n - \eta^2 q^{-n})}{(g_n - \xi^{-1} q)(g_n - \tilde{\xi} \eta^2)} \, , \qquad
        g_n g_{n-1} = q^{1-2n} \eta^2 \, \frac{(1 - q^n f_n)(1 - \tilde{\xi} q^n f_n)}{(1 - f_n)(1 - \xi f_n)} \, , \label{eq:qPVI_qz}
    \end{align}
    where the first relation holds for $n \ge 0$ and the second one for $n \ge 1$, with the initial condition
    \begin{align}
        f_0 = 1 \, , \qquad
        g_0 = \frac{u_0 - \tilde{\xi} \eta}{u_0 - \eta^{-1}} \, , \qquad
        u_0 = - \frac{q (1 - \tilde{\xi})}{(q - \xi) \, x_1^+} \, . \label{eq:qPVI_qz_initial}
    \end{align}
    For $\tilde{\xi} \neq 0$, this is $q$-P$(A_3^{(1)})$~\eqref{eq:qPVI_JS} under the identification $\tpain = q^{-n}$, $f(\tpain) = f_n$, $g(\tpain) = g_n$, where the shift $\tpain \to q\tpain$ corresponds to $n \to n - 1$, with the parameters
    \begin{align}
        (\alpha_1, \alpha_2, \alpha_3, \alpha_4) = (1, \tilde{\xi}^{-1}, 1, \xi^{-1}) \, , \qquad
        (\beta_1, \beta_2, \beta_3, \beta_4) = (q, q \eta^2, \xi^{-1} q, \tilde{\xi} \eta^2) \, . \label{eq:qPVI_param}
    \end{align}
    Conversely, for $\xi \neq q^n$ and $\tilde{\xi} \neq q^{-n}$, $u_n$ and $x_n^+ x_n^-$ are given by
    \begin{align}
        u_n = \frac{f_n}{\eta} \frac{g_n - \tilde{\xi} \eta^2}{g_n - q^{-n}} \, , \quad
        x_n^+ x_n^- = - \frac{\left[ q^n g_n - \eta^2 - q^n f_n (g_n - \tilde{\xi} \eta^2) \right] \left[ q^n g_n - \xi \tilde{\xi} \eta^2 - \xi q^n f_n (g_n - \tilde{\xi} \eta^2) \right]}{\eta^2 g_n (q^n - \xi)(1 - \tilde{\xi} q^n)} \, . \label{eq:xx_fg}
    \end{align}
\end{theorem}
\begin{proof}
    Since $\mathcal{N}_n(u_n)$ is lower triangular, we have $(\mathcal{N}_n(u_n))_{11} (\mathcal{N}_n(u_n))_{22} = \det \mathcal{N}_n(u_n)$, which together with~\eqref{eq:fg_def} determines both diagonal elements in terms of $(u_n, g_n)$.
    As they are linear in $\omega_n$ and $x_n^+ x_n^-$, we can solve these relations to obtain~\eqref{eq:xx_fg}, together with $\omega_n$ as a rational function of $(f_n, g_n)$.
    Then, \eqref{eq:omega_rec} and~\eqref{eq:qz_recurrence_p} with $n \to n+1$ provide $(f_{n+1}, g_{n+1})$ as rational functions of $(f_n, g_n)$, and we verify~\eqref{eq:qPVI_qz} by direct computation.
    For $n = 0$, we have $(\mathcal{N}_0(u_0))_{11} = - \eta (u_0 - \eta^{-1})(u_0 - \eta)$ from $x_0^\pm = 1$ and $\omega_0 = \eta^2$, which implies~\eqref{eq:qPVI_qz_initial}.
\end{proof}

\begin{remark}\label{rem:Biane}
    Biane~\cite{Biane:2014} studied the orthogonal polynomials on the unit circle with respect to the weight function
    \begin{align}
        \frac{(a z, a^*/z;q)_\infty}{(b z, b^*/z;q)_\infty} \, .
    \end{align}
    For $0 < q < 1$, this is $\mathbb{I}((\eta'/\eta) z)$ with $0 < \eta' < 1$ and $\xi' = \xi^*$ in~\eqref{eq:prime_param} for $(a,b) = (\xi \eta', \eta')$.
    Biane showed that the constant terms of the monic orthogonal polynomials, which are $(\eta'/\eta)^{-n} x_n^+$ in our notation, obey a discrete Painlevé equation associated with the surface of type $A_3^{(1)}$.
    The equation in~\cite{Biane:2014} is written in terms of two variables, which agree with $(\eta'/\eta)^{-1} u_n$ and $q^{-1} \eta'^{-1} g_n$.
    \cref{thm:qPVI} shows that it is transformed to $q$-P$(A_3^{(1)})$ of the form~\eqref{eq:qPVI_JS} by replacing $u_n$ with $f_n$.
    The shift $n \to n + 1$ changes the exponents of the linear $q$-difference system with the zeros of $\det \mathcal{N}_n(z)$ fixed, while a pair of the zeros is shifted in the original deformation of~\cite{Jimbo1996}.
    It is stated in~\cite[Remark 5.2]{Biane:2014} (arXiv version) that the corresponding translations are not conjugate.
    However, they are conjugate by a reflection, as shown in \cref{sec:k_direction_qz}.
\end{remark}

\paragraph{Relation to the $z$-measure}
Borodin showed that the distribution function of the $z$-measure is described by a special case of d-P$(D_4^{(1)})$ with respect to $n$~\cite{Borodin:2003Duke}.
See also~\cite{Forrester:2005} for d-P$(D_4^{(1)})$ for a class of averages over $\mathrm{U}(n)$, which includes this case.
These results are consistent with the limit $q \to 1$ of \cref{thm:qPVI}:
Setting $\xi = q^z$, $\tilde{\xi} = q^{-z'}$, and $f_n = 1 + (1-q) f_n^{(1)}$, the relations~\eqref{eq:qPVI_qz} reduce to
\begin{align}
    f_n^{(1)} + f_{n+1}^{(1)} = z + \frac{z - n - 1}{g_n - 1} + \frac{\eta^2 (z' - n)}{g_n - \eta^2} \, , \qquad
    g_n g_{n-1} = \eta^2 \frac{(f_n^{(1)} - n)(f_n^{(1)} - n + z')}{f_n^{(1)} (f_n^{(1)} - z)} \, ,
\end{align}
which is of the form of d-P$(D_4^{(1)})$.
The surface of type $D_4^{(1)}$ is also the space of initial conditions of the (differential) Painlevé VI equation (P$_\text{VI}$)~\cite{Sakai2001}.
In fact, the distribution function of the $z$-measure is also described by the $\sigma$-form of P$_\text{VI}$ with respect to $\eta^2$.
This is a special case of the result of Forrester and Witte on the averages over $\mathrm{U}(n)$~\cite{Forrester:2004}; see also~\cite{Forrester:2003PVI}.
See \cref{sec:eta_direction,sec:qPVI_eta} for the $q$-analogue of this relation.
This description is different from that by P$_\text{VI}$ for the Fredholm determinant of the continuous ${}_2F_1$ kernel, where the independent variable is the endpoint of the interval~\cite{Borodin:2002CPAM}.
A $q$-analogue of the latter is given in \cref{thm:qPVI_CGO} for the kernel associated with the $q$-deformation of the $zw$-measures, where the shift of $N$ multiplies the endpoint by $q^{-1}$.

\subsection{$q$-P$(A_3^{(1)})$ with respect to $\eta^2$}\label{sec:eta_direction}

We then discuss the shift of $\eta^2$ for the Toeplitz determinant $Z_n^{(k)}$ in~\eqref{eq:Zk_def} with $n$ and $k$ fixed.
We consider general $k \in \mathbb{Z}$, since the same linear $q$-difference system describes the shift of $k$ in \cref{sec:k_direction_qz}.

\paragraph{Linear $q$-difference system for general $k$}
The determinant $Z_n^{(k)}$ is the Toeplitz determinant for the weight function $z^k \, \mathbb{I}(z)$.
We denote the corresponding $x_n^\pm$ and $\rho_n$ by
\begin{align}
    x_n^{(k)\pm} = (-1)^n \frac{Z_n^{(k \pm 1)}}{Z_n^{(k)}} \, , \qquad
    \rho_n^{(k)} = 1 - x_n^{(k)+} x_n^{(k)-} = \frac{Z_{n+1}^{(k)} Z_{n-1}^{(k)}}{(Z_n^{(k)})^2} \, , \label{eq:xk_def}
\end{align}
and the corresponding matrices in \cref{prop:biOP_Lax} by $\Psi_n^{(k)}(z)$ and $T_n^{(k)}(z)$.
Set $\mathcal{N}^{(k)}(z) = (1 - \xi \eta z)(1 - \tilde{\xi} \eta z^{-1}) \, T_n^{(k)}(z)$.
For $k = 0$, we have $\mathcal{N}^{(0)}(z) = z^{-1} \mathcal{N}_n(z)$ with $\mathcal{N}_n(z)$ in \cref{sec:qPVI}.
Since the ratio $\varphi_{\mathbb{I}}(z)$ in \cref{prop:biOP_Lax} is multiplied by $q^k$, the derivation of~\eqref{eq:T-matrix} yields
\begin{align}
    \mathcal{N}^{(k)}(z) = 
    & - \eta z 
    \begin{pmatrix}
        q^{n+k} & 0 \\ 0 & \xi
    \end{pmatrix}
    + 
    \begin{pmatrix}
        a^{(k)} & b^{(k)} \\ c^{(k)} & d^{(k)}
    \end{pmatrix} %\nonumber \\ &
    - \eta z^{-1} \left[ q^k - (q^k - \tilde{\xi} q^n)
    \begin{pmatrix}
        1 \\ x_n^{(k)-}
    \end{pmatrix}
    \begin{pmatrix}
        \rho_n^{(k)} & x_n^{(k)+}
    \end{pmatrix} \right] \, , \label{eq:N_k}
\end{align}
where
\begin{subequations}
\begin{align}
    b^{(k)} & = q^{-1} \eta (q^{n+k+1} - \xi) \, x_{n+1}^{(k)+} \, , \qquad
    \tilde{b}^{(k)} = - \eta (q^k - \tilde{\xi} q^{n+1}) \, x_{n+1}^{(k)-} \, , \\
    c^{(k)} & = \eta (q^{n+k-1} - \xi) \, x_{n-1}^{(k)-} \rho_n^{(k)} \, ,
\end{align}
\end{subequations}
and $a^{(k)}$ and $d^{(k)}$ are determined by $\xi q^{-n-k} a^{(k)} + d^{(k)} = 1 + \xi + \xi \eta^2 (1 + \tilde{\xi})$ and
\begin{align}
    \left( 1 + \xi q^{-n-k} \right) d^{(k)} = 1 + \xi + \xi \eta^2 (1 + \tilde{\xi}) - \xi q^{-n-k} \left[ \frac{\tilde{b}^{(k)} + c^{(k)}}{x_n^{(k)-}} - x_n^{(k)-} b^{(k)} \right] \, .
\end{align}
The latter relation is the counterpart of that for $k = 0$, which is obtained from~\eqref{eq:inversion_components} by eliminating $\tilde{d}_n$.
For $k = 0$, they reduce to $b_n$, $\tilde{b}_n$, $c_n$, and $d_n = 1 + \xi \eta^2 - \xi q^{-n} (1 - \tilde{\xi} q^n) \omega_n$.
Here, $\tilde{b}^{(k)}$ is $q^k$ times the element corresponding to $\tilde{b}_n$ for the weight function $z^{-k} \, \tilde{\mathbb{I}}(z)$.
The determinant is given by
\begin{align}
    \det \mathcal{N}^{(k)}(z) = q^{n+k} (1 - \eta z)(1 - \xi \eta z)(1 - \eta z^{-1})(1 - \tilde{\xi} \eta z^{-1}) \, . \label{eq:N_k_det}
\end{align}
We define for $n \ge 1$
\begin{align}
    \mathsf{V}_k = - \frac{q^k - \tilde{\xi} q^n}{q^{n+k-1} - \xi} \, \frac{x_n^{(k)-}}{x_{n-1}^{(k)-}} \, , \qquad
    \mathsf{h}_k = \frac{- \xi \eta \mathsf{V}_k + d^{(k)} - \eta \mathsf{V}_k^{-1} \left[ q^k - (q^k - \tilde{\xi} q^n) \, x_n^{(k)+} x_n^{(k)-} \right]}{(1 - \xi \eta \mathsf{V}_k)(1 - \eta / \mathsf{V}_k)} \, . \label{eq:VhW_qz}
\end{align}
We assume that these variables are well-defined and $\mathsf{V}_k \neq 0$, i.e.,
\begin{subequations}\label{eq:Vh_condition}
\begin{gather}
    \xi \neq q^{n+k-1} \, , \quad
    \xi \neq - q^{n+k} \, , \quad
    \tilde{\xi} \neq q^{k-n} \, , \quad
    (1 - \xi \eta \mathsf{V}_k)(1 - \eta / \mathsf{V}_k) \neq 0 \, , \\
    Z_m^{(l)} \neq 0 \quad (m = n-1, n, n+1 , \ l = k-1, k, k+1) \, .
\end{gather}
\end{subequations}
Then, $z = \mathsf{V}_k$ is the zero of $(\mathcal{N}^{(k)}(z))_{21}$, and the numerator of $\mathsf{h}_k$ is $(\mathcal{N}^{(k)}(\mathsf{V}_k))_{22}$.
Since $\mathcal{N}^{(k)}(z)$ is upper triangular at this point, its determinant provides the $(1,1)$-element as well.
Together with the coefficients of~\eqref{eq:N_k_det}, all the matrix elements of $\mathcal{N}^{(k)}(z)$ are written as rational functions of $(\mathsf{V}_k, \mathsf{h}_k)$ up to the scaling of $x_n^{(k)+}$.

\paragraph{Closed equation}
In the rest of this subsection, we write $\overline{x} = x(q \eta^2)$ and $\underline{x} = x(q^{-1} \eta^2)$ for a function $x = x(\eta^2)$, where the other parameters are fixed.
The functions at the shifted parameters are understood by analytic continuation in $\eta^2$ if necessary.
We define
\begin{align}
    \mathsf{y} = \eta \mathsf{V}_k = \eta \, \frac{q^k - \tilde{\xi} q^n}{q^{n+k-1} - \xi} \, \frac{Z_n^{(k-1)} Z_{n-1}^{(k)}}{Z_n^{(k)} Z_{n-1}^{(k-1)}} \, , \qquad
    \mathsf{w} = \frac{\tilde{\xi} \eta^2 - \mathsf{y}}{\mathsf{h}_k (1 - \xi \mathsf{y})} \, . \label{eq:yw_def}
\end{align}

\begin{theorem}\label{thm:eta_direction}
    Let $\xi \neq 0$, and assume~\eqref{eq:Vh_condition} and $\mathsf{h}_k \neq 0$, also with $\eta^2$ replaced by $q \eta^2$.
    Assume also that the denominators below do not vanish.
    For fixed $n \ge 1$ and $k \in \mathbb{Z}$, the variables $(\mathsf{y},\mathsf{w})$ obey the closed equations,
    \begin{align}
        \mathsf{y} \, \overline{\mathsf{y}} = \frac{1}{\xi} \frac{(\overline{\mathsf{w}} - \tilde{\xi} q^{1-k} \eta^2)(\overline{\mathsf{w}} - q^{1-n} \eta^2)}{(\overline{\mathsf{w}} - \xi^{-1})(\overline{\mathsf{w}} - q^{1-n-k})} \, , \qquad
        \mathsf{w} \, \overline{\mathsf{w}} = \frac{q^{1-n-k}}{\xi} \frac{(\mathsf{y} - \eta^2)(\mathsf{y} - \tilde{\xi} \eta^2)}{(\mathsf{y} - 1)(\mathsf{y} - \xi^{-1})} \, . \label{eq:eta_rec}
    \end{align}
    For $\tilde{\xi} \neq 0$, this is $q$-P$(A_3^{(1)})$~\eqref{eq:qPVI_JS} with $\tpain = \eta^2$, $(f,g) = (\mathsf{y},\mathsf{w})$, and the parameters
    \begin{align}
        (\alpha_1,\alpha_2,\alpha_3,\alpha_4) = (\tilde{\xi}, 1, 1, \xi^{-1}) \, , \qquad
        (\beta_1,\beta_2,\beta_3,\beta_4) = (\tilde{\xi} q^{1-k}, q^{1-n}, \xi^{-1}, q^{1-n-k}) \, . \label{eq:qPVI_param_eta}
    \end{align}
    The determinant $Z_n^{(k)}$ obeys
    \begin{align}
        \frac{\overline{Z}{}_n^{(k)} \, \underline{Z}{}_n^{(k)}}{(Z_n^{(k)})^2} = \frac{(1 - \mathsf{y})(1 - \xi \mathsf{y})(1 - \xi \mathsf{w})(1 - q^{n+k-1} \overline{\mathsf{w}})}{(1 - \xi \eta^2)(1 - \tilde{\xi} \eta^2)} \, . \label{eq:Zk_eta}
    \end{align}
    In particular, for the distribution function $F_{qz}(n) = Z_n^{(0)}/Z$, we have with $k = 0$
    \begin{align}
        \frac{\overline{F}_{qz}(n) \, \underline{F}_{qz}(n)}{F_{qz}(n)^2} = \frac{(1 - \mathsf{y})(1 - \xi \mathsf{y})(1 - \xi \mathsf{w})(1 - q^{n-1} \overline{\mathsf{w}})}{(1 - \eta^2)(1 - \xi \tilde{\xi} \eta^2)} \, . \label{eq:gap_eta_n}
    \end{align}
\end{theorem}

\paragraph{Heine-type formulas}
The proof of \cref{thm:eta_direction} is based on the relation between the RHP and the averages of the characteristic polynomials.
For a symmetric function $\mathcal{O}(z_1,\ldots,z_m)$, let $\langle \mathcal{O} \rangle_{m,k}$ be its average with respect to the weight function $z^k \, \mathbb{I}(z)$,
\begin{align}
    \langle \mathcal{O} \rangle_{m,k} = \frac{1}{m! \, Z_m^{(k)}} \oint \mathcal{O}(z_1,\ldots,z_m) \prod_{i<j} |z_i - z_j|^2 \prod_{i=1}^m z_i^k \, \mathbb{I}(z_i) \frac{\dd{z_i}}{2 \pi \ii z_i} \, , \label{eq:average}
\end{align}
where each $z_i$ is integrated over $\mathbb{T}$.
By Weyl's integration formula, this is an integral over the unitary group with the normalized Haar measure $\dd{U}$,
\begin{align}
    \langle \mathcal{O} \rangle_{m,k} = \frac{1}{Z_m^{(k)}} \int_{\mathrm{U}(m)} \mathcal{O}(U) \, (\det U)^k \det \mathbb{I}(U) \dd{U} \, ,
\end{align}
where $\mathcal{O}(U)$ is the value of $\mathcal{O}$ at the eigenvalues of $U$.
Writing $|z_i - z_j|^2 = (z_i - z_j)(z_i^{-1} - z_j^{-1})$, the contour is deformed to any circle centered at the origin in the annulus $|q \tilde{\xi} \eta| < |z| < |\eta|^{-1}$.
We denote by $Y_n$ also the solution to the RHP in \cref{prop:biOP_RHP} with $\mathbb{T}$ replaced with this circle.

\begin{lemma}\label{lem:two_point}
    For $a, b \in \mathbb{C}$ with $b$ not on the contour, we have
    \begin{align}
        \left\langle \prod_{i=1}^n \frac{z_i - a}{z_i - b} \right\rangle_{n,0} = Y_n(a)_{11} Y_n(b)_{22} - Y_n(a)_{21} Y_n(b)_{12} = \left( Y_n(b)^{-1} Y_n(a) \right)_{11} \, . \label{eq:two_point}
    \end{align}
\end{lemma}
\begin{proof}
    Let $p(a)$ be the second expression in~\eqref{eq:two_point}.
    Up to normalization, the left-hand side is the polynomial in $a$ of degree $n$, which is orthogonal to $1, z, \ldots, z^{n-1}$ with respect to $z^{-n} \, \mathbb{I}(z) / (z - b) \, \dd{z}$.
    Since the second column of $Y_n$ is the Cauchy transform of the first one, we have
    \begin{align}
        \oint p(z) \, \frac{z^{-n} \, \mathbb{I}(z)}{z - b} \frac{\dd{z}}{2 \pi \ii} = Y_n(b)_{12} Y_n(b)_{22} - Y_n(b)_{22} Y_n(b)_{12} = 0 \, .
    \end{align}
    For $1 \le j \le n-1$, $(z^j - b^j)/(z-b)$ is a polynomial of degree at most $n - 2$, to which both $(Y_n)_{11}$ and $(Y_n)_{21}$ are orthogonal.
    Hence, $p$ obeys the same orthogonality, and is proportional to the left-hand side.
    They agree at $a = b$ due to $\det Y_n(b) = 1$.
\end{proof}
The same formula holds for the weight function $z^k \, \mathbb{I}(z)$, where $Y_n$ is replaced with the corresponding solution.

The left-hand side of~\eqref{eq:two_point} is the average of $\det(U-a)/\det(U-b)$, i.e., the ratio of the characteristic polynomials.
Multiplying~\eqref{eq:two_point} by $b^n$ and $a^{-n}$, and taking the limits $b \to \infty$ and $a \to \infty$, respectively, we obtain the averages of the characteristic polynomial and of its inverse,
\begin{align}
    \left\langle \prod_{i=1}^n (a - z_i) \right\rangle_{n,0} = Y_n(a)_{11} = \pi_n^+(a) \, , \qquad
    \left\langle \prod_{i=1}^n \frac{1}{b - z_i} \right\rangle_{n,0} = Y_n(b)_{22} \, . \label{eq:Heine_biOP}
\end{align}
The first relation is Heine's formula for the biorthogonal polynomials, and the second one is its analogue for the Cauchy transform.
For $a$ and $b$ not on the contour, the off-diagonal elements of $Y_n(b)^{-1} Y_n(a)$ are given by the averages of the product of two characteristic polynomials and of its inverse,
\begin{subequations}\label{eq:Heine_pair}
\begin{align}
    \left( Y_n(b)^{-1} Y_n(a) \right)_{21} & = (-1)^{n-1} (a - b) \, \frac{Z_{n-1}^{(-1)}}{Z_n^{(0)}} \left\langle \prod_{i=1}^{n-1} (a - z_i)(b - z_i) \right\rangle_{n-1,-1} \, , \\
    \left( Y_n(b)^{-1} Y_n(a) \right)_{12} & = (-1)^n (a - b) \, \frac{Z_{n+1}^{(1)}}{Z_n^{(0)}} \left\langle \prod_{i=1}^{n+1} \frac{1}{(a - z_i)(b - z_i)} \right\rangle_{n+1,1} \, .
\end{align}
\end{subequations}
Here, we assume $Z_{n-1}^{(-1)}, Z_{n+1}^{(1)} \neq 0$.
The relations~\eqref{eq:two_point}, \eqref{eq:Heine_biOP}, and~\eqref{eq:Heine_pair} are the Heine-type formulas for the orthogonal polynomials on a general contour~\cite[Section~5.2]{Eynard:2015aea}.
They apply to the present case with the weight function $z^{-n} \, \mathbb{I}(z)$ for the orthogonality of $(Y_n)_{11}$ and $(Y_n)_{21}$, since we have $|z_i - z_j|^2 = - (z_i - z_j)^2 / (z_i z_j)$ on $\mathbb{T}$.

\begin{proof}[Proof of \cref{thm:eta_direction}]
    We change the variable to $s = \eta z$, so that
    \begin{align}
        \mathbb{I} = \frac{(\xi s, q \eta^2 / s;q)_\infty}{(s, q \tilde{\xi} \eta^2 / s;q)_\infty} \, , \qquad
        \frac{\overline{\mathbb{I}}}{\mathbb{I}} = \frac{1 - q \tilde{\xi} \eta^2 / s}{1 - q \eta^2 / s} \, . \label{eq:I_s}
    \end{align}
    We take the contour $|s| = \text{const}$ in $|\tilde{\xi} \eta^2| < |s| < 1$.
    This changes $Z_n^{(k)}$ only by the factor $\eta^{nk}$, which does not contribute to~\eqref{eq:Zk_eta}.
    We write $\mathcal{N}(s)$ for $\mathcal{N}^{(k)}(z)$ in~\eqref{eq:N_k}.
    The zeros of $\det \mathcal{N}(s)$ are $s = \tilde{\xi} \eta^2, \eta^2, 1, \xi^{-1}$, and $\mathsf{y}$ is the zero of $(\mathcal{N}(s))_{21}$.

    Since the jump matrix is constant, $\overline{\Psi} \Psi^{-1}$ is a rational function with a single pole at $s = q \eta^2$.
    The compatibility condition with the linear $q$-difference system determines its residue, since the matrices $\mathcal{N}(\tilde{\xi} \eta^2)$ and $\mathcal{N}(\eta^2)$ are of rank one.
    As explained below~\eqref{eq:Vh_condition}, $\mathcal{N}(s)$ is written in terms of $(\mathsf{y},\mathsf{w})$ up to the conjugation by a constant diagonal matrix, which does not change $(\mathsf{y},\mathsf{w})$.
    Thus, $(\overline{\mathsf{y}},\overline{\mathsf{w}})$ are rational functions of $(\mathsf{y},\mathsf{w})$, and we verify~\eqref{eq:eta_rec} by direct computation.

    For~\eqref{eq:Zk_eta}, we apply \cref{lem:two_point} to the ratios $\overline{\mathbb{I}}/\mathbb{I}$ above and $\underline{\mathbb{I}}/\mathbb{I} = (s - \eta^2)/(s - \tilde{\xi} \eta^2)$.
    Denoting by $Y(s)_j$ the $j$-th column of $Y_n$ for the weight function $s^k \, \mathbb{I}$, and $u \wedge v = u_1 v_2 - u_2 v_1$, we have
    \begin{align}
        \frac{\overline{Z}{}_n^{(k)}}{Z_n^{(k)}} = Y(q \tilde{\xi} \eta^2)_1 \wedge Y(q \eta^2)_2 \, , \qquad
        \frac{\underline{Z}{}_n^{(k)}}{Z_n^{(k)}} = Y(\eta^2)_1 \wedge Y(\tilde{\xi} \eta^2)_2 \, , \label{eq:Z_wedge}
    \end{align}
    up to the factors $q^{\pm \frac{nk}{2}}$, which cancel each other.
    On the other hand, we use the expression of $T_n(z)$ in the proof of \cref{prop:biOP_Lax}, after the conjugation of $\mathcal{N}(s)$ by a constant diagonal matrix.
    It shows that the image of $\mathcal{N}(\tilde{\xi} \eta^2)$ is spanned by $Y(q \tilde{\xi} \eta^2)_1$, and that of $\mathcal{N}(\eta^2)$ by $Y(q \eta^2)_2$.
    The kernels of these matrices are spanned by $Y(\tilde{\xi} \eta^2)_2$ and $Y(\eta^2)_1$, respectively.
    Hence, the product of the two ratios in~\eqref{eq:Z_wedge} is proportional to $\det \left( \mathcal{N}(\eta^2) + \mathcal{N}(\tilde{\xi} \eta^2) \right)$, where the proportionality factor is an explicit function of the parameters.
    Writing this determinant in terms of $(\mathsf{y},\mathsf{w})$, we obtain~\eqref{eq:Zk_eta} by direct computation.
    The relation~\eqref{eq:gap_eta_n} follows from $\overline{Z} \, \underline{Z}/Z^2 = \operatorname{PE}\left[ - \eta^2 (1 - \xi)(1 - \tilde{\xi}) \right]$ with $Z$ in \cref{prop:qz_measure}.
    The cases where the contour does not separate the points above are obtained by analytic continuation.
\end{proof}

\begin{remark}\label{rem:eta_OWF}
    For $k = 0$, the equations~\eqref{eq:eta_rec} agree with $q$-P$(A_3^{(1)})$ for the deformed little $q$-Jacobi polynomials obtained by Ormerod, Witte, and Forrester~\cite[(5.38)]{Ormerod:2011}.
    In their notation, the weight function is that in~\cite[(5.1)]{Ormerod:2011} with the exponent of $x$ given by $- \log_q \tilde{\xi} - n$, and the parameters are $t = \tilde{\xi}^{-1} \eta^{-2}$ and $(a_1,a_2,a_3,a_4) = (\xi^{-1} q^{-1}, q^{-1}, q^{-1}, \tilde{\xi}^{-1} q^{-1})$.
    Let $y_m$ and $z_m$ be their variables for the polynomial of degree $m$.
    Then, we have $\mathsf{y} = q \tilde{\xi} \eta^2 \, y_{n-1}$ and $\overline{\mathsf{w}} = q^2 \tilde{\xi} / z_{n-1}$.
\end{remark}

\paragraph{Special function solutions}
The solution in \cref{thm:eta_direction} belongs to the class of the special function solutions to $q$-P$(A_3^{(1)})$ discussed in~\cite[Section 4.2]{Joshi:2022}.
The weight function of the orthogonal polynomials there~\cite[(4.16)]{Joshi:2022} agrees with $z^{k-n} \, \mathbb{I}(z)$ for suitable parameters, up to a constant factor and a rescaling of $z$.

\paragraph{Limit to the Painlevé VI equation}
In the limit $q \to 1$ with $\xi = q^z$, $\tilde{\xi} = q^{-z'}$, where $Z_n^{(k)}$ is the Toeplitz determinant for the weight function $(1 - \eta w)^{-z} (1 - \eta / w)^{-z'}$, the variable $\mathsf{y}$ obeys P$_\text{VI}$ with respect to $\eta^2$ with the parameters
\begin{align}
    (\alpha,\beta,\gamma,\delta) = \left( \frac{(n + k - z - 1)^2}{2} , \, - \frac{(n - k - z')^2}{2} , \, \frac{z^2}{2} , \, \frac{1 - (z')^2}{2} \right) \, .
\end{align}
Here, we assume that $z \neq n + k - 1$ and $z' \neq n - k$, that the determinants in~\eqref{eq:Vh_condition} do not vanish identically in this limit, and that $\mathsf{y}$ is not identically equal to $1$ or $\eta^2$.
This equation is obtained by expanding~\eqref{eq:eta_rec} to the second order in $\log q$.

\subsection{$q$-P$(A_3^{(1)})$ with respect to $k$}\label{sec:k_direction_qz}

We fix $n \ge 1$, and discuss the shift of $k$ based on the matrix $\mathcal{N}^{(k)}(z)$ in \cref{sec:eta_direction}.
We assume~\eqref{eq:Vh_condition} for each $k$ under consideration.

\paragraph{Closed equation}
By definition, we have $x_n^{(k+1)-} = 1 / x_n^{(k)+}$.
From $(\mathsf{V}_k, \mathsf{h}_k)$ in~\eqref{eq:VhW_qz}, we define for $\mathsf{h}_k \neq \tilde{\xi} q^n$
\begin{align}
    \mathsf{W}_k = \mathsf{V}_k \, \frac{1 - \xi q^{1-n-k} \mathsf{h}_k}{\tilde{\xi} - q^{-n} \mathsf{h}_k} \, . \label{eq:W_qz}
\end{align}

\begin{theorem}\label{thm:k_direction_qz}
    Assume that $\mathsf{h}_k \neq \tilde{\xi} q^n$ for each $k$ under consideration, and that the denominators below do not vanish.
    For fixed $n \ge 1$, the variables $(\mathsf{W}_k, \mathsf{h}_k)$ obey the closed equations,
    \begin{subequations}\label{eq:k_rec_qz}
    \begin{align}
        \mathsf{W}_k \mathsf{W}_{k+1} & = \frac{(1 - q^{-k} \mathsf{h}_k)(1 - \xi q^{1-n-k} \mathsf{h}_k)}{(1 - \mathsf{h}_k)(\tilde{\xi} - q^{-n} \mathsf{h}_k)} \, , \\
        \mathsf{h}_k \mathsf{h}_{k+1} & = q^{n+k} \, \frac{(1 - \tilde{\xi} \eta \mathsf{W}_{k+1})(1 - \eta / \mathsf{W}_{k+1})}{(1 - \eta q^k \mathsf{W}_{k+1})(1 - \xi \eta q^{-k} / \mathsf{W}_{k+1})} \, .
    \end{align}
    \end{subequations}
    For $\xi, \tilde{\xi} \neq 0$ and $\mathsf{h}_k \neq 0$, this is $q$-P$(A_3^{(1)})$~\eqref{eq:qPVI_JS} under the identification $\tpain = q^{1-k}$, $f(\tpain) = \mathsf{W}_k$, $g(\tpain) = \mathsf{h}_k^{-1}$, where the shift $\tpain \to q\tpain$ corresponds to $k \to k - 1$, with the parameters
    \begin{align}
        (\alpha_1, \alpha_2, \alpha_3, \alpha_4) = (\xi \eta, \eta^{-1}, \eta, \tilde{\xi}^{-1} \eta^{-1}) \, , \qquad
        (\beta_1, \beta_2, \beta_3, \beta_4) = (1, \xi q^{1-n}, 1, \tilde{\xi}^{-1} q^{-n}) \, . \label{eq:qPVI_param_k}
    \end{align}
    The determinant $Z_n^{(k)}$ obeys
    \begin{align}
        \frac{Z_n^{(k+1)} Z_n^{(k-1)}}{(Z_n^{(k)})^2} = - \frac{q^n (q^k - \mathsf{h}_k)(1 - \xi q^{-n-k} \mathsf{h}_{k+1})(1 - \eta q^k \mathsf{W}_{k+1})(1 - \xi \eta q^{-k} / \mathsf{W}_{k+1})}{\eta \, (q^{n+k} - \xi)(q^k - \tilde{\xi} q^n) \, \mathsf{W}_{k+1}} \, , \label{eq:Zk_Toda_qz}
    \end{align}
    which is equal to $x_n^{(k)+} x_n^{(k)-} = 1 - Z_{n+1}^{(k)} Z_{n-1}^{(k)} / (Z_n^{(k)})^2$.
\end{theorem}
\begin{proof}
    Since the jump matrix does not depend on $k$, $\Psi_n^{(k+1)}(z) \Psi_n^{(k)}(z)^{-1}$ is a polynomial of degree one in $z$.
    Its coefficients are determined by the behavior at $z \to \infty$ and~\eqref{eq:Y0_biOP}.
    Then, the compatibility condition with the linear $q$-difference system provides $\mathcal{N}^{(k+1)}(z)$ in terms of $\mathcal{N}^{(k)}(z)$, and hence $(\mathsf{V}_{k+1}, \mathsf{h}_{k+1})$ as rational functions of $(\mathsf{V}_k, \mathsf{h}_k)$.
    By direct computation, we verify the second equation of~\eqref{eq:k_rec_qz} and
    \begin{align}
        \mathsf{W}_{k+1} = \mathsf{V}_{k+1} \, \frac{1 - \xi q^{-n-k} \mathsf{h}_{k+1}}{\tilde{\xi} - q^{-n} \mathsf{h}_{k+1}} = \frac{1}{\mathsf{V}_k} \frac{1 - q^{-k} \mathsf{h}_k}{1 - \mathsf{h}_k} \, , \label{eq:k_half_step}
    \end{align}
    which together with~\eqref{eq:W_qz} yields the first equation.
    The relation~\eqref{eq:Zk_Toda_qz} is obtained from the residue of $(\mathcal{N}^{(k)}(z))_{22}$ at $z = 0$, which contains $x_n^{(k)+} x_n^{(k)-}$, and the relations above.
\end{proof}

\paragraph{Directions of the translations}
We compare the shift of $k$ with those of $n$ in \cref{thm:qPVI} and $\eta^2$ in \cref{thm:eta_direction}.
From~\eqref{eq:N_k} and~\eqref{eq:N_k_det}, the linear $q$-difference system is characterized by the zeros of the determinant, $\{\eta^{-1}, \xi^{-1} \eta^{-1}, \eta, \tilde{\xi} \eta\}$, and the exponents, $\{q^{n+k}, \xi\}$ at $z = \infty$ and $\{\tilde{\xi} q^n, q^k\}$ at $z = 0$.
The shifts of $n$ and $k$ fix the zeros:
The shift $n \to n+1$ changes $q^{n+k}$ and $\tilde{\xi} q^n$, while $k \to k + 1$ changes $q^{n+k}$ and $q^k$.
Therefore, these two shifts are exchanged by the permutation of the two exponents at $z = 0$, which is a reflection in the affine Weyl group.

In order to see it systematically, we set
\begin{align}
    (\mathsf{b}_1, \mathsf{b}_2, \mathsf{b}_3, \mathsf{b}_4, \mathsf{b}_5) = \left( \eta^2 (\xi \tilde{\xi})^{\frac{1}{2}} , \, (\xi \tilde{\xi})^{\frac{1}{2}} , \, (\xi / \tilde{\xi})^{\frac{1}{2}} , \, q^k (\xi \tilde{\xi})^{-\frac{1}{2}} , \, q^n (\tilde{\xi} / \xi)^{\frac{1}{2}} \right) \, . \label{eq:b_def}
\end{align}
Here, $(\xi \tilde{\xi})^{\frac{1}{2}}$ and $(\xi / \tilde{\xi})^{\frac{1}{2}}$ are chosen such that their product is $\xi$, and the other square roots are their inverses.
Then, the multiplicative root variables of type $D_5$ are given by $\mathsf{b}_i^{\pm 1} \mathsf{b}_j^{\pm 1}$ ($i < j$).
This identification is obtained from the zeros and the exponents as follows.
The four zeros of the determinant are divided into two pairs in three ways, and $\mathsf{b}_1^2$, $\mathsf{b}_2^2$, and $\mathsf{b}_3^2$ are the ratios of the products of the two pairs:
\begin{align}
    \mathsf{b}_1^2 = \frac{\eta \cdot \tilde{\xi} \eta}{\eta^{-1} \cdot \xi^{-1} \eta^{-1}} \, , \qquad
    \mathsf{b}_2^2 = \frac{\eta^{-1} \cdot \tilde{\xi} \eta}{\xi^{-1} \eta^{-1} \cdot \eta} \, , \qquad
    \mathsf{b}_3^2 = \frac{\eta^{-1} \cdot \eta}{\xi^{-1} \eta^{-1} \cdot \tilde{\xi} \eta} \, . \label{eq:b_zeros}
\end{align}
Then, the ratios of two zeros are given by $\mathsf{b}_i^{\pm 1} \mathsf{b}_j^{\pm 1}$ ($i < j \le 3$), e.g., $\eta / \eta^{-1} = \mathsf{b}_1 / \mathsf{b}_2$.
The variables $\mathsf{b}_4$ and $\mathsf{b}_5$ are determined by the ratios of the exponents, $q^{n+k}/\xi = \mathsf{b}_4 \mathsf{b}_5$ and $q^k / (\tilde{\xi} q^n) = \mathsf{b}_4 / \mathsf{b}_5$.
The other root variables, $\mathsf{b}_i^{\pm 1} \mathsf{b}_j^{\pm 1}$ with $i \le 3 < j$, are the products of an exponent at $z = \infty$ and two of the zeros, divided by an exponent at $z = 0$.
For example, we have $q^{n+k} \cdot \eta^{-1} \cdot \eta / q^k = \mathsf{b}_3 \mathsf{b}_5$.
The translations in the directions of $\mathsf{b}_i$ are given as follows, where the last column shows the equations in the limit to the $q$-Plancherel measure (\cref{sec:k_direction}):
\begin{center}
    \begin{tabular}{llll}
        \toprule
        Translation & Shift & Equation & $\xi, \tilde{\xi} \to 0$ \\
        \midrule
        $\mathsf{b}_1 \to q \mathsf{b}_1$ & $\eta^2 \to q \eta^2$ & \cref{thm:eta_direction} & $q$-P$(A_5^{(1)};b)$ \\
        $\mathsf{b}_2 \to q \mathsf{b}_2$ & $(\xi,\tilde{\xi},\eta^2,k) \to (q\xi,q\tilde{\xi},q^{-1}\eta^2,k+1)$ & \cref{prop:b2b3} & --- \\
        $\mathsf{b}_3 \to q \mathsf{b}_3$ & $(\xi,\tilde{\xi},n) \to (q\xi,q^{-1}\tilde{\xi},n+1)$ & \cref{prop:b2b3} & --- \\
        $\mathsf{b}_4 \to q \mathsf{b}_4$ & $k \to k+1$ & \cref{thm:k_direction_qz} & $q$-P$(A_5^{(1)};b)$ \\
        $\mathsf{b}_5 \to q \mathsf{b}_5$ & $n \to n+1$ & \cref{thm:qPVI} & $q$-P$(A_5^{(1)};a)$ \\
        \bottomrule
    \end{tabular}
\end{center}
All of them yield $q$-P$(A_3^{(1)})$.
These translations are orthogonal to each other, and conjugate under the permutations of $\mathsf{b}_i$.
The shift of $\eta^2$ moves a pair of the zeros relative to the other, which is the original deformation in~\cite{Jimbo1996}.

The variables obey $\mathsf{b}_3 \mathsf{b}_5 = q^n$ and $\mathsf{b}_2 \mathsf{b}_4 = q^k$.
The first relation is the condition for the special function solutions, where $n$ is the size of the determinant.

\paragraph{Lattice of the translations}
We define the extended affine Weyl group of type $D_5^{(1)}$ as the semidirect product of the Weyl group $W(D_5)$ and the translations by the weight lattice $P(D_5)$.
Let $(\mathsf{e}_i)_{1 \le i \le 5}$ be the orthonormal basis, where the translation by $\mathsf{e}_i$ is $\mathsf{b}_i \to q \mathsf{b}_i$.

\begin{proposition}\label{prop:translations}
    For $\xi, \tilde{\xi} \neq 0$, the shifts of the parameters of $Z_n^{(k)}$ correspond to the following vectors:
    \begin{subequations}\label{eq:translation_vectors}
    \begin{gather}
        \eta^2 \to q \eta^2 : \ \mathsf{e}_1 \, , \qquad
        k \to k+1 : \ \mathsf{e}_4 \, , \qquad
        n \to n+1 : \ \mathsf{e}_5 \, , \\
        \xi \to q \xi : \ \frac{1}{2} (\mathsf{e}_1 + \mathsf{e}_2 + \mathsf{e}_3 - \mathsf{e}_4 - \mathsf{e}_5) \, , \qquad
        \tilde{\xi} \to q \tilde{\xi} : \ \frac{1}{2} (\mathsf{e}_1 + \mathsf{e}_2 - \mathsf{e}_3 - \mathsf{e}_4 + \mathsf{e}_5) \, .
    \end{gather}
    \end{subequations}
    They generate the weight lattice $P(D_5) = \mathbb{Z}^5 \cup \left( \mathbb{Z}^5 + (\frac{1}{2},\frac{1}{2},\frac{1}{2},\frac{1}{2},\frac{1}{2}) \right)$.
    Each of the shifts of $(\xi,\tilde{\xi},\eta^2,k)$ multiplies the weight function $s^k \, \mathbb{I}$ with $s = \eta z$ by a rational function of $s$.
\end{proposition}
\begin{proof}
    The vectors follow from~\eqref{eq:b_def}.
    The sum and the difference of the last two vectors are $\mathsf{e}_1 + \mathsf{e}_2 - \mathsf{e}_4$ and $\mathsf{e}_3 - \mathsf{e}_5$.
    Hence, $\mathsf{e}_2$ and $\mathsf{e}_3$ are also generated.
    Together with one of the last two vectors, $(\mathsf{e}_i)_{1 \le i \le 5}$ generates $P(D_5)$.
    From~\eqref{eq:I_s}, the shifts of $\xi$, $\tilde{\xi}$, $\eta^2$, and $k$ multiply the weight function by $(1 - \xi s)^{-1}$, $1 - q \tilde{\xi} \eta^2 / s$, $(1 - q \tilde{\xi} \eta^2 / s) / (1 - q \eta^2 / s)$, and $s$, respectively.
\end{proof}

Therefore, each translation provides a Lax pair together with the linear $q$-difference system, as long as the determinants are of positive size and do not vanish.
Since $\mathsf{b}_2 \mathsf{b}_4 = q^k$, the shift of $k$ is necessary to obtain the lattice of rank five.
We remark that the shift of $\xi$ alone is not conjugate to the translations by $\mathsf{e}_i$, since the squared length of the corresponding vector is $\frac{5}{4}$.

\begin{proposition}\label{prop:b2b3}
    Let $n \ge 2$, $k \in \mathbb{Z}$, and $\xi, \tilde{\xi} \neq 0, 1$.
    Let $(\mathsf{y}, \mathsf{w})$ be the variables in~\eqref{eq:yw_def}, and assume that all the variables and the denominators below are well-defined and nonzero.
    \begin{enumerate}
        \item[(i)] Let the overline denote the shift $(\xi, \tilde{\xi}, \eta^2, k) \to (q^{-1} \xi, q^{-1} \tilde{\xi}, q \eta^2, k-1)$ with $n$ fixed, i.e., $\mathsf{b}_2 \to q^{-1} \mathsf{b}_2$.
        Then, $\mathsf{y}$ and $\mathsf{w}_2 = \mathsf{w} \, \dfrac{\xi \mathsf{y} - 1}{\mathsf{y} - \tilde{\xi} \eta^2}$ obey
        \begin{align}
            \mathsf{y} \, \overline{\mathsf{y}} = \tilde{\xi} \eta^2 \, \frac{(\overline{\mathsf{w}}_2 - q^{1-k})(\overline{\mathsf{w}}_2 - q^{1-n} \tilde{\xi}^{-1})}{(\overline{\mathsf{w}}_2 - 1)(\overline{\mathsf{w}}_2 - q^{1-n-k} \xi)} \, , \qquad
            \mathsf{w}_2 \, \overline{\mathsf{w}}_2 = q^{1-n-k} \xi \, \frac{(\mathsf{y} - \eta^2)(\mathsf{y} - \xi^{-1})}{(\mathsf{y} - 1)(\mathsf{y} - \tilde{\xi} \eta^2)} \, . \label{eq:b2_rec}
        \end{align}

        \item[(ii)] Let the overline denote the shift $(\xi, \tilde{\xi}, n) \to (q^{-1} \xi, q \tilde{\xi}, n-1)$ with $\eta^2$ and $k$ fixed, i.e., $\mathsf{b}_3 \to q^{-1} \mathsf{b}_3$.
        Then, $\mathsf{y}$ and $\mathsf{w}_3 = \mathsf{w} \, \dfrac{\xi \mathsf{y} - 1}{\mathsf{y} - \eta^2}$ obey
        \begin{align}
            \mathsf{y} \, \overline{\mathsf{y}} = \eta^2 \, \frac{(\overline{\mathsf{w}}_3 - q^{1-k} \tilde{\xi})(\overline{\mathsf{w}}_3 - q^{1-n})}{(\overline{\mathsf{w}}_3 - 1)(\overline{\mathsf{w}}_3 - q^{1-n-k} \xi)} \, , \qquad
            \mathsf{w}_3 \, \overline{\mathsf{w}}_3 = q^{1-n-k} \xi \, \frac{(\mathsf{y} - \tilde{\xi} \eta^2)(\mathsf{y} - \xi^{-1})}{(\mathsf{y} - 1)(\mathsf{y} - \eta^2)} \, . \label{eq:b3_rec}
        \end{align}
    \end{enumerate}
    Both of them are $q$-P$(A_3^{(1)})$~\eqref{eq:qPVI_JS}.
    For $k = 0$ and the shift in (ii), the distribution function obeys
    \begin{align}
        \frac{F_{qz}(n+1; q\xi, q^{-1}\tilde{\xi}, \eta) \, F_{qz}(n-1; q^{-1}\xi, q\tilde{\xi}, \eta)}{F_{qz}(n; \xi, \tilde{\xi}, \eta)^2}
        = - \frac{\xi (1 - \mathsf{y})(1 - \eta^{-2} \mathsf{y})(1 - \mathsf{w}_3)(1 - q^{n-1} \xi^{-1} \overline{\mathsf{w}}_3)}{(1 - \xi)(1 - \tilde{\xi})} \, . \label{eq:gap_b3}
    \end{align}
\end{proposition}
\begin{proof}
    The shifts in (i) and (ii) multiply the weight function $s^k \, \mathbb{I}$ by the rational functions
    \begin{align}
        \frac{1 - q^{-1} \xi s}{s - q \eta^2} \, , \qquad
        (1 - q^{-1} \xi s)(1 - q \tilde{\xi} \eta^2 / s) \, , \label{eq:b2b3_ratio}
    \end{align}
    respectively.
    The zeros of $\det \mathcal{N}(s)$ are $s = \eta^2, \tilde{\xi} \eta^2, 1, \xi^{-1}$.
    The shift in \cref{thm:eta_direction} multiplies the pair $\{\eta^2, \tilde{\xi} \eta^2\}$ by $q$ with the other two fixed.
    In the same way, the shifts in (i) and (ii) multiply the pairs $\{\eta^2, \xi^{-1}\}$ and $\{\tilde{\xi} \eta^2, \xi^{-1}\}$ by $q$, respectively, where the ratio of the exponents at each of $s = 0$ and $s = \infty$ is fixed.
    Therefore, the equations are obtained as in the proof of \cref{thm:eta_direction} with the permutation of the zeros, and we verify them by direct computation.

    We show~\eqref{eq:gap_b3} in the same way as~\eqref{eq:Zk_eta}, where~\eqref{eq:two_point} is replaced with~\eqref{eq:Heine_pair}.
    From~\eqref{eq:b2b3_ratio}, the determinants of size $n-1$ and $n+1$ are given by the averages of $\prod_i (a - z_i)(b - z_i)$ and of its inverse.
    The points $(a,b)$ in terms of $s$ are $(q \xi^{-1}, q \tilde{\xi} \eta^2)$ and $(\xi^{-1}, \tilde{\xi} \eta^2)$, respectively.
    Hence, their product is proportional to $\det \left( \mathcal{N}(\tilde{\xi} \eta^2) + \mathcal{N}(\xi^{-1}) \right)$, where the proportionality factor is an explicit function of the parameters.
    Writing this determinant in terms of $(\mathsf{y}, \mathsf{w}_3)$, we obtain~\eqref{eq:gap_b3} by direct computation.
\end{proof}

\paragraph{Limit to the $z$-measure}
In the limit $q \to 1$ with $\xi = q^z$, $\tilde{\xi} = q^{-z'}$, and $\mathsf{h}_k = 1 - (1-q) \mathsf{u}_k$, the equations~\eqref{eq:k_rec_qz} reduce to those for $(\mathsf{W}_k, \mathsf{u}_k)$, which are of the form of d-P$(D_4^{(1)})$ as in \cref{sec:qPVI}.
They describe the shift of $k$ for the $z$-measure.

\paragraph{Partitions and the exchange of $n$ and $k$}
The shifts of $n$ and $k$ are interpreted in terms of the rectangular partition $(k^n)$, which consists of $n$ rows of length $k$.
By the Cauchy--Binet formula, we have for $k \ge 0$
\begin{align}
    Z_n^{(k)} = \frac{1}{n!} \oint_{\mathbb{T}^n} \left( \prod_{i=1}^n z_i \right)^k \prod_{i=1}^n \mathbb{I}(z_i) \prod_{i < j} |z_i - z_j|^2 \prod_{i=1}^n \frac{\dd{z_i}}{2 \pi \ii z_i} = \sum_{\ell(\lambda) \le n} s_\lambda(\tschur) \, s_{\lambda + (k^n)}(\tilde{\tschur}) \, , \label{eq:Zk_Schur_qz}
\end{align}
under the specialization~\eqref{eq:specialization_qz_meas}.
Here, $z_1, \ldots, z_n$ are the eigenvalues of $U \in \mathrm{U}(n)$, and $\prod_{i=1}^n z_i = \det U$ is the elementary symmetric function $e_n(z_1,\ldots,z_n)$.
Hence, $k \to k+1$ multiplies the integrand by $\det U$, and extends the rectangle by a column of length $n$ due to the Pieri rule, while $n \to n+1$ extends it by a row of length $k$.
We remark that $Z_n^{(k)}$ with $k \neq 0$ is not a distribution function of $\mu_{qz}$, since the added rectangle depends on $n$.

These two shifts are exchanged by the transposition of the rectangle, $(k^n)^{\rmT} = (n^k)$.
This transposition appears in the averages of the characteristic polynomials.
In terms of the average~\eqref{eq:average}, we have $Z_n^{(k)} / Z_n^{(0)} = \langle (\det U)^k \rangle_{n,0}$ for $Z_n^{(0)} \neq 0$, where $(\det U)^k$ is the product of $k$ characteristic polynomials $\det(U - x)$ at $x = 0$.
For $k = 1$, the Heine-type formula~\eqref{eq:Heine_biOP} at $a = 0$ provides $Z_n^{(1)} / Z_n^{(0)} = (-1)^n \pi_n^+(0)$.
For general $k$, the dual Cauchy identity transposes the rectangle $(k^n)$ for the $n$ eigenvalues to $(n^k)$ for the $k$ characteristic polynomials.
Accordingly, the average of the product of $k$ characteristic polynomials with respect to the weight function $\mathbb{I}$ is written as a determinant of size $k$ instead of $n$, which yields
\begin{align}
    \frac{Z_n^{(k)}}{Z_n^{(0)}} = (-1)^{nk} \det_{0 \le i, j \le k-1} \left( [z^j] \, \pi_{n+i}^+(z) \right) \, , \qquad k \ge 1 \, ,
\end{align}
where $[z^j]$ denotes the coefficient of $z^j$, and we assume $Z_m^{(0)} \neq 0$ for $n \le m \le n + k - 1$.
This is an example of the Brézin--Hikami duality for the averages of characteristic polynomials, where the size of the matrix and the number of the characteristic polynomials are exchanged; see, e.g.,~\cite{Brezin:2016,Forrester:2025}.
For the Hermitian matrix model with an external source, it is a consequence of the Fourier transformation exchanging the two variables of the spectral curve~\cite{Kimura:2014}, and in this sense corresponds to the Harnad duality.

For the equations, the exchange of $n$ and $k$ is accompanied by a map of the parameters $(\xi,\tilde{\xi},\eta^2)$.
In~\eqref{eq:Zk_Schur_qz}, it is related to the transposition for one of the two Schur functions, but not to that of $\lambda$ itself.
Indeed, $s_{\lambda^{\rmT}}(\tilde{\tschur})$ agrees with $(-1)^{|\lambda|} s_\lambda(\tilde{\tschur})$ after the replacement $(\tilde{\xi},\eta) \to (\tilde{\xi}^{-1},\tilde{\xi}\eta)$ in $\tilde{\tschur}$.
Since $\eta$ in $\tschur$ is not changed, $\eta^2$ is replaced with $\tilde{\xi} \eta^2$ in the measure.
Therefore, we consider
\begin{align}
    (n, k, \xi, \tilde{\xi}, \eta^2) \ \longmapsto \ (k, n, \xi, \tilde{\xi}^{-1}, \tilde{\xi} \eta^2) \, . \label{eq:half_transposition}
\end{align}
This map preserves the zeros of $\det \mathcal{N}^{(k)}(z)$ and the exponents up to the permutations and the rescaling of $z$.
It realizes an element of the Weyl group of type $D_5$ exchanging the shifts of $n$ and $k$, which acts as $\mathsf{b}_4 \leftrightarrow \mathsf{b}_5$ and $\mathsf{b}_2 \leftrightarrow \mathsf{b}_3$.
This is a symmetry of the equations, but not of the determinant, as we see by comparing the solutions for $n = k = 1$.

\paragraph{Non-intersecting paths}
Assume $0 < q < 1$, $\eta^2 < 0$, and $\xi, \tilde{\xi} \le 0$, which is the condition (iii) in \cref{prop:qz_measure}.
Taking $\eta = \ii |\eta|$ and rescaling the variable, we have
\begin{align}
    \mathbb{I}(-\ii z) = \frac{(\xi |\eta| z, - q |\eta| / z;q)_\infty}{(|\eta| z, - q \tilde{\xi} |\eta| / z;q)_\infty} \, ,
\end{align}
whose expansion coefficients are non-negative.
This rescaling changes $Z_n^{(k)}$ only by the factor $\ii^{nk}$, which we omit in this paragraph.
Then, $\mathbb{I}(-\ii z)$ is the generating function of the weights for a random walk on $\mathbb{Z}$, where $z$ and $z^{-1}$ correspond to the jumps to the left and to the right.
The factors in the denominator and in the numerator provide the jumps with the geometric distributions and those with the Bernoulli distributions, respectively.
For the $q$-Plancherel measure, the jumps to the left are only geometric, and those to the right are only Bernoulli.
By the Karlin--McGregor formula~\cite{Karlin1959}, also known as the Lindström--Gessel--Viennot formula~\cite{Lindstrom1973,Gessel1985}, $Z_n^{(k)}$ is the total weight of the paths of $n$ non-intersecting walkers starting from $n$ adjacent sites, and arriving at the $n$ adjacent sites shifted by $k$ to the right.
The shift of $n$ changes the number of the walkers, while that of $k$ describes the distribution of the displacement with the number of the walkers fixed.
Since the total weight is positive, we have $Z_n^{(k)} > 0$ for all $n$ and $k$.
Hence, $0 < x_n^{(k)+} x_n^{(k)-} < 1$ follows from~\eqref{eq:xk_def}, which shows that the distribution is log-concave in $k$.

\subsection{Limit to the $q$-Plancherel measure}\label{sec:k_direction}

We consider the limit $\xi, \tilde{\xi} \to 0$, where the $q$-deformed $z$-measure reduces to the $q$-Plancherel measure.
The relations in \cref{thm:qPVI,thm:eta_direction,thm:k_direction_qz} are rational in $(\xi, \tilde{\xi})$.
Thus, they hold in this limit by continuity, after the denominators are cleared.
In Sakai's classification~\cite{Sakai2001}, the surface of type $A_3^{(1)}$ degenerates to that of type $A_5^{(1)}$.
The shift of $n$ corresponds to $q$-P$(A_5^{(1)};a)$, and the shifts of $\eta^2$ and $k$ correspond to $q$-P$(A_5^{(1)};b)$.
The translations of $\mathsf{b}_2$ and $\mathsf{b}_3$ involve the shifts of $\xi$ and $\tilde{\xi}$, and are not considered in this limit.

\paragraph{Shift of $n$}
At $\xi = \tilde{\xi} = 0$, the relations~\eqref{eq:qPVI_qz} reduce to
\begin{align}
    f_n f_{n+1} = - \frac{(g_n - q^{-n})(g_n - \eta^2 q^{-n})}{q g_n} \, , \qquad
    g_n g_{n-1} = q^{1-2n} \eta^2 \, \frac{1 - q^n f_n}{1 - f_n} \, . \label{eq:qPIV_fg}
\end{align}
From~\eqref{eq:qPVI_qz_initial}, the initial condition is given by $f_0 = 1$ and $g_0 = I_0 / (I_0 - \eta^{-1} I_{-1})$, where $I_n$ is the Fourier coefficient for the $q$-Plancherel measure in \cref{sec:gap}.
From~\eqref{eq:F_ratio} and~\eqref{eq:xx_fg}, the distribution function is given by
\begin{align}
    \frac{F_{q\text{P}}(n+1) \, F_{q\text{P}}(n-1)}{F_{q\text{P}}(n)^2} = q^n \eta^{-2} g_n (1 - f_n) \, . \label{eq:gap_qP}
\end{align}

We compare these equations with $q$-P$(A_5^{(1)};a)$ of Kajiwara, Noumi, and Yamada~\cite{Kajiwara2000},
\begin{align}
    \mathcal{T}(\hat{f}_i) = \hat{a}_i \hat{a}_{i+1} \hat{f}_{i+1} \frac{1 + \hat{a}_{i+2} \hat{f}_{i+2} + \hat{a}_{i+2} \hat{a}_i \hat{f}_{i+2} \hat{f}_i}{1 + \hat{a}_i \hat{f}_i + \hat{a}_i \hat{a}_{i+1} \hat{f}_i \hat{f}_{i+1}} \, , \qquad
    \mathcal{T}(\hat{c}) = p \hat{c} \, , \qquad i \in \mathbb{Z}/3\mathbb{Z} \, , \label{eq:qPIV}
\end{align}
where $p$ is the base, and the parameters and the variables obey $\hat{a}_0 \hat{a}_1 \hat{a}_2 = p$ and $\hat{f}_0 \hat{f}_1 \hat{f}_2 = p \hat{c}^2$.

\begin{proposition}\label{prop:n_qPIV}
    The equations~\eqref{eq:qPIV_fg} are equivalent to $q$-P$(A_5^{(1)};a)$~\eqref{eq:qPIV} with $p = q^{\frac{1}{2}}$ and the parameters
    \begin{align}
        (\hat{a}_0,\hat{a}_1,\hat{a}_2) = (\eta, \, \eta^{-1}, \, q^{\frac{1}{2}}) \, , \qquad \hat{c} = q^{\frac{n}{2}} \, ,
    \end{align}
    where $\mathcal{T}$ is the shift $n \to n + 1$, under the identification
    \begin{align}
        (\hat{f}_0,\hat{f}_1,\hat{f}_2) = \left( - \eta \, \frac{g_n - q^{-n}}{f_n g_n} , \, - \eta^{-1} q^n g_n , \, \frac{q^{\frac{1}{2}} f_n}{g_n - q^{-n}} \right) \, . \label{eq:f_KNY}
    \end{align}
\end{proposition}
\begin{proof}
    We verify by direct computation that $(\hat{f}_0,\hat{f}_1,\hat{f}_2)$ obeys~\eqref{eq:qPIV}.
    Since~\eqref{eq:f_KNY} is a birational change of the variables, and each of the equations determines the evolution uniquely, they are equivalent.
\end{proof}

\paragraph{Shifts of $\eta^2$ and $k$}
At $\xi = \tilde{\xi} = 0$, the relations~\eqref{eq:eta_rec} reduce to
\begin{align}
    \mathsf{y} \, \overline{\mathsf{y}} = - \frac{\overline{\mathsf{w}} \, (\overline{\mathsf{w}} - q^{1-n} \eta^2)}{\overline{\mathsf{w}} - q^{1-n-k}} \, , \qquad
    \mathsf{w} \, \overline{\mathsf{w}} = - q^{1-n-k} \, \frac{\mathsf{y} \, (\mathsf{y} - \eta^2)}{\mathsf{y} - 1} \, . \label{eq:eta_qP}
\end{align}
Setting $p = q^{\frac{1}{2}}$, $\mathcal{X} = - \eta^{-1} \mathsf{y}$, and $\mathcal{Y} = - p^{2-2n-k} \, \eta / \overline{\mathsf{w}}$, we have
\begin{align}
    \mathcal{X} \, \overline{\mathcal{X}} = \frac{p^{1-2n}}{\mathcal{Y}} \frac{1 + p^k \eta \, \mathcal{Y}}{p^k \eta + \mathcal{Y}} \, , \qquad
    \mathcal{Y} \, \underline{\mathcal{Y}} = \frac{p^{1-2n}}{\mathcal{X}} \frac{1 + \eta \, \mathcal{X}}{\eta + \mathcal{X}} \, , \label{eq:qPIII}
\end{align}
where the shift $\eta^2 \to q \eta^2$ is $\eta \to p \eta$.
This is a specialization of $q$-P$(A_5^{(1)};b)$ with the base $p$; see, e.g.,~\cite{Kajiwara2000,Kajiwara2002}.
The relations~\eqref{eq:k_rec_qz} at $\xi = \tilde{\xi} = 0$ are of the same form as~\eqref{eq:eta_qP} for $(\mathsf{W}_k, \mathsf{h}_k^{-1})$ up to the rescaling of the variables.

\paragraph{Squared type}
The map~\eqref{eq:half_transposition} exchanges the limit $\xi, \tilde{\xi} \to 0$ with that to the squared type, $\xi, \xi' \to 0$ with $\eta'$ fixed, since $\tilde{\xi}$ is replaced with $\tilde{\xi}^{-1} = \xi'$.
Hence, for the squared type, the shift of $n$ gives $q$-P$(A_5^{(1)};b)$, and that of $k$ gives $q$-P$(A_5^{(1)};a)$.
The recurrence relation with respect to $n$ in~\cite{Kimura:2025eev} is a special case of the $q$-Painlevé V equation introduced in~\cite{Ramani:1991zz}, and is equivalent to the specialization of $q$-P$(A_5^{(1)};b)$ obtained here.

\section{$q$-Painlevé equations for the basic hypergeometric functions}\label{sec:q2F1_qP}

In this section, we derive the $q$-Painlevé equations with respect to $N$ and $\eta^2$ from the Lax pair in \cref{sec:q2F1}.
We also extend the result with respect to $N$ to the kernel of~\cite{Cuenca:2021}.
We then show in \cref{sec:consistency} that the results are consistent with those in \cref{sec:biOP_qP}, and that the two linear $q$-difference systems are related by the Harnad duality.

\subsection{$q$-P$(A_3^{(1)})$ for $\check{F}_{qz}(N)$ with respect to $N$}

We parametrize the matrix $\mathcal{L}_N(\zeta)$ as in~\cite{Jimbo1996}.
Define $\check{f}_N$, $\check{g}_N$, and $w_N$ by
\begin{align}
    (\mathcal{L}_N(\zeta))_{12} = w_N (\zeta - q^{-\frac{1}{2}} \check{f}_N) \, , \qquad
    \check{g}_N = - \frac{q^{-\frac{1}{2}} (\check{f}_N - q^N)^2}{(\mathcal{L}_N(q^{-\frac{1}{2}} \check{f}_N))_{11}} \, . \label{eq:fgN_def}
\end{align}
The other elements are determined by $\det \mathcal{L}_N(\zeta)$, the leading coefficient $\operatorname{diag}(-q^{\frac{1}{2}} \eta^{-1}, -q^{\frac{1}{2}} \xi \eta)$, and $\tr \mathcal{L}_N(0) = - q^{N-\frac{1}{2}} (\tilde{\xi} \eta + \eta^{-1})$.
As in $\check{F}_{qz}(N)$, the check mark distinguishes these variables from $(f_n, g_n)$ for $F_{qz}(n)$ in \cref{sec:qPVI}.

\begin{theorem}\label{thm:qPVI_N}
    Let $\xi, \tilde{\xi} \neq 0$, $\xi \not\in q^{\mathbb{Z}_{\le 0}}$, and $\tilde{\xi} \not\in q^{\mathbb{Z}_{\ge 0}}$.
    Assume that $\check{F}_{qz}(N) \neq 0$ and $w_N \neq 0$ for all $N \ge 0$, and that the denominators below do not vanish.
    The following relations hold for $N \ge 0$,
    \begin{align}
        \check{f}_N \check{f}_{N+1} = \frac{\tilde{\xi}}{\xi} \frac{(\check{g}_{N+1} - \eta q^{N+1})(\check{g}_{N+1} - \tilde{\xi}^{-1} \eta^{-1} q^{N+1})}{(\check{g}_{N+1} - \eta)(\check{g}_{N+1} - q \xi^{-1} \eta^{-1})} \, , \qquad
        \check{g}_N \check{g}_{N+1} = \frac{q}{\xi} \frac{(\check{f}_N - q^N)^2}{(\check{f}_N - \xi^{-1})(\check{f}_N - \tilde{\xi})} \, . \label{eq:qPVI_N}
    \end{align}
    This is $q$-P$(A_3^{(1)})$~\eqref{eq:qPVI_JS} with $\tpain = q^N$ and the parameters
    \begin{align}
        (\alpha_1,\alpha_2,\alpha_3,\alpha_4) = (1,1,\xi^{-1},\tilde{\xi}) \, , \qquad
        (\beta_1,\beta_2,\beta_3,\beta_4) = (q \eta, q \tilde{\xi}^{-1} \eta^{-1}, \eta, q \xi^{-1} \eta^{-1}) \, .
    \end{align}
    The distribution function $\check{F}_{qz}(N)$ is given for $N \ge 1$ by
    \begin{align}
        \frac{\check{F}_{qz}(N+1) \, \check{F}_{qz}(N-1)}{\check{F}_{qz}(N)^2} = \frac{(1 - \xi \check{f}_N)(\tilde{\xi} - \check{f}_N)(1 - \eta^{-1} \check{g}_N)(1 - q^{-1} \xi \eta \check{g}_{N+1})}{(1 - \xi q^N)(\tilde{\xi} - q^N)} \, . \label{eq:gap_fg}
    \end{align}
\end{theorem}

\begin{proof}
    Up to the scalar factor $\zeta/(\zeta - q^{N+\frac{1}{2}})$ of $\mathcal{B}_N(\zeta)$, the Lax pair in \cref{sec:q2F1} is that of~\cite{Jimbo1996}, from which~\eqref{eq:qPVI_N} follows, together with
    \begin{align}
        \frac{w_{N+1}}{w_N} = \frac{1 - \eta^{-1} \check{g}_{N+1}}{1 - q^{-1} \xi \eta \check{g}_{N+1}} \, . \label{eq:w_rec}
    \end{align}
    Set $\mathsf{v}_N = \mathsf{F}_{N+1}(q^{N+\frac{1}{2}})$, $\varrho_N = \check{F}_{qz}(N+1)/\check{F}_{qz}(N)$, and $\gamma_N = \mathsf{c}_{qz} \, (q \tilde{\xi})^{N+1} (\tilde{\xi}^{-1};q)_{N+1}/(\xi;q)_{N+1}$.
    From the definition of $\mathsf{F}_N$, we have $\mathsf{F}_N(q^{N+\frac{1}{2}}) = \varrho_N \mathsf{v}_N$.
    Since $\det m_N(\zeta) = 1$, we have $(\mathsf{f}(\zeta)^\perp)^{\rmT} m_N(\zeta)^{-1} = (\mathsf{F}_N(\zeta)^\perp)^{\rmT}$, and the residue of $m_N(\zeta)^{-1}$ at $\zeta = q^{N+\frac{1}{2}}$ is given by $- \gamma_N \mathsf{f}(q^{N+\frac{1}{2}}) (\mathsf{F}_N(q^{N+\frac{1}{2}})^\perp)^{\rmT}$.
    Together with $\mathcal{A}(\zeta)^{\rmT} \mathsf{g}(q\zeta) = q \, \mathsf{g}(\zeta)$ in \cref{prop:q2F1_diff_eq}, we obtain
    \begin{align}
        \operatorname*{Res}_{\zeta = q^{N-\frac{1}{2}}} \mathcal{A}_N(\zeta) = \gamma_{N-1} \varrho_N \mathsf{v}_N (\mathsf{v}_{N-1}^\perp)^{\rmT} \, , \qquad
        \mathcal{B}_N(\zeta) = 1 - \frac{\gamma_N \varrho_N}{\zeta - q^{N+\frac{1}{2}}} \mathsf{v}_N (\mathsf{v}_N^\perp)^{\rmT} \, . \label{eq:q2F1_residues}
    \end{align}
    The compatibility condition and~\eqref{eq:w_rec} imply $\gamma_N \varrho_N (\mathsf{v}_N (\mathsf{v}_N^\perp)^{\rmT})_{12} = q^{-\frac{1}{2}} w_N \check{g}_{N+1} / (1 - q^{-1} \xi \eta \check{g}_{N+1})$.
    Comparing the $(1,2)$-elements in~\eqref{eq:q2F1_residues}, we can write $\varrho_N/\varrho_{N-1}$ in terms of $(\check{f}_N,\check{g}_N,\check{g}_{N+1})$, which yields~\eqref{eq:gap_fg}.
\end{proof}

\begin{remark}\label{rem:qPVI_N_known}
    Let $0 < q < 1$, $0 < \eta' < 1$, $\xi = q^m$, and $\xi' < q^{m-1}$ with $m \in \mathbb{Z}_{>0}$ and $\xi' \neq 0$ in~\eqref{eq:prime_param}.
    Then, we have $\check{F}_{qz}(N) = \mathbb{P}_{qz}[l_1 \le N + m - 1]$ for the position $l_1 = \lambda_1 + m - 1$ of the largest particle in the little $q$-Jacobi ensemble~\eqref{eq:little_q_Jacobi}.
    The distribution of $l_1$ was studied by Borodin and Boyarchenko~\cite[Sections~10 and~11.7]{Borodin:2003CMP}.
    Let $m \ge 2$, and let $y(t)$ and $z(t)$ be the variables in~\cite[Theorem 10.3]{Borodin:2003CMP} for the weight function given below~\eqref{eq:little_q_Jacobi} and the polynomials of degree $m - 1$.
    For $N \ge 1$, we have
    \begin{align}
        y(q^{N+m}) = \xi \check{f}_N \, , \qquad
        z(q^{N+m-1}) = \xi \eta^{-1} \check{g}_N \, . \label{eq:BB_variables}
    \end{align}
    \cref{thm:qPVI_N} extends their result to general $(\xi,\tilde{\xi})$, for which the correlation kernel is not reduced to the Christoffel--Darboux kernel of finite rank.
    In addition, the formula~\eqref{eq:gap_fg} provides the distribution function only in terms of $(\check{f}_N,\check{g}_N)$, and the initial condition is given in terms of ${}_2\phi_1$ in \cref{prop:qPVI_initial}.
\end{remark}

The initial condition for $\check{g}_N$ is obtained from $\check{F}_{qz}(-1) = 0$.
That for $\check{f}_N$ is given in \cref{prop:qPVI_initial}, since it requires the equation with respect to $\eta^2$.

\begin{lemma}\label{lem:g0}
    Under the assumptions of \cref{thm:qPVI_N}, we have $\check{g}_0 = \eta$.
\end{lemma}
\begin{proof}
    From~\eqref{eq:w_rec} and the expression of $\mathcal{B}_{N-1}(\zeta)$, we have
    \begin{align}
        q^{\frac{1}{2}} \left( \eta^{-1} - \check{g}_N^{-1} \right) \gamma_{N-1} \, (\mathsf{F}_N(q^{N-\frac{1}{2}}))_1^2 = w_N \, \frac{\check{F}_{qz}(N-1)}{\check{F}_{qz}(N)} \, . \label{eq:g0_rel}
    \end{align}
    Replace $\mathsf{g}$ with $\chi \, \mathsf{g}$ for $\chi \in \mathbb{C}$, namely $K_{qz}$ with $\chi K_{qz}$.
    Accordingly, $\check{F}_{qz}(N)$ is replaced with $\det(1 - \chi K_{qz})_{\ell^2([N+\frac{1}{2},\infty))}$.
    Since \cref{prop:q2F1_diff_eq} is not affected by this replacement, \cref{prop:q2F1_Lax} and the relation~\eqref{eq:g0_rel} hold with $\gamma_{N-1} \to \chi \gamma_{N-1}$, also for $N = 0$, as long as the determinants for $N - 1$ and $N$ do not vanish.
    The determinants for $N = -1$ and $N = 0$ are entire functions of $\chi$, which are not identically zero, and hence do not vanish for $\chi \neq 1$ sufficiently close to 1.
    In the limit $\chi \to 1$, we have $\check{F}_{qz}(-1) = \mathbb{P}_{qz}[\lambda_1 \le -1] = 0$, while $\check{F}_{qz}(0) \neq 0$, so that $w_0$ and $\mathsf{F}_0(q^{-\frac{1}{2}})$ are finite.
    Since $(\mathsf{F}_0(q^{-\frac{1}{2}}))_1 \to \mathcal{P}_0 \to 1$ as $\eta \to 0$, it is not identically zero.
    Hence, we obtain $\check{g}_0 = \eta$ if $(\mathsf{F}_0(q^{-\frac{1}{2}}))_1 \neq 0$, and the other cases follow by continuity with respect to the parameters.
\end{proof}

\begin{theorem}\label{thm:qPVI_CGO}
    Let $0 < q < 1$, and let $K^{\alpha,\beta,\gamma,\delta}(x,y)$ be the basic hypergeometric kernel of~\cite{Cuenca:2021} in \cref{rem:CGO}, where $(\alpha,\beta,\gamma,\delta)$ is admissible in the sense of~\cite[Definition~2.1]{Cuenca:2021} with $\gamma \neq \delta$ and $\beta \neq q \gamma$.
    We use the parameters $(\xi,\tilde{\xi},\eta^2)$ in~\eqref{eq:CGO_param}, and set $\tpain_N = q^N/(\delta \zeta_+)$.
    For $N \in \mathbb{Z}$, let $\check{F}(N)$ be the probability that the corresponding point process has no point in $\{ x \in \zeta_+ q^{\mathbb{Z}} \mid x \ge \zeta_+ q^{-N-1} \}$.
    Define $\mathcal{L}_N(\zeta)$ as in \cref{sec:q2F1} for the restriction of this kernel to these points, where $x$ corresponds to $\zeta = q^{-\frac{1}{2}}/(\delta x)$, and $(\check{f}_N,\check{g}_N,w_N)$ by~\eqref{eq:fgN_def}, with $q^N$ replaced with $\tpain_N$.
    Assume that $\check{F}(N) \neq 0$ and $w_N \neq 0$ for all $N \in \mathbb{Z}$, and that the denominators in the relations below do not vanish after the replacement.
    Then, the relations~\eqref{eq:qPVI_N} and~\eqref{eq:gap_fg} hold for all $N \in \mathbb{Z}$ with $q^N$ replaced with $\tpain_N$.
\end{theorem}
\begin{proof}
    The probability $\check{F}(N)$ is the Fredholm determinant of the restriction of the kernel to the points $x = \delta^{-1} q^{-\nu}$ with $\nu - \nu_0 \in \mathbb{Z}_{\ge N+1}$ and $q^{-\nu_0} = \delta \zeta_+$.
    From~\eqref{eq:CGO_PQ}, the numerator of the kernel is written in terms of $\mathcal{P}_\nu$ and $\mathcal{Q}_{\nu-1}$, which obey the linear $q$-difference system in \cref{prop:q2F1_diff_eq} for any $\nu$.
    From $\alpha \beta < q^2 \gamma \delta$ and $q < |\alpha/\beta|, |\gamma/\delta| < q^{-1}$ for the admissible parameters, $(\xi,\tilde{\xi},\eta^2)$ is in the region~\eqref{eq:extended_region}, where these functions are understood by analytic continuation in $\eta^2$.
    They and the coefficient matrix $\mathcal{A}(\zeta)$ are finite, since $\eta^2 = \beta/(q\gamma) \neq 1$ and $\xi \eta^2 = \delta/\gamma \neq 1$.
    From $\theta_q(qz) = - z^{-1} \theta_q(z)$, the remaining factors obey the same recurrence relation in $\nu$ as those in $\mathsf{g}$, up to conjugation.
    These factors have no zero and no pole on the lattice, since $\alpha \zeta_+, \beta \zeta_+, \gamma \zeta_+, \delta \zeta_+ \not\in q^{\mathbb{Z}}$ for the admissible parameters.
    The condition $\alpha \beta < q^2 \gamma \delta$ means $|\tilde{\xi} \eta^2| < 1$.
    Hence, we can take $\varsigma$ with $|\eta| < |\varsigma| < |\tilde{\xi} \eta|^{-1}$.
    We replace $\mathsf{f}$ and $\mathsf{g}$ at $x = \delta^{-1} q^{-\nu}$ with $\varsigma^{-\nu} \mathsf{f}$ and $\varsigma^{\nu} \mathsf{g}$, which are square summable on the lattice.
    The conjugated kernel is of trace class, since the sum of the absolute values of its matrix elements converges from $\mathsf{f} = O(\eta^\nu)$ and $\mathsf{g} = O((q \tilde{\xi} \eta)^\nu)$, and the estimate~\eqref{eq:residue_bound} also holds.
    The poles of $m_N(\zeta)$ are located at $\zeta = q^{\nu - \frac{1}{2}}$ for these $\nu$.
    We replace the circles $|\zeta| = |q|^M$ in \cref{sec:q2F1} with $|\zeta| = |\delta \zeta_+|^{-1} q^M$, which are separated from the poles in the same way.
    This conjugation changes neither the Fredholm determinant nor the RHP for $m_N(\zeta)$, since the principal minors of the kernel and the products $\mathsf{f} \, \mathsf{g}^{\rmT}$ in the residue condition are invariant.
    We use it only for the convergence, and define $\mathcal{A}_N(\zeta)$ from the original $\mathcal{A}(\zeta)$.
    The proofs of \cref{prop:q2F1_Lax,thm:qPVI_N} use only these relations and $|\tilde{\xi} \eta^2| < 1$, and do not depend on the position of the lattice or on the constant prefactor of the kernel.
\end{proof}

In the limit $\delta \to \zeta_+^{-1}$ in \cref{rem:CGO}, we have $\tpain_N \to q^N$, and recover the relations in \cref{thm:qPVI_N}.
In contrast to \cref{lem:g0}, the initial condition $\check{g}_0 = \eta$ does not hold for \cref{thm:qPVI_CGO}, since $\check{F}(-1)$ is not zero in general.

\subsection{$q$-P$(A_3^{(1)})$ for $\check{F}_{qz}(N)$ with respect to $\eta^2$}\label{sec:qPVI_eta}

As discussed in \cref{sec:qPVI}, the distribution function of the $z$-measure is described by P$_\text{VI}$ with respect to $\eta^2$.
We consider its $q$-analogue.
Set
\begin{align}
    \mathfrak{f}_N = \check{f}_N \, \frac{\check{g}_N - \eta}{\check{g}_N - \tilde{\xi}^{-1} \eta^{-1} q^N} \, , \qquad
    \mathfrak{g}_N = \eta \, \check{g}_N \, . \label{eq:fg_eta}
\end{align}

\begin{theorem}\label{thm:qPVI_eta}
    Let $\xi, \tilde{\xi} \neq 0$, $\xi \not\in q^{\mathbb{Z}_{\le 0}}$, and $\tilde{\xi} \not\in q^{\mathbb{Z}_{\ge 0}}$.
    We use the notation $\overline{x} = x(q \eta^2)$ and $\underline{x} = x(q^{-1} \eta^2)$ as in \cref{sec:eta_direction}.
    Assume that $\check{F}_{qz}(N)$, $\overline{\check{F}}_{qz}(N)$, and $\underline{\check{F}}_{qz}(N)$ are nonzero for all $N \ge 0$.
    Assume also that $w_N$, $\overline{w}_N$, and the denominators in~\eqref{eq:fg_eta} and below are nonzero.
    We have for $N \ge 1$,
    \begin{align}
        \mathfrak{f}_N \overline{\mathfrak{f}}_N = \frac{\tilde{\xi}}{\xi} \frac{(\overline{\mathfrak{g}}_N - q \eta^2)(\overline{\mathfrak{g}}_N - q^{N+1} \eta^2)}{(\overline{\mathfrak{g}}_N - \tilde{\xi}^{-1} q^N)(\overline{\mathfrak{g}}_N - \xi^{-1} q)} \, , \qquad
        \mathfrak{g}_N \overline{\mathfrak{g}}_N = \frac{q^{N+1}}{\xi \tilde{\xi}} \frac{(\mathfrak{f}_N - \tilde{\xi} \eta^2)^2}{(\mathfrak{f}_N - \xi^{-1})(\mathfrak{f}_N - \tilde{\xi})} \, . \label{eq:qPVI_eta}
    \end{align}
    This is $q$-P$(A_3^{(1)})$~\eqref{eq:qPVI_JS} with $\tpain = \eta^2$ and the parameters
    \begin{align}
        (\alpha_1,\alpha_2,\alpha_3,\alpha_4) = (\tilde{\xi},\tilde{\xi},\xi^{-1},\tilde{\xi}) \, , \qquad
        (\beta_1,\beta_2,\beta_3,\beta_4) = (q,q^{N+1},\tilde{\xi}^{-1} q^N,\xi^{-1} q) \, .
    \end{align}
    The distribution function obeys
    \begin{align}
        \frac{\overline{\check{F}}_{qz}(N) \, \underline{\check{F}}_{qz}(N)}{\check{F}_{qz}(N)^2} = \frac{(1 - \xi \mathfrak{f}_N)(1 - \tilde{\xi}^{-1} \mathfrak{f}_N)(1 - \tilde{\xi} q^{-N} \mathfrak{g}_N)(1 - q^{-1} \xi \, \overline{\mathfrak{g}}_N)}{(1 - \eta^2)(1 - \xi \tilde{\xi} \eta^2)} \, . \label{eq:gap_eta}
    \end{align}
\end{theorem}

The proof is based on the linear $q$-difference system with respect to $\eta^2$.
Here, the shift of $\eta$ itself is given by $\overline{\eta} = q^{\frac{1}{2}} \eta$, with $\log \overline{\eta} = \log \eta + \frac{1}{2} \log q$.
\begin{lemma}\label{lem:contiguity}
    We have $\overline{\mathsf{f}}(\zeta) = q^{-\frac{1}{4}} \zeta^{\frac{1}{2}} \mathcal{S}(\zeta) \mathsf{f}(\zeta)$ and $\overline{\mathcal{A}}(\zeta) \mathcal{S}(\zeta) = q^{\frac{1}{2}} \mathcal{S}(q\zeta) \mathcal{A}(\zeta)$ with
    \begin{align}
        \mathcal{S}(\zeta) = 
        \begin{pmatrix}
            0 & 0 \\ 0 & \mathsf{s}
        \end{pmatrix}
        + \frac{1}{\Delta \zeta} 
        \begin{pmatrix}
            1 \\ - \dfrac{q^{\frac{1}{2}} \eta (1 - \tilde{\xi})}{1 - q \xi \tilde{\xi} \eta^2}
        \end{pmatrix}
        \begin{pmatrix}
            1 - \eta^2 & - \eta (1 - \xi)
        \end{pmatrix} \, , \qquad
        \mathsf{s} = \frac{1 - q \xi \eta^2}{1 - q \xi \tilde{\xi} \eta^2} \, .
    \end{align}
    Moreover, we have $\overline{\mathsf{g}}(\zeta)^{\rmT} \mathcal{S}(\zeta) = q^{\frac{1}{4}} \zeta^{-\frac{1}{2}} \mathsf{g}(\zeta)^{\rmT}$.
\end{lemma}
\begin{proof}
    By rescaling the integration variable, $\mathcal{P}_n$ and $\mathcal{Q}_{n-1}$ are written in terms of the Fourier coefficients of $E(s) = (q \xi s, q \tilde{\xi} \eta^2/s;q)_\infty / (s, \eta^2/s;q)_\infty$.
    The ratios $\overline{E}(s)/E(s)$ and $E(q^{-1}s)/E(s)$ are rational functions of $s$.
    They provide linear relations between the Fourier coefficients of $\overline{E}(s)$ and $E(s)$, from which we obtain the relation for $\mathsf{f}$ with $q^n = q^{\frac{1}{2}} \zeta$.
    It extends to $n \not\in \mathbb{Z}$ in terms of ${}_2\phi_1$.
    The relation between $\mathcal{A}$ and $\mathcal{S}$ is verified directly.
    The last relation follows from $(\mathcal{S} \mathsf{f})^{\perp \rmT} \mathcal{S} = (\det \mathcal{S}) \, \mathsf{f}^{\perp \rmT}$ and $\overline{\mathsf{c}_{qz}}/\mathsf{c}_{qz} = q^{\frac{1}{2}}/(\zeta \det \mathcal{S}(\zeta))$.
\end{proof}

\begin{proposition}\label{prop:C_N}
    Let $(1, \ell_N)$ be the left eigenvector of $\mathcal{L}_N(0)$ with the eigenvalue $- q^{N-\frac{1}{2}} \eta^{-1}$.
    We have
    \begin{align}
        \overline{\mathsf{F}}_N(\zeta) = q^{-\frac{1}{4}} \zeta^{\frac{1}{2}} \, \mathcal{C}_N(\zeta) \mathsf{F}_N(\zeta) \, , \qquad
        \overline{\mathcal{L}}_N(\zeta) \mathcal{C}_N(\zeta) = q^{\frac{1}{2}} \mathcal{C}_N(q\zeta) \mathcal{L}_N(\zeta) \, , \label{eq:eta_Lax}
    \end{align}
    where, with $c_N$ independent of $\zeta$,
    \begin{align}
        \mathcal{C}_N(\zeta) = 
        \mathcal{V}_N 
        \begin{pmatrix}
            \zeta^{-1} & 0 \\ 0 & 1
        \end{pmatrix}
        \begin{pmatrix}
            1 & \ell_N \\ 0 & 1
        \end{pmatrix} \, , \qquad
        \mathcal{V}_N = 
        \begin{pmatrix}
            \Delta^{-1} (1 - \eta^2) & 0 \\ c_N & \mathsf{s}
        \end{pmatrix} \, . \label{eq:C_N}
    \end{align}
\end{proposition}
\begin{proof}
    Set $\mathcal{C}_N(\zeta) = \overline{m}_N(\zeta) \mathcal{S}(\zeta) m_N(\zeta)^{-1}$.
    The function $m_N(\zeta) \left( 1 - \mathsf{f}(\zeta) \mathsf{g}(\zeta)^{\rmT} / (\zeta - q^y) \right)$ is regular at $\zeta = q^y$ for $y \ge N + \frac{1}{2}$, and thus $\mathcal{C}_N(\zeta)$ is equal, up to regular invertible factors on both sides, to
    \begin{align}
        \left( 1 + \frac{\overline{\mathsf{f}} \, \overline{\mathsf{g}}^{\rmT}}{\zeta - q^y} \right) \mathcal{S} \left( 1 - \frac{\mathsf{f} \, \mathsf{g}^{\rmT}}{\zeta - q^y} \right)
        = \mathcal{S} + \frac{\overline{\mathsf{f}} \, \overline{\mathsf{g}}^{\rmT} \mathcal{S} - \mathcal{S} \mathsf{f} \, \mathsf{g}^{\rmT}}{\zeta - q^y} = \mathcal{S} 
    \end{align}
    by \cref{lem:contiguity}.
    Hence, $\mathcal{C}_N(\zeta)$ is regular except for $\zeta = 0$.
    Since $m_N(\zeta)$ and $\overline{m}_N(\zeta)$ are bounded on the circles $|\zeta| = |q|^M$ as $M \to \infty$, $\zeta = 0$ is at most a simple pole.
    Together with $m_N(\infty) = 1$ and $\det m_N(\zeta) = 1$, we obtain
    \begin{align}
        \mathcal{C}_N(\zeta) = 
        \begin{pmatrix}
            0 & 0 \\ 0 & \mathsf{s}
        \end{pmatrix}
        + \zeta^{-1} R_N \, , \qquad
        \det \mathcal{C}_N(\zeta) = \det \mathcal{S}(\zeta) \, ,
    \end{align}
    which implies $\det R_N = 0$ and $(R_N)_{11} = \Delta^{-1} (1 - \eta^2)$.
    The second relation in~\eqref{eq:eta_Lax} follows from \cref{lem:contiguity}.
    At $\zeta \to 0$, it yields $\overline{\mathcal{L}}_N(0) R_N = q^{-\frac{1}{2}} R_N \mathcal{L}_N(0)$.
    The eigenvalues of $q^{-\frac{1}{2}} \mathcal{L}_N(0)$ are $- q^{N-1} \tilde{\xi} \eta$ and $- q^{N-1} \eta^{-1}$, and those of $\overline{\mathcal{L}}_N(0)$ are $- q^N \tilde{\xi} \eta$ and $- q^{N-1} \eta^{-1}$.
    Since $|\tilde{\xi} \eta^2| < 1$, the only common value is $- q^{N-1} \eta^{-1}$.
    Therefore, the rows of $R_N$ are proportional to the left eigenvector $(1,\ell_N)$, from which we obtain~\eqref{eq:C_N}.
\end{proof}

\begin{proof}[Proof of \cref{thm:qPVI_eta}]
    We assume that $\ell_N$ is finite and nonzero.
    The excluded values of the parameters are recovered by continuity.
    From \cref{prop:C_N}, $\overline{\mathcal{L}}_N(\zeta)$ is written in terms of $\mathcal{L}_N(\zeta)$, $\ell_N$, and $\mathcal{V}_N$.
    Since $\mathcal{V}_N$ is lower triangular, the zero of $(\overline{\mathcal{L}}_N(\zeta))_{12}$ and the value of $(\overline{\mathcal{L}}_N(\zeta))_{11}$ at this zero do not depend on $c_N$.
    Hence, $(\overline{\check{f}}_N, \overline{\mathfrak{g}}_N)$ is given by $\mathcal{L}_N(\zeta)$ and $\ell_N$.
    Conversely, $\mathcal{L}_N(\zeta)$ is determined by $(\overline{\check{f}}_N, \overline{\mathfrak{g}}_N, \ell_N)$, together with its determinant, its leading coefficient, and the eigenvalues of $\mathcal{L}_N(0)$.
    By direct computation, we verify that $(\check{f}_N, \check{g}_N)$ obtained from this expression does not depend on $\ell_N$, and that $(\mathfrak{f}_N, \mathfrak{g}_N)$ in~\eqref{eq:fg_eta} obeys~\eqref{eq:qPVI_eta}.

    We then consider the distribution function.
    Evaluating~\eqref{eq:eta_Lax} at $\zeta = q^{N+\frac{1}{2}}$ with $\mathsf{F}_N(q^{N+\frac{1}{2}}) = \varrho_N \mathsf{v}_N$, and using the expression of $\gamma_N \varrho_N (\mathsf{v}_N (\mathsf{v}_N^\perp)^{\rmT})_{12}$ in the proof of \cref{thm:qPVI_N}, we obtain
    \begin{align}
        \frac{\overline{\varrho}_N}{\varrho_N} = q^{-N} \, \overline{\check{f}}_N \, \frac{1 - q^{-1} \xi \, \overline{\mathfrak{g}}_{N+1}}{1 - \tilde{\xi} q^{-N-1} \, \overline{\mathfrak{g}}_{N+1}} \, , \qquad \varrho_N = \frac{\check{F}_{qz}(N+1)}{\check{F}_{qz}(N)} \, . \label{eq:rho_eta}
    \end{align}
    Let $\Theta_N$ and $\Theta_N'$ be the left- and right-hand sides of~\eqref{eq:gap_eta}.
    From~\eqref{eq:rho_eta} and its shift $\eta^2 \to q^{-1} \eta^2$, the ratio $\Theta_{N+1}/\Theta_N = \overline{\varrho}_N \underline{\varrho}_N / \varrho_N^2$ is a rational function of $(\overline{\check{f}}_N, \overline{\mathfrak{g}}_N)$, and so is $\Theta_{N+1}'/\Theta_N'$ from~\eqref{eq:qPVI_N}.
    We verify directly that they coincide.
    Hence, it is sufficient to show $\Theta_0 = \Theta_0'$.
    This relation follows from $\check{g}_0 = \eta$ (\cref{lem:g0}) and $\check{F}_{qz}(0) = Z^{-1} = \mu_{qz}(\varnothing)$ in~\eqref{eq:qz_measure}.
\end{proof}

\begin{proposition}\label{prop:qPVI_initial}
    Under the assumptions of \cref{thm:qPVI_N}, the initial condition for~\eqref{eq:qPVI_N} is given by
    \begin{align}
        \check{g}_0 = \eta \, , \qquad
        \check{f}_0 = \frac{(2 \tilde{\xi} - \xi \tilde{\xi} - 1) \, r - (\tilde{\xi} - \xi)}{(\tilde{\xi} - \xi) \, r - (1 + \xi \tilde{\xi} - 2 \xi)} \, , \qquad
        r = \frac{\check{I}_0(\eta^2)}{\check{I}_0(q^{-1} \eta^2)} \, , \label{eq:qPVI_initial}
    \end{align}
    where $\check{I}_n = \check{I}_n(\eta^2)$ is the Fourier coefficient in \cref{prop:Toeplitz_Schur} under the specialization~\eqref{eq:specialization_qz_meas},
    \begin{align}
        & \sum_{n \in \mathbb{Z}} \check{I}_n z^n = \frac{(- \eta z, - q \tilde{\xi} \eta/z;q)_\infty}{(- \xi \eta z, - q \eta/z;q)_\infty} \, , \nonumber \\
        & \check{F}_{qz}(N) = Z^{-1} \det_{0 \le i, j \le N-1} \check{I}_{-i+j} \, , \quad
        \check{I}_0 = {}_2\phi_1 \left( 
        \begin{matrix}
            \xi^{-1} , \tilde{\xi} \\ q
        \end{matrix} ; q, q \xi \eta^2
        \right) \, .
    \end{align}
\end{proposition}
\begin{proof}
    The first relation is shown in \cref{lem:g0}.
    For $N = 0$, we have $\varrho_0 = \check{I}_0$.
    From $\check{g}_0 = \eta$ and~\eqref{eq:qPVI_N}, \eqref{eq:rho_eta} provides $\overline{\check{I}}_0/\check{I}_0$ as a fractional linear function of $\overline{\check{f}}_0$.
    Solving this relation for $\overline{\check{f}}_0$ and shifting $\eta^2 \to q^{-1} \eta^2$, we obtain~\eqref{eq:qPVI_initial}.
    Here, \eqref{eq:rho_eta} requires the assumptions of \cref{thm:qPVI_eta}, which hold for generic parameters, i.e., except on the zeros of analytic functions of the parameters which are not identically zero.
    The other cases follow by analytic continuation in the parameters.
\end{proof}

\subsection{Duality of the two $q$-RHPs}\label{sec:consistency}

The function $F_{qz}(n)$ is described by the first $q$-RHP in \cref{thm:qPVI}, and also by the second one in \cref{thm:qPVI_N} through the transposition of the partition.
We show that the two descriptions of $F_{qz}(n)$ are related by an explicit rational map, and that this map is given by the Harnad duality of the linear $q$-difference systems.
In this subsection, we assume $\xi, \tilde{\xi} \neq 0$.

\paragraph{Transposition}
As shown in \cref{sec:z_measure}, $\mu_{qz}(\lambda^{\rmT})$ is given by $\mu_{qz}(\lambda)$ with the exchange of the parameters
\begin{align}
    (\xi,\tilde{\xi},\eta) \ \longmapsto \ (\tilde{\xi},\xi,\eta) \, . \label{eq:transposition}
\end{align}
Therefore, we have~\eqref{eq:intro_transposition}, and $F_{qz}(n)$ is obtained from the results above by this exchange.
Denoting by $f_n^\vee$ and $g_n^\vee$ the variables obtained from $\check{f}_N$ and $\check{g}_N$ in \cref{thm:qPVI_N} with $N = n$, we have
\begin{align}
    f_n^\vee f_{n+1}^\vee = \frac{\xi}{\tilde{\xi}} \frac{(g_{n+1}^\vee - \eta q^{n+1})(g_{n+1}^\vee - \xi^{-1} \eta^{-1} q^{n+1})}{(g_{n+1}^\vee - \eta)(g_{n+1}^\vee - q \tilde{\xi}^{-1} \eta^{-1})} \, , \qquad
    g_n^\vee g_{n+1}^\vee = \frac{q}{\tilde{\xi}} \frac{(f_n^\vee - q^n)^2}{(f_n^\vee - \tilde{\xi}^{-1})(f_n^\vee - \xi)} \, , \label{eq:qPVI_vee}
\end{align}
with $g_0^\vee = \eta$, and
\begin{align}
    \frac{F_{qz}(n+1) \, F_{qz}(n-1)}{F_{qz}(n)^2} = \frac{(1 - \tilde{\xi} f_n^\vee)(\xi - f_n^\vee)(1 - \eta^{-1} g_n^\vee)(1 - q^{-1} \tilde{\xi} \eta g_{n+1}^\vee)}{(1 - \tilde{\xi} q^n)(\xi - q^n)} \, . \label{eq:gap_vee}
\end{align}

\paragraph{Comparison of the linear $q$-difference systems}
The two linear $q$-difference systems for $F_{qz}(n)$ are given by $\mathcal{N}_n(z)$ in \cref{sec:qPVI} and $\mathcal{L}_n(\zeta)$ with the exchange~\eqref{eq:transposition}.
The zeros of the determinant are $\{\eta^{-1}, \xi^{-1} \eta^{-1}, \eta, \tilde{\xi} \eta\}$ for the first one, and $\{q^n, q^n, \xi, \tilde{\xi}^{-1}\}$ in terms of $q^{\frac{1}{2}} \zeta$ for the second one.
The exponents at $\infty$ and $0$ are $\{q^n, \xi\}$ and $\{\tilde{\xi} q^n, 1\}$ for the first one, and $\{1, \tilde{\xi} \eta^2\}$ and $\{1, \xi \eta^2\}$ for the second one up to overall factors.

The parameters nevertheless agree as follows.
Let $\mathsf{b}_i$ be the variables in \cref{sec:k_direction_qz} for the first system, where we have $\mathsf{b}_4 = \mathsf{b}_2^{-1}$ at $k = 0$.
The ratios of the zeros and those of the exponents of the second system are given in the same way by the variables
\begin{align}
    (\mathsf{b}_1^\vee, \mathsf{b}_2^\vee, \mathsf{b}_3^\vee, \mathsf{b}_4^\vee, \mathsf{b}_5^\vee) = (\mathsf{b}_5, \, \mathsf{b}_2, \, \mathsf{b}_4^{-1}, \, \mathsf{b}_1, \, \mathsf{b}_3^{-1}) \, . \label{eq:b_vee}
\end{align}
Therefore, the two sets of the parameters are related by an element of the Weyl group of type $D_5$.

\paragraph{Relation between the solutions}
The two solutions to $q$-P$(A_3^{(1)})$ are related explicitly.

\begin{proposition}\label{prop:consistency}
    Let $\xi \not\in q^{\mathbb{Z}_{\ge 0}}$ and $\tilde{\xi} \not\in q^{\mathbb{Z}_{\le 0}}$, and assume that $(f_n, g_n)$ and $(f_n^\vee, g_n^\vee)$ are well-defined, and that the denominators below do not vanish.
    For $n \ge 0$, we have
    \begin{align}
        f_n^\vee = q^n f_n \, \frac{q^n g_n - \xi \eta^2 - \xi q^n f_n (g_n - \tilde{\xi} \eta^2)}{q^n g_n - \eta^2 - q^n f_n (\xi g_n - \tilde{\xi} \eta^2)} \, , \qquad
        g_n^\vee \, \frac{f_n^\vee - \xi}{f_n^\vee - q^n} = \frac{g_n}{\eta} \, \frac{\xi f_n - 1}{\tilde{\xi} f_n - q^{-n}} \, . \label{eq:consistency_map}
    \end{align}
    The inverse map is given by
    \begin{align}
        f_n = \frac{f_n^\vee}{q^n} \, \frac{\mathsf{H}_n - \eta^2}{\mathsf{H}_n - \xi \eta^2} \, , \qquad
        g_n = \mathsf{H}_n \, \frac{\tilde{\xi} f_n - q^{-n}}{\xi f_n - 1} \, , \qquad
        \mathsf{H}_n = \eta \, g_n^\vee \, \frac{f_n^\vee - \xi}{f_n^\vee - q^n} \, . \label{eq:consistency_inverse}
    \end{align}
    Under the map~\eqref{eq:consistency_map}, $q$-P$(A_3^{(1)})$~\eqref{eq:qPVI_qz} for $(f_n, g_n)$ is converted to $q$-P$(A_3^{(1)})$~\eqref{eq:qPVI_vee} for $(f_n^\vee, g_n^\vee)$, and the right-hand side of~\eqref{eq:gap_vee} is equal to $1 - x_n^+ x_n^-$ with~\eqref{eq:xx_fg}.
\end{proposition}
\begin{proof}
    Let $(f_n', g_n')$ be the variables defined by~\eqref{eq:consistency_map} from $(f_n, g_n)$.
    We show that they agree with $(f_n^\vee, g_n^\vee)$.
    From~\eqref{eq:qPVI_qz}, $(f_{n+1}, g_{n+1})$ is a rational function of $(f_n, g_n)$, and so is $(f_{n+1}', g_{n+1}')$.
    By direct computation, we verify that $(f_n', g_n')$ obeys~\eqref{eq:qPVI_vee}, and that the right-hand side of~\eqref{eq:gap_vee} is equal to $1 - x_n^+ x_n^-$ with~\eqref{eq:xx_fg}.
    These are identities of rational functions of $(f_n, g_n, q^n)$.
    Since~\eqref{eq:qPVI_vee} determines the solution from its initial condition, it is sufficient to consider $n = 0$.

    From $f_0 = 1$ in~\eqref{eq:qPVI_qz_initial}, we have $g_0' = \eta = g_0^\vee$.
    In addition, $f_0'$ is written in terms of $g_0$, and hence in terms of $x_1^+ = - I_{-1}/I_0$.
    On the other hand, \cref{prop:qPVI_initial} with the exchange~\eqref{eq:transposition} provides $f_0^\vee$ in terms of $I_0(\eta^2)/I_0(q^{-1} \eta^2)$, where we write the dependence of $I_n$ on $\eta^2$ explicitly.
    Comparing the Fourier coefficients of $\mathbb{I}(z)$ for $\eta^2$ and $q^{-1} \eta^2$, we have a linear relation among $I_0(q^{-1} \eta^2)$, $I_0(\eta^2)$, and $I_{-1}(\eta^2)$.
    With this relation, we verify $f_0^\vee = f_0'$ directly.

    The inverse map~\eqref{eq:consistency_inverse} is verified by direct computation.
\end{proof}

The space of initial conditions of each equation is the surface obtained by blowing up $\mathbb{P}^1 \times \mathbb{P}^1$ at eight points.
Assume that $\xi \neq q^n$ and $\tilde{\xi} \neq q^{-n}$, and that these points are distinct, except for $(q^n,0)$ for $(f_n^\vee,g_n^\vee)$, which appears twice.
Then, the map~\eqref{eq:consistency_map} lifts to an isomorphism between the two surfaces.
It maps each irreducible component of the anticanonical divisor of type $A_3^{(1)}$, i.e., the strict transform of each of the lines $f_n = 0, \infty$ and $g_n = 0, \infty$, to the corresponding one for $(f_n^\vee, g_n^\vee)$.
Hence, this isomorphism is given by an element of the affine Weyl group of type $D_5^{(1)}$~\cite{Sakai2001}, and in this sense is a Bäcklund transformation of $q$-P$(A_3^{(1)})$.
More explicitly, for $\tilde{\xi} q^n \neq \xi$, let $\mathcal{E}_1, \ldots, \mathcal{E}_8$ be the exceptional curves over the points
\begin{align}
    (f_n,g_n) = (0,q^{-n}) , \, (0,\eta^2 q^{-n}) , \, (\infty,\xi^{-1} q) , \, (\infty,\tilde{\xi} \eta^2) , \, (q^{-n},0) , \, (\tilde{\xi}^{-1} q^{-n},0) , \, (1,\infty) , \, (\xi^{-1},\infty) \, ,
\end{align}
and let $\mathcal{H}_f$ and $\mathcal{H}_g$ be the classes of the lines $f_n = \text{const}$ and $g_n = \text{const}$.
Then, the corresponding classes for $(f_n^\vee,g_n^\vee)$ are given by
\begin{align}
    \mathcal{H}_{f^\vee} = 2 \mathcal{H}_f + \mathcal{H}_g - \mathcal{E}_2 - \mathcal{E}_4 - \mathcal{E}_6 - \mathcal{E}_8 \, , \qquad
    \mathcal{H}_{g^\vee} = 3 \mathcal{H}_f + 2 \mathcal{H}_g - \mathcal{E}_2 - \mathcal{E}_4 - \mathcal{E}_5 - 2 \mathcal{E}_6 - \mathcal{E}_7 - 2 \mathcal{E}_8 \, ,
\end{align}
which obey $\mathcal{H}_{f^\vee}^2 = \mathcal{H}_{g^\vee}^2 = 0$ and $\mathcal{H}_{f^\vee} \cdot \mathcal{H}_{g^\vee} = 1$.
The classes of the exceptional curves for $(f_n^\vee,g_n^\vee)$ are listed in the ancillary files, where all the classes and the case $\tilde{\xi} q^n = \xi$ are verified.
See~\cite{Sasaki:2022} for the relation between the affine Weyl group symmetry of $q$-P$(A_3^{(1)})$ and the $q$-middle convolution, which is a transformation of linear $q$-difference systems.

\paragraph{Harnad duality}
Set $\hat{\zeta} = q^{\frac{1}{2}} \zeta$, and let $\mathcal{A}_n(\zeta)$ and $\mathsf{F}_n(\zeta)$ be the coefficient matrix and the dressed function in \cref{sec:q2F1} with $N = n$ and the exchange~\eqref{eq:transposition}.
For the first system, we apply a scalar gauge transformation, and set
\begin{align}
    \Phi_n(z) = \frac{(\eta z;q)_\infty}{(\xi \eta z;q)_\infty} \Psi_n(z) \, , \qquad
    \Phi_n(qz) = \frac{\mathcal{N}_n(z)}{d(z)} \Phi_n(z) \, , \qquad
    d(z) = (1 - \eta z)(z - \tilde{\xi} \eta) \, . \label{eq:Phi_def}
\end{align}
The determinant of $\mathcal{N}_n(z)$ vanishes at the zeros of $d(z)$, and hence the residues of $\mathcal{N}_n(z)/d(z)$ are of rank at most one.
Therefore, there exist constant matrices $\mathsf{R}$ and $\mathsf{S}$ such that
\begin{align}
    \frac{\mathcal{N}_n(z)}{d(z)} = \mathsf{A} + \mathsf{R} (z - \mathsf{D})^{-1} \mathsf{S} \, , \qquad
    \mathsf{A} = \operatorname{diag}(q^n, \xi) \, , \qquad
    \mathsf{D} = \operatorname{diag}(\eta^{-1}, \tilde{\xi} \eta) \, . \label{eq:Harnad_first}
\end{align}
As in the differential case~\cite{Harnad:1994,Harnad:2002}, the dual coefficient matrix is defined by exchanging the roles of $(z, \mathsf{D})$ and $(\hat{\zeta}, \mathsf{A})$,
\begin{align}
    \mathcal{M}_n(\hat{\zeta}) = \mathsf{D} + \mathsf{S} (\hat{\zeta} - \mathsf{A})^{-1} \mathsf{R} \, . \label{eq:Harnad_dual}
\end{align}
The matrices $\mathsf{R}$ and $\mathsf{S}$ are determined up to $(\mathsf{R}, \mathsf{S}) \to (\mathsf{R} \mathsf{K}, \mathsf{K}^{-1} \mathsf{S})$ with a constant diagonal matrix $\mathsf{K}$, which acts on $\mathcal{M}_n(\hat{\zeta})$ by the conjugation.

\begin{proposition}\label{prop:Harnad}
    Under the assumptions of \cref{prop:consistency}, $\mathcal{A}_n(\zeta)$ is equal to $\mathcal{M}_n(\hat{\zeta})^{\rmT}$ up to the conjugation by a constant diagonal matrix, where $(f_n^\vee, g_n^\vee)$ is given by~\eqref{eq:consistency_map}.
    In particular, the two systems have the same spectral curve,
    \begin{align}
        \det(z - \mathsf{D}) \det \left( \hat{\zeta} - \frac{\mathcal{N}_n(z)}{d(z)} \right) = \det(\hat{\zeta} - \mathsf{A}) \det \left( z - \mathcal{A}_n(\zeta) \right) \, . \label{eq:Harnad_curve}
    \end{align}
\end{proposition}
\begin{proof}
    With $\mathcal{A}_n(\zeta)$ replaced with $\mathcal{M}_n(\hat{\zeta})$, both sides of~\eqref{eq:Harnad_curve} are equal to
    \begin{align}
        \det
        \begin{pmatrix}
            \hat{\zeta} - \mathsf{A} & - \mathsf{R} \\ - \mathsf{S} & z - \mathsf{D}
        \end{pmatrix} \, .
    \end{align}
    At $z = 0$, we obtain $\det \mathcal{M}_n(\hat{\zeta}) = (1 - \tilde{\xi} \hat{\zeta}) / (\xi - \hat{\zeta})$.
    At $\hat{\zeta} = 0$, we see that the eigenvalues of $\mathcal{M}_n(0)$ are $\eta$ and $\xi^{-1} \eta^{-1}$.
    These properties and $\mathcal{M}_n(\infty) = \mathsf{D}$ agree with those of $\mathcal{A}_n(\zeta)$ in \cref{prop:q2F1_Lax}.
    We verify by direct computation that $\hat{\zeta} = f_n^\vee$ is the zero of $(\mathcal{M}_n(\hat{\zeta}))_{21}$, and that
    \begin{align}
        (\mathcal{M}_n(f_n^\vee))_{11} = \frac{f_n^\vee - q^n}{(f_n^\vee - \xi) \, g_n^\vee} \, ,
    \end{align}
    which is the definition of $g_n^\vee$ in~\eqref{eq:fgN_def}.
    These data determine the matrix up to the conjugation by a constant diagonal matrix.
\end{proof}

Hence, the map~\eqref{eq:consistency_map} is the Harnad duality written in terms of the variables of $q$-P$(A_3^{(1)})$.
Under this duality, the shift $z \to qz$ for the first system corresponds to the multiplication by $\hat{\zeta}$ for the second one, and the multiplication by $z$ corresponds to the shift $\hat{\zeta} \to q \hat{\zeta}$.
The solutions to the two $q$-RHPs are also related.
In the differential case, the duality exchanges the multiplication by the variable and the derivative, and is realized by the Fourier--Laplace transform; see, e.g.,~\cite{Hock:2024} for the $x$-$y$ duality.
In the present case, the corresponding transform has the kernel $z^r$ for $\hat{\zeta} = q^r$.
Since $z^r = \exp \left( \log z \log \hat{\zeta} / \log q \right)$, it is the Fourier--Laplace kernel in the variables $\log z$ and $\log \hat{\zeta}$, and we regard this transform as a $q$-analogue of the Fourier--Laplace transform.

\begin{theorem}\label{thm:Harnad_solution}
    Let $n \ge 1$, and assume $x_n^+ x_n^- \neq 0$ in addition to the assumptions of \cref{prop:consistency}.
    There exists an invertible constant matrix $\mathsf{G}_n$ such that, for $r \in \mathbb{Z}$ with $r \ge n+1$ and $|q \eta| < \rho < 1$,
    \begin{align}
        \mathsf{F}_n(q^{r - \frac{1}{2}}) = \mathsf{G}_n \left( 1 - q^{-r} \mathsf{A} \right) \oint_{|w| = \rho} \frac{(q \tilde{\xi} \eta / w;q)_\infty}{(q \eta / w;q)_\infty}
        \begin{pmatrix}
            Y_n(w)_{22} \\ - \kappa_n^2 \, Y_n(w)_{12}
        \end{pmatrix}
        w^r \, \frac{\dd{w}}{2 \pi \ii w} \, . \label{eq:Mellin}
    \end{align}
\end{theorem}
\begin{proof}
    By direct computation, we have $\det \mathsf{R} \det \mathsf{S} = (\xi - q^n)(\tilde{\xi} q^n - 1) \, x_n^+ x_n^-$, and hence $\mathsf{R}$ and $\mathsf{S}$ are invertible.
    For $|z| < |q|^{-1}$, let $\Upsilon(z)$ be the first column of $(\Phi_n(qz)^{-1})^{\rmT}$, and set $\Omega(z) = (z - \mathsf{D})^{-1} \mathsf{R}^{\rmT} \Upsilon(z)$.
    From~\eqref{eq:Phi_def} and~\eqref{eq:Harnad_first}, we have for $|z| < 1$
    \begin{align}
        \Upsilon(q^{-1} z) = \mathsf{A} \Upsilon(z) + \mathsf{S}^{\rmT} \Omega(z) \, , \qquad
        z \, \Omega(z) = \mathsf{D} \Omega(z) + \mathsf{R}^{\rmT} \Upsilon(z) \, . \label{eq:Harnad_pair}
    \end{align}
    From the definition of $\Psi_n$ in \cref{prop:biOP_Lax}, $\Upsilon(q^{-1} w)$ is equal to the vector in~\eqref{eq:Mellin} including the factor in front of it.
    Hence, the poles of $\Upsilon(z)$ in $0 < |z| < |q|^{-1}$ are located at $z = \eta q^m$ with $m \in \mathbb{Z}_{\ge 0}$.
    From the first relation of~\eqref{eq:Harnad_pair}, the poles of $\Omega(z)$ in $0 < |z| < 1$ are also located at these points.

    Let $\Upsilon_r$ and $\Omega_r$ be the integrals of $\Upsilon(z) z^r$ and $\Omega(z) z^r$ with respect to $\dd{z}/(2 \pi \ii z)$ over a circle with $|\eta| < |z| < 1$.
    Since $\Upsilon(z)$ has no pole in $|\eta| < |z| < |q|^{-1}$, the integral of $\Upsilon(q^{-1} z) z^r$ is equal to $q^r \Upsilon_r$.
    Therefore, \eqref{eq:Harnad_pair} yields
    \begin{align}
        (q^r - \mathsf{A}) \Upsilon_r = \mathsf{S}^{\rmT} \Omega_r \, , \qquad
        \Omega_{r+1} = \mathcal{M}_n(q^r)^{\rmT} \, \Omega_r \, , \qquad r \ge n+1 \, , \label{eq:Harnad_moment}
    \end{align}
    where $q^r - \mathsf{A}$ is invertible due to $\xi \not\in q^{\mathbb{Z}_{\ge 0}}$.
    By \cref{prop:Harnad}, $\Omega_r$ obeys the same equation as $\mathsf{F}_n(q^{r-\frac{1}{2}})$ up to a constant diagonal matrix.

    We compare these two solutions for $r \ge n+1$.
    We have $\mathsf{F}_n(q^{r-\frac{1}{2}}) = O(\eta^r)$ as shown in \cref{sec:q2F1}, and $\Omega_r = O(\rho'^r)$ for any $\rho'$ with $|\eta| < \rho' < 1$.
    Let $\varpi_r$ be the determinant of the matrix consisting of the two solutions, after the conjugation by the constant diagonal matrix.
    It obeys $\varpi_{r+1} = \det \mathcal{M}_n(q^r) \, \varpi_r$ with $\det \mathcal{M}_n(q^r) = (1 - \tilde{\xi} q^r) / (\xi - q^r)$, which does not vanish due to $\tilde{\xi} \not\in q^{\mathbb{Z}_{\le 0}}$.
    If $\varpi_r \neq 0$ for some $r$, $\xi^r \varpi_r$ converges to a nonzero constant as $r \to \infty$.
    This contradicts $\varpi_r = O((\eta \rho')^r)$ with $|\xi \eta \rho'| < 1$.
    Hence, we have $\varpi_r = 0$, and the two solutions are linearly dependent.

    It remains to show that both of them are nonzero.
    We have $\mathsf{F}_n \neq 0$ since $\mathsf{f} \neq 0$ on the lattice.
    If $\Omega_r = 0$ for all $r \ge n+1$, we have $\Upsilon_r = 0$ from~\eqref{eq:Harnad_moment}.
    The leading behavior of $\Upsilon_r$ as $r \to \infty$ is given by the pole at $z = \eta$, whose residue is proportional to $(\tilde{\xi};q)_\infty$ times the vector in~\eqref{eq:Mellin} at $w = q \eta$.
    Since $\tilde{\xi} \not\in q^{\mathbb{Z}_{\le 0}}$, this would imply $Y_n(q\eta)_{12} = Y_n(q\eta)_{22} = 0$, which contradicts $\det Y_n = 1$.
    Therefore, $\mathsf{F}_n(q^{r-\frac{1}{2}})$ is proportional to $\Omega_r = (\mathsf{S}^{\rmT})^{-1} (q^r - \mathsf{A}) \Upsilon_r$ up to a constant diagonal matrix.
    The proportionality constant does not depend on $r$, since both of them obey the same recurrence relation with the invertible coefficient matrix.
    Writing $q^r \Upsilon_r$ as the integral of $\Upsilon(q^{-1} w) w^r$ with $w = qz$, we obtain~\eqref{eq:Mellin}.
\end{proof}

From~\eqref{eq:Heine_biOP}, $Y_n(w)_{22}$ is the average of $\prod_{i=1}^n (w - z_i)^{-1}$.
Thus, the first component of the integrand in~\eqref{eq:Mellin} is given by the average of the inverse characteristic polynomial.
The Borodin--Okounkov formula~\cite{Borodin2000} relates the Toeplitz determinant to the Fredholm determinant, while \cref{thm:Harnad_solution} relates the solutions to the RHPs.
In the differential case, the values of the dressed functions for the two dual kernels are related at the special points~\cite[Theorem~3.1]{Harnad:2002}.

\paragraph{Relation to the general solution}
The parameters in this paper are not generic, since they obey $\mathsf{b}_3 \mathsf{b}_5 = q^n$ and $\mathsf{b}_2 \mathsf{b}_4 = q^k$ with integers $n$ and $k$.
The first condition is relaxed for the kernel in \cref{thm:qPVI_CGO}, where $q^n$ is replaced with $q^n/(\delta \zeta_+)$, while the second one still holds with $k = 0$, since $\det \mathcal{L}_N(\zeta)$ has a double zero.
Hence, the shifts of $(\alpha,\beta,\gamma,\delta)$ and $N$ do not realize all the translations in the extended affine Weyl group of type $D_5^{(1)}$.
Moreover, the solutions discussed in this paper are special solutions given by determinants.
Sakai~\cite{Sakai:1998} obtained special solutions given by the Casorati determinants, i.e., the $q$-difference analogues of the Wronskians, of basic hypergeometric functions.
For generic parameters, Jimbo, Nagoya, and Sakai~\cite{Jimbo:2017} constructed the general solution in terms of the $\tau$-functions, which are given by the Fourier series of the $q$-analogue of the conformal blocks.

\appendix

\section{Riemann--Hilbert problem for biorthogonal polynomials on the unit circle}\label{sec:RHP_biorthogonal}

We summarize the general theory of the RHP for the biorthogonal polynomials on the unit circle, which is used in \cref{sec:q-linear}.
The RHP for the orthogonal polynomials was introduced by Fokas, Its, and Kitaev~\cite{Fokas:1992}, and that on the unit circle was applied to random partitions by Baik, Deift, and Johansson~\cite{Baik:1999JAMS}; see also~\cite{Baik2016}.

\subsection{Riemann--Hilbert problem}
We define the Cauchy transform of a function $\mathsf{p}$ on $\mathbb{T}$,
\begin{align}
    \mathsf{C}[\mathsf{p}](z) = \frac{1}{2 \pi \ii} \oint_{\mathbb{T}} \frac{\mathsf{p}(w)}{w-z} \dd{w} = \frac{1}{2 \pi \ii} \oint_{\mathbb{T}} \frac{\mathsf{p}(w)}{1-z/w} \frac{\dd{w}}{w} \, . \label{eq:Cauchy_transform}
\end{align}
For $\mathsf{p}$ analytic in a neighborhood of $\mathbb{T}$, the function $\mathsf{C}[\mathsf{p}]$ is analytic on $\mathbb{C}\backslash\mathbb{T}$.
Its boundary values from the inside $\mathsf{C}[\mathsf{p}]_+$ and from the outside $\mathsf{C}[\mathsf{p}]_-$ obey
\begin{align}
    \mathsf{C}[\mathsf{p}]_+ - \mathsf{C}[\mathsf{p}]_- = \mathsf{p} \quad \text{on} \ \mathbb{T} \, . \label{eq:Cauchy_jump}
\end{align}

Let $\mathbb{I}(z)$ be a function analytic in a neighborhood of $\mathbb{T}$, and set $\tilde{\mathbb{I}}(z) = \mathbb{I}(z^{-1})$.
Let $I_n$ be the Fourier coefficients of $\mathbb{I}(z)$, $Z_n^{(0)} = \det_{0 \le i, j \le n-1} I_{-i+j}$, and $\pi_n^\pm(z) = z^n + \cdots + x_n^\pm$ the monic biorthogonal polynomials on the unit circle,
\begin{align}
    \oint_{\mathbb{T}} \pi_n^+(z) \, \pi_m^-(z^{-1}) \, \mathbb{I}(z) \frac{\dd{z}}{2 \pi \ii z} = \kappa_n^{-2} \delta_{n,m} \, , \qquad
    \kappa_n^{-2} = \frac{Z_{n+1}^{(0)}}{Z_n^{(0)}} \, .
\end{align}
We define the dual polynomial by $\pi_n^{\sharp}(z) = z^n \pi_n^-(z^{-1})$.

The solution to the following RHP was given by Baik, Deift, and Johansson~\cite[Lemma~4.1]{Baik:1999JAMS} for a non-negative weight function, and by Its, Tracy, and Widom~\cite[Section~2]{Its:2001} for a complex-valued weight function.
We follow the formulation of Deift, Its, and Krasovsky~\cite[Section~3]{Deift:2011}.
See also Forrester and Witte~\cite[Proposition~2.8]{Forrester:2006} for the RHP for the biorthogonal polynomials with a jump matrix independent of $n$.
\begin{proposition}\label{prop:biOP_RHP}
    Let $n \ge 1$ and assume $Z_{n-1}^{(0)}, Z_n^{(0)}, Z_{n+1}^{(0)} \neq 0$.
    The matrix-valued function,
    \begin{align}
        Y_n(z) = 
        \begin{pmatrix}
            \pi_n^+(z) & \mathsf{C}[w^{-n}\pi_n^+(w)\mathbb{I}(w)](z) \\
            - \kappa_{n-1}^2 \pi_{n-1}^{\sharp}(z) & - \kappa_{n-1}^2 \mathsf{C}[w^{-n}\pi_{n-1}^{\sharp}(w) \mathbb{I}(w)](z)
        \end{pmatrix} \, ,
    \end{align}
    is the unique solution to the following RHP:
    \begin{enumerate}
        \item $Y_n$ is analytic on $\mathbb{C}\backslash\mathbb{T}$ with continuous boundary values on $\mathbb{T}$.
        
        \item The boundary values from the inside $Y_{n,+}$ and from the outside $Y_{n,-}$ have the relation,
        \begin{align}
            Y_{n,+}(z) = Y_{n,-}(z) \begin{pmatrix} 1 & z^{-n} \mathbb{I}(z) \\ 0 & 1 \end{pmatrix} \, , \qquad z \in \mathbb{T} \, .
        \end{align}
        
        \item The asymptotic behavior is given by $\displaystyle Y_n(z) 
        \begin{pmatrix}
            z^{-n} & 0 \\ 0 & z^n
        \end{pmatrix} = 1 + O(z^{-1})$ as $z \to \infty$. 
    \end{enumerate}
    Moreover, we have $\det Y_n(z) = 1$ and
    \begin{align}
        Y_n(0) = 
        \begin{pmatrix}
            x_n^+ & \kappa_n^{-2} \\ - \kappa_{n-1}^2 & x_n^-
        \end{pmatrix} \, , \qquad
        \frac{\kappa_{n-1}^2}{\kappa_n^2} = 1 - x_n^+ x_n^- \, . \label{eq:Y0_biOP}
    \end{align}
\end{proposition}
\begin{proof}
    The three conditions follow from~\eqref{eq:Cauchy_jump} and the orthogonality of $\pi_n^+$ and $\pi_{n-1}^-$.
    Since the determinant of the jump matrix is one, $\det Y_n = 1$ and the uniqueness follow from Liouville's theorem.
    The value $Y_n(0)$ is obtained from the orthogonality and the relation $\pi_n^-(z) = z \pi_{n-1}^-(z) + x_n^- z^{n-1} \pi_{n-1}^+(z^{-1})$, and the last relation in~\eqref{eq:Y0_biOP} is $\det Y_n(0) = 1$.
\end{proof}

The RHP is solvable if and only if $Z_n^{(0)} \neq 0$~\cite[Section~2]{Its:2001}.
The other conditions, $Z_{n-1}^{(0)}, Z_{n+1}^{(0)} \neq 0$, are used to write the solution in terms of the biorthogonal polynomials.

\subsection{Inversion relation}
For the Plancherel measure, where $\mathbb{I}(z) = \mathbb{I}(z^{-1})$, Baik~\cite[Section~5]{Baik2003} used the relation between the solutions at $z$ and $z^{-1}$.
For $\mathbb{I}(z) \neq \mathbb{I}(z^{-1})$, the single system is not closed under the inversion $z \to z^{-1}$.
The following lemma provides the relation in this case.
\begin{lemma}\label{lem:biOP_inversion}
    Under the assumptions of \cref{prop:biOP_RHP}, let $\tilde{Y}_n$ be the solution for the weight function $\tilde{\mathbb{I}}(z) = \mathbb{I}(z^{-1})$, which is obtained from $Y_n$ by $\pi_n^\pm \to \pi_n^\mp$ and $\kappa_n \to \kappa_n$.
    We have
    \begin{align}
        Y_n(z) = \sigma_3 \tilde{Y}_n(0)^{-1} \tilde{Y}_n(z^{-1}) z^{n \sigma_3} \sigma_3 \, , \qquad
        Y_n(0) = \sigma_3 \tilde{Y}_n(0)^{-1} \sigma_3 \, ,
    \end{align}
    where $\sigma_3 = \operatorname{diag}(1,-1)$ and $z^{n \sigma_3} = \operatorname{diag}(z^n,z^{-n})$.
\end{lemma}
\begin{proof}
    Let $Y_n'(z)$ be the right-hand side of the first relation.
    It is analytic on $\mathbb{C}\backslash\mathbb{T}$, including $z = 0$, due to the asymptotic behavior of $\tilde{Y}_n$ at infinity, and behaves as $Y_n'(z) z^{-n \sigma_3} \to 1$ as $z \to \infty$.
    Since the inversion exchanges the inside and the outside of $\mathbb{T}$, and $\tilde{\mathbb{I}}(z^{-1}) = \mathbb{I}(z)$, it obeys the same jump relation as $Y_n(z)$.
    The first relation then follows from the uniqueness, and the second one is its limit $z \to 0$.
\end{proof}

\subsection{Lax pair}
We derive the Lax pair based on the constant jump matrix as in Baik~\cite[Section~5]{Baik2003}, where the derivative with respect to $z$ is replaced with the shift $z \to qz$.
The relation for the shift of $n$ in~\eqref{eq:biOP_U} is equivalent to the recurrence relation of the biorthogonal polynomials; see, e.g.,~\cite[(2.21) and (2.22)]{Forrester:2006}.
\begin{proposition}\label{prop:biOP_Lax}
    Under the assumptions of \cref{prop:biOP_RHP}, the matrix-valued function,
    \begin{align}
        \Psi_n(z) = 
        \begin{pmatrix}
            1 & 0 \\ 0 & \kappa_n^{-2}
        \end{pmatrix} Y_n(z) 
        \begin{pmatrix}
            \mathbb{I}(z) & 0 \\ 0 & z^n
        \end{pmatrix} \, , 
    \end{align}
    has the constant jump, $\displaystyle \Psi_{n,+} = \Psi_{n,-} \begin{pmatrix} 1 & 1 \\ 0 & 1 \end{pmatrix}$ on $\mathbb{T}$, and obeys
    \begin{align}
        \Psi_{n+1}(z) = U_n(z) \Psi_n(z) \, , \qquad
        U_n(z) = 
        \begin{pmatrix}
            z + x_{n+1}^+ x_n^- & - x_{n+1}^+ \\
            - (1 - x_{n+1}^+ x_{n+1}^-) x_n^- & 1 - x_{n+1}^+ x_{n+1}^-
        \end{pmatrix} \, , \label{eq:biOP_U}
    \end{align}
    for any weight function.

    Assume that $\mathbb{I}(z)$ extends to a meromorphic function on $\mathbb{C}\backslash\{0\}$, and that $\varphi_{\mathbb{I}}(z) = \mathbb{I}(qz)/\mathbb{I}(z)$ is a rational function.
    Assume also that there is no $p$ with $|q| < |p| < 1$ such that both $p$ and $p/q$ are poles of $\mathbb{I}(z)$.
    Then, we have $\Psi_n(qz) = T_n(z) \Psi_n(z)$, where $T_n(z)$ is a rational function with $\det T_n(z) = q^n \varphi_{\mathbb{I}}(z)$, whose poles are located at those of $\varphi_{\mathbb{I}}(z)$.
    For $1 < |z| < |q|^{-1}$, where $z$ and $qz$ are on the different sides of $\mathbb{T}$, $\Psi_n$ in this relation is understood as the analytic continuation from the inside or from the outside of $\mathbb{T}$.
\end{proposition}
\begin{proof}
    The constant jump follows from the jump relation of $Y_n$.
    Hence, $U_n = \Psi_{n+1} \Psi_n^{-1}$ has no jump, and is a polynomial of degree one, whose coefficients are determined by the behavior at $z \to \infty$ and~\eqref{eq:Y0_biOP}.
    Since the jump matrix is constant, $\Psi_n(qz) \Psi_n(z)^{-1}$ is also single-valued under the analytic continuation of $\Psi_n$ from the inside or the outside of $\mathbb{T}$, and is given by
    \begin{align}
        T_n(z) =
        \begin{pmatrix}
            1 & 0 \\ 0 & \kappa_n^{-2}
        \end{pmatrix} Y_n(qz) 
        \begin{pmatrix}
            \varphi_{\mathbb{I}}(z) & 0 \\ 0 & q^n
        \end{pmatrix} Y_n(z)^{-1}
        \begin{pmatrix}
            1 & 0 \\ 0 & \kappa_n^{2}
        \end{pmatrix} \, ,
    \end{align}
    which is finite at $z = 0$ and $z = \infty$ as long as $\varphi_{\mathbb{I}}(z)$ is.

    For $|z| < 1$ and $|z| > |q|^{-1}$, the factors $Y_n(qz)$ and $Y_n(z)^{-1}$ are analytic, and hence the poles of $T_n(z)$ are located at those of $\varphi_{\mathbb{I}}(z)$.
    For $1 \le |z| \le |q|^{-1}$, we take the analytic continuation from the inside, where $Y_n(z)$ is multiplied by the jump matrix from the right.
    Then, the off-diagonal element $- z^{-n} \mathbb{I}(qz)$ is added to the diagonal matrix between $Y_n(qz)$ and $Y_n(z)^{-1}$ in the expression above.
    By the assumption, $\mathbb{I}(z)$ is analytic at the poles of $\mathbb{I}(qz)$ in this region.
    Hence, these poles are also poles of $\varphi_{\mathbb{I}}(z) = \mathbb{I}(qz)/\mathbb{I}(z)$.
\end{proof}

For the $q$-deformed $z$-measure, $\varphi_{\mathbb{I}}(z)$ is given by~\eqref{eq:I_ratio}.
The poles of $\mathbb{I}(z)$ are located at $z = \tilde{\xi} \eta q^{m+1}$ and $z = \eta^{-1} q^{-m}$ for $m \in \mathbb{Z}_{\ge 0}$.
If both $p$ and $p/q$ were poles for $|q| < |p| < 1$, we would have $\tilde{\xi} \eta^2 = q^{-m-m'}$ with $m, m' \in \mathbb{Z}_{\ge 0}$, and hence $|\tilde{\xi} \eta^2| \ge 1$.
This contradicts $|\eta|, |\tilde{\xi} \eta| < 1$, and hence the assumption in \cref{prop:biOP_Lax} is satisfied.

%% References %%
{\small
\bibliographystyle{ytamsalpha}
\bibliography{ref}
}

\end{document}